\documentclass[trackchanges, twocolumn]{aastex701}

\usepackage{amsmath}
\usepackage{graphicx}
\graphicspath{{./}{figures/}}
\usepackage{bm}

\newcommand{\caltech}{Department of Astronomy, California Institute of Technology, Pasadena, CA, USA}
\newcommand{\northwestern}{Center for Interdisciplinary Exploration and Research in Astrophysics (CIERA) and Department of Physics and Astronomy, Northwestern University, Evanston, IL, USA}
\newcommand{\lam}{Aix Marseille Univ, CNRS, CNES, LAM, Marseille, France}
\newcommand{\ciera}{Center for Interdisciplinary Exploration and Research in Astrophysics (CIERA), Northwestern University, 1800 Sherman Avenue, Evanston, IL 60201, USA}

\newcommand{\nuphysics}{Department of Physics and Astronomy, Northwestern University, Evanston, IL 60208, USA}
\newcommand{\mpia}{Max Planck Institute for Astronomy, Heidelberg, Germany}
\newcommand{\nrc}{NRC Herzberg Astronomy and Astrophysics,
5071 West Saanich Road,
Victoria, BC, V9E 2E7, Canada}
\newcommand{\colorado}{Department of Astrophysical and Planetary Sciences, University of Colorado Boulder, Boulder, CO, USA}
\newcommand{\jpl}{Jet Propulsion Laboratory, California Institute of Technology, Pasadena, CA, USA}
\newcommand{\steward}{Steward Observatory and Department of Astronomy, University of Arizona, Tucson, AZ, USA}
\newcommand{\edinburgh}{Institute for Astronomy, School of Physics and Astronomy, University of Edinburgh, Edinburgh, UK}
\newcommand{\lpl}{Lunar and Planetary Laboratory and Department of Planetary Sciences, University of Arizona, Tucson, AZ, USA}
\newcommand{\stsci}{Space Telescope Science Institute, Baltimore, MD, USA}

\newcommand{\cornellastro}{Department of Astronomy, Cornell University, Ithaca, NY, USA}

\newcommand{\ucsc}{Department of Astronomy and Astrophysics, University of California, Santa Cruz, Santa Cruz, CA, USA}

\newcommand{\ucsb}{Department of Physics, University of California, Santa Barbara, Santa Barbara, CA, USA}
\newcommand{\cornellmae}{Sibley School of Mechanical and Aerospace Engineering, Cornell University, Ithaca, NY, USA}
\newcommand{\carlsagan}{Carl Sagan Institute, Cornell University, Ithaca, NY, USA}

\begin{document}

\title{From Orbits to Observations: Predicting Planet Positions for Roman Coronagraph Reflected Light Imaging Using Gaia DR4 Astrometry}

\author[0000-0001-5173-2947]{Clarissa R. Do \'O}
\affiliation{\caltech}
\email{cdoo@caltech.edu}

\author{Amanda Chavez}
\affiliation{\ciera}
\affiliation{\nuphysics}
\email{amandachavez2028@u.northwestern.edu}

\author[0000-0002-7325-5990]{Ellis Bogat}
\affiliation{\lam}
\email{}

\author[0000-0001-8466-9622]{\'Oscar Carri\'on-Gonz\'alez}
\affiliation{\mpia}
\email{}

\author[0000-0002-3199-2888]{Sarah Blunt}
\affiliation{\colorado}
\email{}

\author[0000-0002-8400-1646]{Alexander Venner}
\affiliation{\mpia}
\email{}

\author[0000-0002-2696-2406]{Jingwen Zhang}
\affiliation{\ucsb}
\email{}

\author[0000-0002-5407-2806]{Vanessa P. Bailey}
\affiliation{\jpl}
\email{}

\author[0000-0002-9977-8255]{Schuyler G. Wolff}
\affiliation{\steward}
\email{}

\author[0000-0001-5684-4593]{William Thompson}
\affiliation{\nrc}
\email{william.thompson@nrc-cnrc.gc.ca}  

\author[0000-0001-6396-8439]{William O. Balmer}
\affiliation{\northwestern}
\email{}

\author[0000-0003-4614-7035]{Beth A. Biller}
\affiliation{\edinburgh}
\email{}

\author[0000-0003-1939-6351]{Wolfgang Brandner}
\affiliation{\mpia}
\email{}

\author[0000-0002-8965-3969]{Steven Giacalone}
\affiliation{Caltech/IPAC-NASA Exoplanet Science Institute, 1200 E.\ California Blvd., MC 100-22, Pasadena, CA 91125, USA}
\email{steveng@caltech.edu}

\author[0000-0001-8627-0404]{Julien H. Girard}
\affiliation{\stsci}
\email{}

\author[0000-0001-5737-1687]{Caleb K. Harada}
\affiliation{Institute for Astronomy, University of Hawai\textquoteleft{}i, 2680 Woodlawn Drive, Honolulu, HI 96822, USA}
\affiliation{Department of Earth Sciences, University of Hawai\textquoteleft{}i at M\={a}noa, 1680 East-West Road, Honolulu, HI 96822, USA}
\email{}

\author[0000-0002-4894-193X]{Samantha N. Hasler}
\affiliation{\stsci}
\email{}

\author[0000-0001-9994-2142]{Justin Hom}
\affiliation{\steward}
\email{}

\author[0000-0002-4031-6400]{Isabela G. Huckabee}
\affiliation{\cornellastro}
\affiliation{\carlsagan}
\email{}

\author[0000-0002-9420-4455]{Brianna Lacy}
\affiliation{\ucsc}
\email{}
\author[0000-0002-4860-7667]{Zhexing Li}
\affiliation{Department of Earth and Planetary Sciences, University of California, Riverside, Riverside, CA, USA}
\email{}

\author[0000-0002-3414-784X]{Jorge Llop-Sayson}
\affiliation{\jpl}
\email{}

\author[0000-0003-1212-7538]{Bruce Macintosh}
\affiliation{\ucsc}
\email{}

\author[0000-0002-5251-2943]{Mark S. Marley}
\affiliation{\lpl}
\email{}

\author{Dimitri Mawet}
\affiliation{\caltech}
\affiliation{\jpl}
\email{}

\author[0000-0001-6205-9233]{Maxwell A. Millar-Blanchaer}
\affiliation{\ucsb}
\email{}

\author[0000-0003-3818-408X]{Laurent Pueyo}
\affiliation{\stsci}
\email{}

\author{Susan Redmond}
\affiliation{\jpl}
\email{}

\author[0000-0002-8711-7206]{Dmitry Savransky}
\affiliation{\cornellmae}
\affiliation{\carlsagan}
\email{}

\author[0009-0002-8386-886X]{Nicholas Schragal}
\affiliation{\steward}
\email{}

\author[0000-0002-2805-7338]{Karl R. Stapelfeldt}
\affiliation{\jpl}
\email{}

\author[0000-0002-5902-7828]{Arthur Vigan}
\affiliation{\lam}
\email{}

\author[0000-0003-0774-6502]{Jason J. Wang}
\affiliation{\ciera}
\affiliation{\nuphysics}
\email{}

\author[0000-0001-7591-2731]{Marie Ygouf}
\affiliation{\jpl}
\email{}

\begin{abstract}

Planning reflected light imaging with the Coronagraph
Instrument aboard the Nancy Grace Roman Space Telescope
requires predicting when exoplanets will be bright enough
to detect and within the instrument's working angles. Here we forecast Band~1 (575 nm, 10\% bandwidth) observing opportunities for 14 radial velocity (RV) planets over 18 months using reflected light atmospheric models and the Roman Coronagraph exposure time calculator. These forecasts helped the Roman Coronagraph Community Participation Program identify $\epsilon$~Eridani~b, $\upsilon$~Andromedae~d, and 14~Herculis~b as first semester targets. We compare the original RV-only fits with joint fits incorporating Gaia Data Release~4 astrometry, which constrains orbital inclinations and longitudes of the ascending nodes for the targets. The joint fits yield inclinations of $31\pm3^\circ$, ${102^{+7}_{-8}}^\circ$, and $137.7\pm0.4^\circ$, respectively. On 2027 January~1, the addition of Gaia DR4 data reduces the 95\% credible sky areas by factors of approximately 31, 8.5, and 960 relative to the RV-only fits. For $\epsilon$~Eridani~b, the median projected separation of $1.011^{+0.050}_{-0.049}$~arcsec lies just beyond the adopted wide-field outer working angle of $0.994$~arcsec, with $36\%$ of the posterior draws within the working angles. The median separations of $\upsilon$~Andromedae~d and 14~Herculis~b are 160 and 163~mas, just 4 and 8~mas beyond the narrow-field inner working angle of 155.6 mas. Both medians fall inside that limit by February~11, favoring early observations of these targets. A second observation opportunity opens for $\upsilon$~Andromedae~d in January 2028, when its median separation reaches 169~mas.

\end{abstract}

\section{Introduction}
\label{sec:introduction}

Direct imaging has enabled detailed studies of the atmospheres of
giant exoplanets on wide orbits. Young giant exoplanets are especially favorable targets for current instruments because they retain heat from their formation and therefore glow in the
infrared wavelengths, reaching planet-to-star contrasts of $\sim 10^{-6}$. For example, JWST coronagraphic observations have identified molecular absorption in the HR~8799 planets and extended the wavelength coverage of 51~Eri~b \citep{2025AJ....169..209B,2026Natur.659...58F}. As giant planets age and cool, their thermal emission becomes harder to detect. Imaging planets in reflected light offers a way to study
mature planets and has motivated efforts to identify nearby
targets for extremely large telescopes and future space
coronagraphs \citep{2015ApJ...805..188B,2015ApJ...808..172G,
2025PASP..137i4401P,2026arXiv261031286P}.

The Coronagraph Instrument on the Nancy Grace Roman Space
Telescope will demonstrate active wavefront control for
high-contrast imaging at visible wavelengths from space
(Zhao et~al., in press). The Roman Coronagraph offers an opportunity to image mature giant planets in reflected light for the first time \citep{2026SPIE14145E..0UW}. It will also demonstrate technologies needed for NASA's Habitable Worlds Observatory (HWO), which aims to directly image Earth-sized planets
in the habitable zones of nearby Sun-like stars and use
reflected light spectroscopy to characterize their
atmospheres and search for potential biosignatures
\citep{2025PASP..137j4402T}. Early work by the Coronagraph Science Investigation Team identified promising targets for reflected light imaging and compiled a target database to assess their detection probabilities \citep{savransky2019exploration}.
\citet{2021A&A...651A...7C} subsequently evaluated the
accessibility of known exoplanets to the Roman Coronagraph
based on their projected separations and planet-to-star
flux ratios. 
\par
\begin{figure*}[t]
    \centering
    \includegraphics[width=\textwidth]{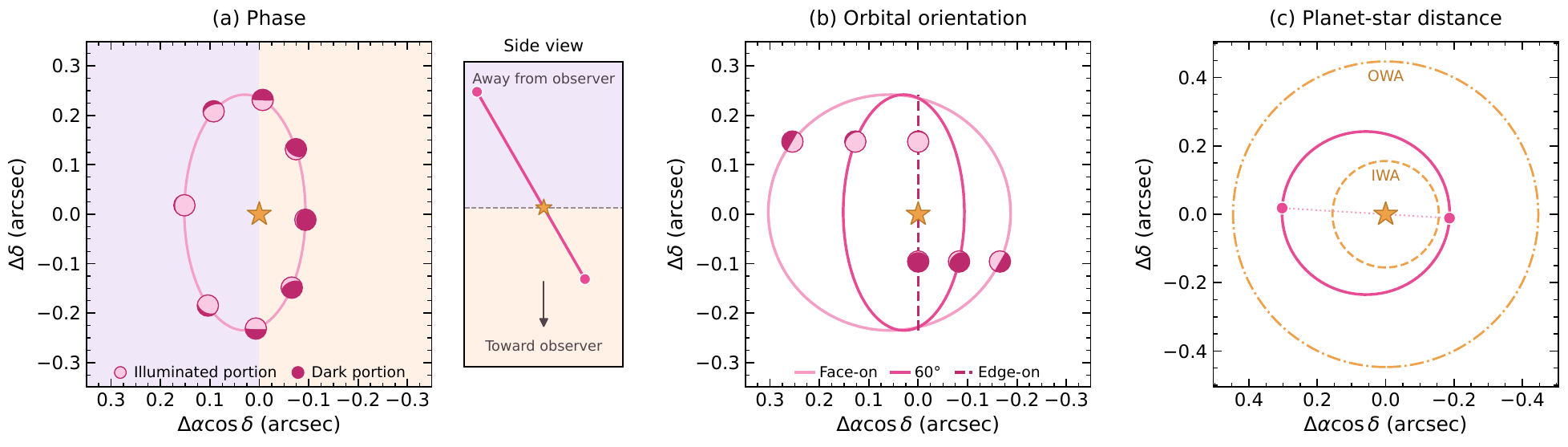}
    \caption{Orbital geometry relevant to reflected light detectability,
illustrated with a representative orbit based on posterior medians
from our RV-only fit for 47~UMa~c.
(a) The illuminated fraction of the planetary disk at selected
orbital positions for an inclination of $60^\circ$. The adjacent
side view looks along the line of nodes and marks periastron and
apastron. The gray dashed line marks the sky plane through the star,
and the arrow points toward the observer. Peach and lavender indicate
the regions toward and away from the observer, respectively.
(b) The same orbit viewed at inclinations of $0^\circ$, $60^\circ$,
and $90^\circ$, with phase disks shown at the same two true anomalies
in each projection.
(c) A face-on view marking periastron and apastron. The orange dashed
and dash-dotted circles mark the adopted inner and outer working
angles for Roman Coronagraph Band~1 (575~nm), $0.156\arcsec$ and
$0.447\arcsec$, respectively.}
    \label{fig:reflected_light_geometry}
\end{figure*}

Unlike thermal emission from self-luminous planets,
the reflected light brightness of a planet depends strongly
on its illumination phase. At small phase angles, a larger
fraction of the illuminated hemisphere is visible to the
observer. However, the planet may lie too close to its host star
in projection to be resolved by the coronagraph
(Figure~\ref{fig:reflected_light_geometry}). Conversely, at
maximum projected separation, the planet may be substantially
fainter. The most favorable observing geometry therefore
depends on the balance between projected separation and
reflected light brightness.
\par
Radial velocity (RV) measurements constrain a planet's orbital period, eccentricity, and phase, and provide a minimum mass, $M_p\sin i$. However, RVs alone leave the inclination $i$ and longitude of the ascending node $\Omega$ undetermined. At a given epoch, uncertainty in $i$ affects the predicted
separation and phase angle. Together, uncertainties in
$i$ and $\Omega$ limit how precisely we can predict
the planet's position on the sky
\citep{2025PASP..137i4401P}.
\par
Gaia Data Release~4 (DR4), released on 2026 December~2,
complements RV measurements with epoch astrometry. During
each transit, Gaia measures the stellar position projected
along the direction in which the star's image moves across
the focal plane (the along-scan direction). Combining these measurements at different epochs and scan angles allows us to constrain the stellar reflex motion and infer the orbital inclination, longitude of the ascending node, and companion mass. For instance, recently \citet{2026arXiv261115537K} combined RVs with DR4 prerelease astrometry to refine the orbit and mass of Gaia-4b, and \citet{2026arXiv261113770H} demonstrated joint fits for other prerelease systems, including HD~114762.
\par
In this work, we compare RV-only and joint RV + Gaia DR4 astrometric forecasts for 14 planets over an 18-month Roman Coronagraph planning interval, from December 2026 through May 2028. We use their predicted positions on sky and detection probabilities to identify which planets favor an early visit and which offer a later observing opportunity. We examine the three first semester targets selected by the Roman Coronagraph Community Participation Program in detail. In Appendix~\ref{app:hd29992}, we also extend our joint orbit fitting analysis to HD~29992~B, a low-mass stellar companion proposed as a pilot target for the Roman
Coronagraph \citep{2026arXiv260817348G}. We investigate
how incorporating Gaia DR4 astrometry and individual
relative astrometric measurements affects the predicted
separation and position angle of the companion.

\section{Methods}
\label{sec:data}
\label{sec:methods}

\subsection{Target sample and RV measurements}
\label{sec:sample_rv_data}

We select our RV target sample from the catalog of
potentially accessible Roman Coronagraph targets
identified by \citet{2021A&A...651A...7C}. We exclude
systems with host stars fainter than $V=8$.
The coronagraphic dark hole is the region of the image
where light from the host star is suppressed to enable
high-contrast imaging \citep{2025JATIS..11b1403R}.
We exclude binary and hierarchical triple systems in
which the wings of a stellar companion's point spread
function would exceed the expected residual starlight
from the host within this region.

We further exclude candidate planets with RV
semi-amplitudes below $1$~m~s$^{-1}$, signals coinciding
with the photometrically determined stellar rotation
period or its harmonics, or signals that are not
consistently recovered across different combinations
of RV data sets. Our final sample consists of 16
planets in 14 systems.

The radial velocity data for each target come from the 
following instruments: ELODIE \citep{2004yCat..34140351N}, 
HIRES \citep{2021ApJS..255....8R}, 
Tull \citep{1995PASP..107..251T}, 
EXPRES \citep{2016SPIE.9908E..6TJ}, 
Hamilton \citep{1987PASP...99.1214V}, 
CORALIE \citep{2000A&A...354...99Q}, 
HRS \citep{1998SPIE.3355..387T}, 
UCLES \citep{1990SPIE.1235..562D}, 
APF \citep{2014PASP..126..359V}, 
CES \citep{1982SPIE..331..232E}, 
ESPRESSO \citep{2021A&A...645A..96P}, 
AFOE \citep{1994PASP..106.1285B}, 
SOPHIE \citep{2008SPIE.7014E..0JP}, 
PFS \citep{2010SPIE.7735E..53C}, 
HARPS \citep{2003Msngr.114...20M}, 
HARPS-N \citep{2012SPIE.8446E..1VC}. 
Table~\ref{tab:rv_data_sample} shows a sample of the 
data format. Table~\ref{tab:targets} provides references 
for the RV data used in the modeling 
of each system. We compiled the literature measurements 
of our targets from dozens of published papers. We 
developed python scripts to automatically download 
and properly format the literature data to avoid 
copy-paste errors. Once compiled, the data is binned 
by nightly observations.

\begin{deluxetable}{lcccl}
{\tablecaption{RV data sample.\label{tab:rv_data_sample}}}
\tablehead{
    \colhead{Name} &
    \colhead{Time \scriptsize{[BJD]}} & 
    \colhead{RV \footnotesize{[m $\text{s}^{-1}$]}} & 
    \colhead{$\sigma_{\text{RV}}$ \footnotesize{[m $\text{s}^{-1}$]}} &
    \colhead{Inst.}
}
\startdata
47 UMa  & 2454056.96223  & 47.0  & 4.2  & HRS \\
47 UMa  & 2454121.81209  & 47.7  & 4.8  & HRS \\
47 UMa  & 2454129.77513  & 51.6  & 4.9  & HRS \\
47 UMa  & 2454157.70092  & 70.7  & 4.7  & HRS \\
47 UMa  & 2454160.68446  & 63.1  & 4.8  & HRS \\
47 UMa  & 2454165.91204  & 64.2  & 4.3  & HRS \\
47 UMa  & 2454419.9953  & 17.4  & 4.3  & HRS \\
47 UMa  & 2454431.94398  & 9.9  & 4.3  & HRS
\enddata
\tablecomments{A sample of RV data for one system (47 UMa) to show the format of data for our RV-only orbit fits. We have compiled all RV data spanning the entire target list as a machine-readable table.}
\end{deluxetable}

\begin{deluxetable*}{lccccccc}
{\tablecaption{RV orbit fitting target sample.\label{tab:targets}}}
\tablehead{
    \colhead{Name} &
    \colhead{Vmag} &
    \colhead{POI} &
    \colhead{$a$ {[}au{]}} &
    \colhead{$M\sin(i)$ {[}$\rm{M_{jup}}${]}} &
    \colhead{\# Planets} &
    \colhead{RV Reference} & 
    \colhead{Baseline {[}yrs{]}}
}
\startdata
47 UMa    & $5.034\pm0.023$ & b   & $2.06\pm0.03$           & $2.40\pm0.08$                   & 3              & 6,11,24       & 32.74             \\
47 UMa    & $5.034\pm0.023$ & c   & $3.41_{-0.06}^{+0.05}$  & $0.48\pm0.03$                   & 3              & 6,11,24       & 32.74             \\
47 UMa    & $5.034\pm0.023$ & d   & $16.40_{-3.29}^{+5.12}$ & $1.45_{-0.15}^{+0.19}$          & 3              & 6,11,24       & 32.74             \\
55 Cnc    & $5.951\pm0.023$ & d   & $5.57\pm0.03$           & $3.40\pm0.05$                   & 5              & 6,15,20,24  & 31.04             \\
HD 114783 & $7.56\pm0.03$   & c   & $5.11_{-0.11}^{+0.12}$  & $0.71\pm0.04$          & 2              & 22,24               & 21.49             \\
HD 134987 & $6.47\pm0.03$   & c   & $6.94_{-0.13}^{+0.14}$  & $1.06\pm0.04$                   & 2              & 12,22,24            & 23.11             \\
HD 154345 & $6.760\pm0.012$ & b   & $4.01\pm0.14$           & $1.08\pm0.08$                   & 1              & 14,24            & 22.92             \\
HD~160691 & $5.12\pm0.03$   & c   & $5.17\pm0.03$           & $1.85\pm0.03$                   & 4              & 4,8,25,27         & 21.27             \\
HD 190360 & $5.738\pm0.022$ & b   & $3.97_{-0.14}^{+0.13}$           & $1.50\pm0.10$                   & 2              & 3,18,24     & 25.58             \\
HD 192310 & $5.73\pm0.03$   & c   & $1.24\pm0.01$           & $0.065_{-0.004}^{+0.005}$      & 2              & 19,22,27          & 21.02             \\
HD 217107 & $6.155\pm0.005$ & c   & $5.94_{-0.09}^{+0.08}$  & $4.30\pm0.13$                   & 2              & 2,9,24         & 21.48             \\
HD 87883  & $7.56\pm0.03$   & b   & $4.03_{-0.16}^{+0.15}$  & $2.26_{-0.18}^{+0.17}$                   & 1              & 10,17,23,14               & 46.26             \\
Eps Eri$^{*}$   & $3.715\pm0.023$ & b   & $3.54\pm0.03$           & $0.64\pm0.03$                   & 1              &  7,16,19,22,24,26   & 33.18             \\
Pi Men    & $5.56\pm0.03$   & b   & $3.30_{-0.15}^{+0.13}$           & $9.94_{-0.86}^{+0.83}$      & 1              & 21,22,27       & 22.88             \\
Ups And   & $4.096\pm0.023$ & d   & $2.52\pm0.03$           & $4.00\pm0.09$                   & 3              &  1,5,6,9,13,24    & 32.40             \\
14 Her    & $6.619\pm0.023$ & b   & $2.84\pm0.04$           & $4.91_{-0.14}^{+0.13}$                  & 2              & 6,9,24         & 25.85   
\enddata
\tablecomments{The Roman-accessible targets selected for RV orbit analysis
    with \texttt{radvel}. We list the V magnitude of the host and the planet of
    interest (POI) for each system. We list the derived semi-major axis, $a$, and
    minimum mass, $M \sin(i)$, for each target using the stellar mass 
    distributions in \autoref{tab:stellar_inputs}. `\# Planets' refers to the 
    number of planets considered in the RV fit for each system. `Baseline' 
    provides the window from earliest to most recent RV observations (as a 
    timespan in years) across all datasets for a given target. We follow the NASA
    Exoplanet Archive naming convention
for HD~160691~c, the outermost planet in the system,
also referred to as $\mu$~Ara~e by
\citet{2022AJ....163..295B}.\\
$^{*}$The RV-only fit reported here for $\epsilon$~Eri~b
uses 693 RV measurements. For the updated forecasts in
Section~\ref{sec:target_eps_eri_b}, we incorporate an
additional 56 binned NEID velocities, bringing the total
to 749 measurements spanning 37.0~yr.}
\tablerefs{
(1)~\citet{1999ApJ...526..916B};
(2)~\protect\citet{2001A\string&A...375..205N}; (3)~\citet{2003A\string&A...410.1051N}; 
(4)~\citet{2004ApJ...617..575M}; (5)~\citet{2004PASP..116..693M}; (6)~\citet{2004A\string&A...414..351N}; (7)~\citet{2006AJ....132.2206B}; (8)~\citet{2006ApJ...646..505B}; (9)~\citet{2007ApJ...654..625W}; (10)~\citet{2009ApJ...703.1545F}; (11)~\citet{2009ApJS..182...97W}; (12)~\citet{2010MNRAS.403.1703J}; (13)~\citet{2010ApJ...715.1203M}; (14)~\citet{2012A\string&A...545A..55B}; (15)~\citet{2012ApJ...759...19E}; (16)~\citet{2013A\string&A...552A..78Z}; (17)~\citet{2014ApJS..210....5F}; (18)~\citet{2015A\string&A...581A..38C}; (19)~\citet{2017AJ....153..208B}; (20)~\citet{2018A\string&A...619A...1B}; (21)~\citet{2020A\string&A...642A..31D}; (22)~\citet{2020A\string&A...636A..74T}; (23)~\citet{2021AJ....161..134H}; (24)~\citet{2021ApJS..255....8R}; (25)~\citet{2022AJ....163..295B}; (26)~\citet{2022AJ....163...19R}; (27)~\citet{2023AJ....165..176L}
}
\end{deluxetable*}

\subsection{RV-only orbit fitting}
\label{sec:rv_fitting}

We model Keplerian orbits within RV time series data using
\texttt{radvel} \citep{2018PASP..130d4504F}. This fitting software
uses a Markov Chain Monte Carlo method to sample the 
posterior probability density of the Keplerian orbital 
parameters \citep{2013PASP..125..306F}. The 
orbits are parameterized by period $P$, time of conjunction $T_c$,
eccentricity $e$, argument of periastron of the host's orbit 
$\omega$, and velocity semi-amplitude $K$. We also fit the 
velocity zero point $\gamma$ and jitter $\sigma$ of each instrument. 

The default priors in $\texttt{radvel}$ are uninformative and uniform for each parameter in 
our chosen fitting basis ('per tc secosw sesinw k'), but we invoke the \texttt{EccentricityPrior} to keep the eccentricities 
between [0, 0.99] 
and \texttt{PositiveKPrior} to keep the velocity 
semi-amplitude positive. For systems with well constrained companions from transiting analysis, 
we also use \texttt{prior.Gaussian} to set informative priors on orbital 
parameters such as period and time of conjunction. While none of our target planets are transiting, we use the strict Gaussian priors on their inner, transiting siblings whose parameters will ultimately affect those of our targets of interest. 
We also include a stellar mass parameter for each system in our orbit fits (\autoref{tab:stellar_inputs}). 
Both the stellar mass and the parallax are fit in the joint RV and Gaia DR4 orbit fits in \autoref{sec:joint_fitting}.

To speed up convergence, we initialize the MCMC walkers for each parameter near literature values.
At the end of an orbit fit, the MCMC chains are visually
inspected for convergence. Plots to assess convergence as well as scripts to regenerate 
these RV orbit fits completely are available in the Github repository 
\texttt{roman-orbits}\footnote{\url{https://github.com/sblunt/roman-orbits/tree/main/all_fits}}.

\begin{deluxetable*}{lcccccc}
{\tablecaption{RV-only orbit fit posteriors.\label{tab:rv_posteriors}}}
\tablehead{
    \colhead{Name} &
    \colhead{Target} &
    \colhead{$P$ [days]} & 
    \colhead{$T_c$ - 2400000 [JD]} & 
    \colhead{$e$} & 
    \colhead{$\omega$ [radian]} & 
    \colhead{$K$ [m $\text{s}^{-1}$]}
}
\startdata
47 UMa    & b      & $1075.82_{-0.83}^{+1.1}$       & $58713.1_{-5.0}^{+5.3}$    & $0.0303_{-0.0075}^{+0.0076}$   & $-0.42\pm0.26$                & $47.4_{-0.54}^{+0.61}$      \\
47 UMa    & c      & $2291_{-15}^{+16}$             & $57917_{-38}^{+41}$        & $0.237_{-0.091}^{+0.063}$      & $1.49_{-0.32}^{+0.31}$        & $7.63\pm0.45$               \\
47 UMa    & d      & $24258_{-6900}^{+12000}$       & $51868_{-140}^{+130}$      & $0.51_{-0.14}^{+0.12}$         & $1.53_{-0.34}^{+0.25}$        & $11.86_{-0.83}^{+1.0}$      \\
55 Cnc    & d      & $5044_{-12}^{+13}$             & $56234_{-11}^{+14}$        & $0.0896_{-0.009}^{+0.0089}$    & $-1.407_{-0.084}^{+0.075}$    & $43.22\pm0.48$              \\
HD 114783 & c      & $4447_{-97}^{+110}$            & $59339_{-120}^{+140}$      & $0.088_{-0.043}^{+0.042}$      & $-3.15_{-0.53}^{+0.44}$       & $9.4_{-0.42}^{+0.43}$       \\
HD 134987 & c      & $6394^{+130}_{-120}$           &     $61243\pm 150$      &  $0.095^{+0.033}_{-0.034}$        &   $-1.21^{+0.36}_{-0.33}$       &  $11.03\pm 0.27$              \\
HD 154345 & b      & $3121\pm33$                    & $59353_{-48}^{+50}$        & $0.044_{-0.025}^{+0.026}$      & $-1.08_{-0.64}^{+0.55}$       & $16.4\pm0.41$               \\
HD~160691 & c      & $4040^{+20}_{-19}$            &    $53274\pm 12$            &  $0.029^{+0.011}_{-0.012}$      & $1.51\pm 0.37$             & $21.79^{+0.23}_{-0.24}$        \\
HD 190360 & b      & $2887.7\pm3.8$                 & $59638.0\pm5.9$            & $0.3287\pm0.0068$              & $0.3\pm0.026$                 & $22.74\pm0.26$              \\
HD 192310 & c      & $550.9_{-3.3}^{+3.4}$          & $39299_{-100}^{+96}$       & $0.11\pm0.06$                  & $1.71_{-0.88}^{+0.87}$        & $1.82\pm0.12$               \\
HD 217107 & c      & $5135\pm13$                    & $60064\pm22$               & $0.3944_{-0.0065}^{+0.0066}$   & $-2.707\pm0.021$              & $52.97\pm0.67$              \\
HD 87883  & b      & $3280_{-24}^{+25}$             & $51336\pm49$               & $0.706_{-0.008}^{+0.0079}$     & $-1.206\pm0.023$              & $50.21_{-0.73}^{0.72}$      \\
Eps Eri   & b      & $2687^{+19}_{-18}$        & $46658^{+72}_{-71}$        & $0.086^{+0.047}_{-0.048}$       & $2.06^{+0.55}_{-0.62}$         & $10.71^{+0.52}_{-0.53}$   \\
Pi Men    & b      & $2088.95\pm0.34$               & $58628.19_{-0.86}^{+0.84}$ & $0.6427_{-0.00091}^{+0.00093}$ & $-0.5106_{-0.0037}^{+0.0038}$ & $193.53_{-0.4}^{+0.41}$     \\
Ups And   & d      & $1280.97_{-0.74}^{+0.76}$      & $50814.8_{-7.6}^{+7.5}$    & $0.3141_{-0.0089}^{+0.0087}$   & $-1.887\pm0.033$              & $66.1_{-0.67}^{+0.65}$      \\
14 Her    & b      & $1766.71_{-0.59}^{+0.58}$      & $56836.0_{-1.7}^{+1.6}$    & $0.3652_{-0.0034}^{+0.0035}$   & $0.3944_{-0.0098}^{+0.01}$    & $89.47\pm0.42$      \\ \enddata
\tablecomments{The RV-only orbit fit posteriors are reported as the median and 68\%
credible interval. Orbits are parameterized by period $P$, time of 
conjunction $T_c$, eccentricity $e$, argument of periastron of the host's
orbit  $\omega$, and velocity semi-amplitude $K$. 
}
\end{deluxetable*}

For our baseline detectability calculations, we adopt
our \texttt{radvel} RV-only posterior with isotropically distributed
orbital orientations. This choice provides a common
reference across targets and takes a conservative
approach to incorporating heterogeneous astrometric
constraints by minimizing dependence on the calibration
and modeling assumptions required to combine Hipparcos,
Gaia, and other astrometric data sets. We assess the
additional constraints provided by astrometry through
our joint fits with Gaia DR4 astrometry.

\subsection{Joint RV and Gaia DR4 orbit fitting}
\label{sec:joint_fitting}
\label{sec:stellar_inputs}

We jointly fit the RV measurements described in
Section~\ref{sec:sample_rv_data} and Gaia DR4 along-scan
epoch astrometry using \texttt{orbitize!} v4
\citep{2020AJ....159...89B,2024JOSS....9.6756B,
2026arXiv261131357D}. For 14~Her, we also include JWST
relative astrometry of planet~c
\citep{2025ApJ...988L..18B}.

We adopt the \texttt{SemiAmp} basis
\citep{2023RNAAS...7..121S}, which samples $P$, $e$,
$i$, the companion argument of periastron $\omega_p$,
the longitude of the ascending node $\Omega$,
the periastron phase $\tau$, and $K$ for each
companion. We derive the companion mass and semi-major
axis for each posterior draw and fit a separate RV
zero point and jitter for each instrument.

To model the apparent motion of the system's barycenter,
we fit two position offsets at the Gaia reference epoch
(J2017.5), two proper motion components
($\mu_{\alpha *}$ and $\mu_\delta$), and the parallax
$\varpi$. We adopt the Gaussian stellar mass and
uniform parallax priors described in
Table~\ref{tab:stellar_inputs}. Following the suggestion
of T.~Brandt (private communication), we fit a single
Gaia along-scan jitter term per system with a log-uniform
prior from $10^{-4}$ to $10$~mas, which we add in
quadrature to the uncertainty of each transit.

We initialize each walker using a randomly selected
draw from the RV-only posterior, preserving correlations
among the orbital parameters. For the \texttt{radvel} posteriors, we convert the stellar argument of periastron to the companion convention, $\omega_p=(\omega_\star+\pi)\bmod 2\pi$, and convert
$T_c$ to the periastron phase $\tau$ relative to
MJD~58849. We draw $\cos i$ uniformly on $[-1,1]$
and $\Omega$ uniformly on $[0,2\pi)$. We initialize
the position offsets and proper motions by weighted
least squares, including the trial Gaia jitter in
the weights. This procedure is done to accelerate convergence while keeping the priors broad.

We sample the joint posterior using parallel-tempered
MCMC with \texttt{ptemcee} \citep{2016MNRAS.455.1919V}.
For all 14 systems, we use 20 temperatures, 1,000
walkers per temperature, and 10,000 steps per walker.
We save every tenth step and discard the first
5,000 steps as burn-in, retaining only the
lowest temperature ensemble for inference.
We assess convergence through inspection of
the walker traces and comparison of the posterior
medians between the first and second halves of the
retained chains. Across all 14 target planets, the
medians differ by at most 5.3\% of their respective
16th--84th percentile interval widths.

To quantify the precision of our sky position
predictions for the planets, we construct a two-dimensional density
map of the predicted planet positions for each fit
and smooth it with a Gaussian kernel. We evaluate
the density at each draw and construct contours
enclosing the highest density 68\% and 95\% of
the draws. We calculate the enclosed sky areas by
summing the areas of the grid cells within each
contour.

\subsection{Reflected light detectability and observing constraints}
\label{sec:detectability}

Our Roman Coronagraph Band~1 imaging shortlist comprises
14 of the 16 planets in our RV sample. For 47~UMa,
we simultaneously fit the orbits of planets~b, c, and~d,
since omitting either companion could bias the inferred
orbit and predicted sky position of planet~c. We evaluate
detectability only for planet~c because the median projected
separation of planet~b remains inside the narrow-field
inner working angle (155.6~mas) and planet~d
remains beyond the outer working angle (446.7~mas) throughout the
18-month planning interval.

\begin{deluxetable}{lccc}[t]
{\tablecaption{Adopted stellar masses and Gaia DR4 parallaxes for the 14 host stars in our RV sample.
\label{tab:stellar_inputs}}}
\tablehead{
    \colhead{System} &
    \colhead{$M_\star$ [$M_\odot$]} &
    \colhead{$\varpi_{\rm DR4}$ [mas]} &
    \colhead{Mass ref.}
}
\startdata
$\epsilon$~Eri  & $0.82 \pm 0.02$   & $310.9761 \pm 0.0831$ & 1 \\
$\upsilon$~And  & $1.294 \pm 0.041$ & $74.2146 \pm 0.0518$  & 2 \\
14~Her          & $0.98 \pm 0.04$   & $55.8193 \pm 0.0107$  & 3 \\
47~UMa          & $1.005 \pm 0.047$ & $72.0780 \pm 0.0373$  & 2 \\
55~Cnc~A        & $0.905 \pm 0.015$ & $79.4379 \pm 0.0268$  & 4 \\
$\pi$~Men       & $1.10 \pm 0.14$   & $54.5870 \pm 0.0346$  & 5 \\
HD~87883        & $0.810 \pm 0.091$ & $54.6121 \pm 0.0142$  & 5 \\
HD~114783       & $0.90 \pm 0.04$   & $47.4911 \pm 0.0142$  & 6 \\
HD~134987       & $1.093 \pm 0.047$ & $38.1830 \pm 0.0099$  & 2 \\
HD~154345       & $0.88 \pm 0.09$   & $54.7058 \pm 0.0066$  & 7 \\
HD~160691       & $1.13 \pm 0.02$   & $64.1238 \pm 0.0365$  & 8 \\
HD~190360       & $1.0 \pm 0.1$     & $62.5041 \pm 0.0141$  & 9 \\
HD~192310       & $0.844 \pm 0.028$ & $113.4822 \pm 0.0188$ & 2 \\
HD~217107       & $1.060 \pm 0.045$ & $49.7240 \pm 0.0236$  & 2
\enddata
\tablecomments{The stellar masses and quoted uncertainties give the
means and standard deviations of the Gaussian stellar mass priors.
For each system, we adopt a uniform parallax prior centered on the
Gaia DR4 parallax with a half-width of ten times its quoted
$1\sigma$ uncertainty
\citep{2016AA...595A...1G,gaiacollaboration2026gaiadatarelease4}.
For HD~87883 and HD~114783, both quantities come from the DR4
acceleration solution. For the other systems, both come from the
main catalog. The fits use the unrounded values.}
\tablerefs{
(1) \citet{2021AJ....162..181L}, also adopted by
\citet{2026AJ....172..292L}.
(2) \citet{2021ApJS..255....8R}.
(3) \citet{2021ApJ...922L..43B}.
(4) \citet{2011ApJ...740...49V}.
(5) \citet{2022ApJS..262...21F}.
(6) \citet{2023AA...678A.107P}.
(7) \citet{2023RAA....23e5022X}.
(8) \citet{2022AJ....163..295B}.
(9) \citet{2021MNRAS.507.2856F}.}
\end{deluxetable}

We predict the planet-to-star flux ratio using the
reflected light spectral grid of \citet{2018AJ....156..158B},
computed with a precursor to the Planetary Intensity Code
for Atmospheric Scattering Observations (PICASO)
\citep{2019ApJ...878...70B}. We compare these predictions
with those from a Lambertian phase function.

For the initial PICASO forecasts, we draw 20,000 orbital
realizations per planet from the posteriors available in
\texttt{roman-planets-table}, preserving correlations
among fitted parameters. For 13 of the 14 planets, we use RV-only posteriors and assume isotropically distributed orbital orientations, drawing $\cos i$ uniformly on $[-1,1]$ and $\Omega$
uniformly on $[0,2\pi)$. We derive the planet mass
from the minimum mass and sampled inclination and
calculate the semi-major axis using Kepler's third law.

For 14~Her~b, we adopt the masses and orientations
from the retrograde solution of \citet{2025ApJ...988L..18B},
which accounts for approximately 75\% of their
\texttt{orbitize!} posterior draws. An independent
analysis incorporating Gaia DR2 astrometry also favors
the retrograde solution \citep{2025RNAAS...9..187X}.

We propagate draws from the RV-only and joint orbital
posteriors to each observing epoch. For multiplanet
systems, we use Jacobi coordinates, in which each
planet's orbit is defined relative to the barycenter
of the star and all interior companions. Accordingly,
when deriving each planet's semi-major axis from
Kepler's third law, we include the combined mass of
the star, the planet, and all interior companions.

At each epoch, we solve Kepler's equation and convert
the resulting positions to coordinates relative to the
host star. We use the sampled parallax to convert the
sky-plane offsets to angular units. The projected
angular separation and phase angle are given by
\begin{equation}
    \rho=\sqrt{(\Delta\alpha\cos\delta_\star)^2+
    (\Delta\delta)^2},
    \qquad \alpha_{\rm ph}=\arccos(z/r),
\end{equation}
where $\Delta\alpha$ and $\Delta\delta$ are the offsets
of the planet relative to the star in right ascension
and declination, respectively, and $\delta_\star$ is
the stellar declination. The quantity $r$ is the
three-dimensional planet--star distance and $z$ is
the line-of-sight component of that displacement, which is defined as positive away from the observer.

We consider the two Band~1 imaging modes described by
\citet{2025JATIS..11b1403R}. We adopt a central wavelength
of $\lambda=575$~nm and a nominal 10\% bandwidth spanning
546.25--603.75~nm. We use the inner and outer working
angles (IWA and OWA) implemented in \texttt{corgietc}
v1.6.0, with a telescope pupil diameter of $D=2.363$~m.
For $\epsilon$~Eri, we use the wide-field shaped pupil
coronagraph, with an IWA of $6.0\lambda/D$ and an OWA
of $19.8\lambda/D$ (301.1 and 993.8~mas). The latter
is slightly smaller than the $20.1\lambda/D$
(1008.8~mas) OWA reported by
\citet[][Table~1]{2025JATIS..11b1403R}, defined at
half the peak off-axis throughput. We adopt the
\texttt{corgietc} working angles throughout to maintain
consistency with our exposure time calculations.
For the remaining targets, we use the narrow-field
hybrid Lyot coronagraph, with an IWA of $3.1\lambda/D$
and an OWA of $8.9\lambda/D$ (155.6 and 446.7~mas).

For $\epsilon$~Eri~b, we also evaluate Band~4
wide-field imaging at a central wavelength of
825~nm. We average the PICASO spectra over
775.5--874.5~nm, following the 12\% fractional
bandwidth adopted in \texttt{roman-planets-table},
and use the native 10\% Band~4 mode in
\texttt{corgietc} for the exposure time calculations.
We retain the same orbital draws and cloud
prescriptions in both bands.

We assign each orbital posterior draw a planet radius using the Forecaster mass--radius relation \citep{2017ApJ...834...17C} as modified by \citet{2020AJ....160...84G}, which adopts $R_p=1\,R_{\rm J}$ for $1\,M_{\rm J}\leq M_p<0.08\,M_\odot$. The band-averaged flux ratio is
\begin{equation}
    q_B(t) \equiv
    \left\langle\frac{F_p}{F_\star}\right\rangle_B
    =\left(\frac{R_p}{r(t)}\right)^2
    \left\langle A_g(\lambda)
    \Phi\!\left(\alpha_{\rm ph}(t),\lambda\right)
    \right\rangle_B,
\end{equation}
where $A_g$ is the geometric albedo, $\Phi$ is the phase
function, and the brackets denote a band average.

For the PICASO calculation, we adopt the stellar
metallicity from \texttt{roman-planets-table}%
\footnote{\url{https://github.com/clarissardoo/roman-planets-table}} as a proxy for the planetary atmospheric metallicity and
select the nearest available grid value. At each epoch,
we select the nearest equivalent irradiation distance,
$r/\sqrt{L_\star/L_\odot}$. We interpolate in phase angle
and wavelength using bivariate splines and approximate
the band-averaged flux ratio by integrating over 100
uniformly spaced wavelengths and dividing by the bandwidth.

We approximate the filter transmission as uniform within
each bandpass. To assess this approximation, we compare
normalized uniform and transmission-weighted averages
using the laboratory filter transmission curves distributed
with \texttt{corgidrp} \footnote{\url{https://github.com/roman-corgi/corgidrp}}. For the three first semester targets on 2027 January~1, the median predicted Band~1 flux ratios differ by less
than 0.6\%, and the Band~4 flux ratio for $\epsilon$~Eri~b
differs by less than 0.1\%.

We retain a single cloud prescription across all epochs for a given orbital realization. The sedimentation parameter
$f_{\rm sed}$ describes the efficiency of particle
sedimentation relative to vertical mixing, with smaller values
producing vertically extended clouds with smaller particles and larger values producing thinner clouds with larger
particles. Following the distribution implemented in
\texttt{corgidb}, the Python package for the Roman
Coronagraph Instrument Target Database \footnote{\url{https://github.com/roman-corgi/corgidb}},
we sample the grid labels $0$, $0.01$, $0.03$, $0.1$,
$0.3$, $1$, $3$, and $6$ with respective probabilities
of 9.9, 0.1, 0.5, 1.0, 2.5, 28, 30, and 28\%, where
$0$ denotes a cloud-free atmosphere
\citep{savransky2019exploration}. This distribution
favors moderate sedimentation efficiencies characteristic
of mature giant planets, with Jupiter having a nominal
$f_{\rm sed}\sim3$.

In order to assess the sensitivity of our detectability forecasts to the assumed geometric albedo, we consider two Lambertian
models with fixed Band~1 geometric albedos of $A_g=0.20$
and $0.40$. Both values are lower than Jupiter's geometric
albedo of $A_g=0.54$ in the Johnson $V$ band
\citep{2017Icar..282...19M}. We use
\begin{equation}
    \Phi_{\rm L}(\alpha_{\rm ph})=
    \frac{\sin\alpha_{\rm ph}
    +(\pi-\alpha_{\rm ph})\cos\alpha_{\rm ph}}{\pi},
\end{equation}
with $\alpha_{\rm ph}$ in radians.

For orbital realizations within the working angles,
we pass the projected separation $\rho$ and planet--star
magnitude difference $\Delta m_B=-2.5\log_{10}q_B$
to the Roman Coronagraph exposure time calculator,
\texttt{corgietc} \citep{2026arXiv260817152S,2023JATIS...9c4007N},
to calculate the integration time required to reach
a signal-to-noise ratio (SNR) of 5. We define the
detection probability as the fraction of all posterior
draws that satisfy both the working angle and SNR
requirements within the adopted exposure time.

We evaluate each realization under two instrument
performance scenarios. The optimistic scenario uses
contrast predictions from simulations of the coronagraph
design, while the conservative scenario uses contrast
estimates from thermal vacuum tests of the flight
instrument \citep{2026arXiv260817152S}.

\begin{sidewaysfigure*}[p]
    \centering
    \includegraphics[width=\linewidth]{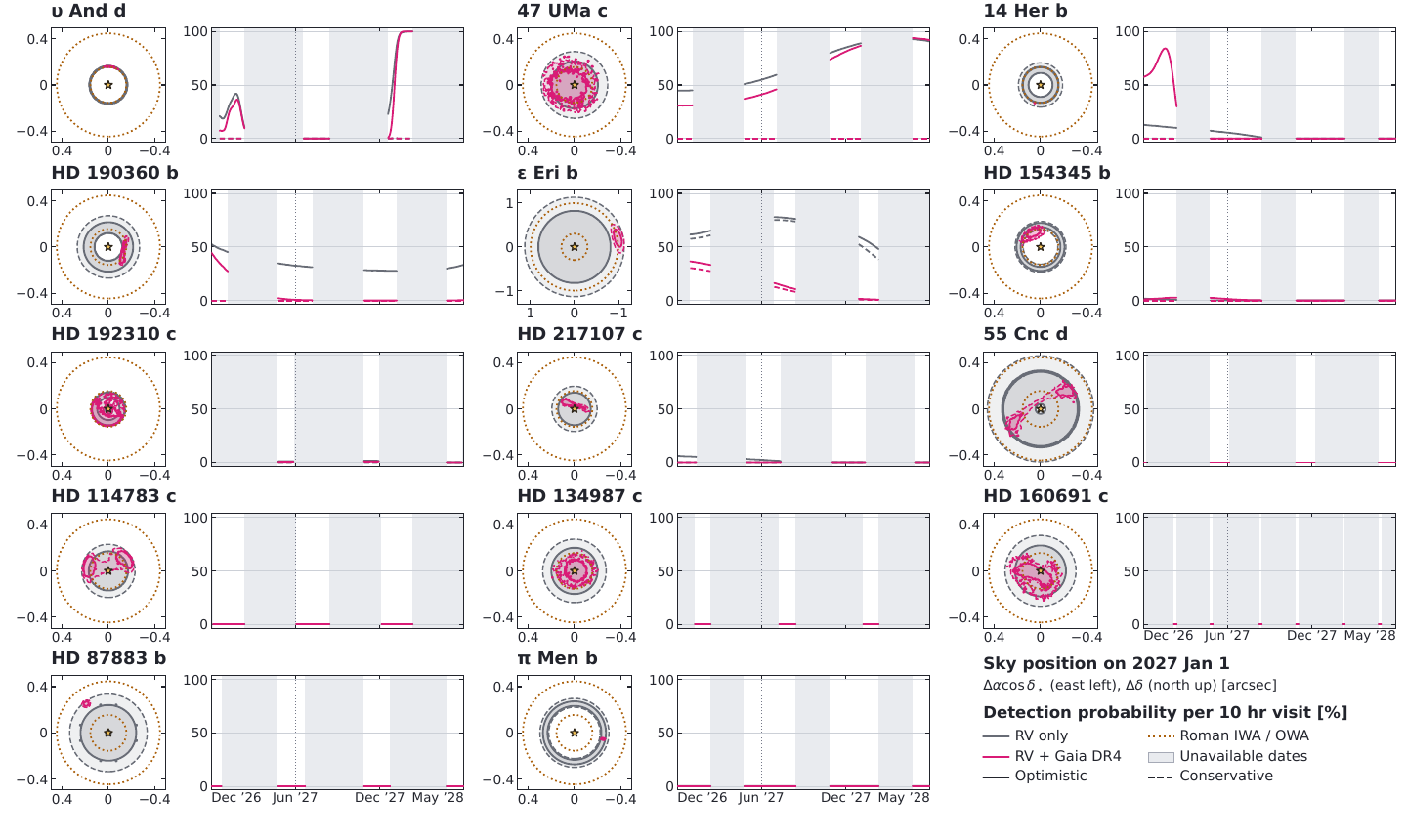}
    \caption{Roman Band~1 forecasts for the 14 shortlisted planets
    from 2026 December~1 through 2028 May~31. For each planet, the left panel shows the predicted sky position on 2027 January~1 from RVs alone (gray) and RVs combined
    with Gaia DR4 astrometry (pink). Solid and dashed contours enclose
    68\% and 95\% of the posterior, respectively. North is up and east
    is to the left. The star marks the host, and the dotted circles
    mark the inner and outer working angles. The right panel shows the
    fraction of posterior draws reaching $\mathrm{SNR}=5$ in a 10~hr
    exposure under optimistic (solid) and conservative (dashed)
    performance. Gray shading marks dates excluded by solar elongation
    or the adopted Galactic Bulge survey schedule. The vertical dotted
    line marks 2027 June~1, after the first six months. We adopt
    wide field imaging at 300~zodi for $\epsilon$~Eri~b and
    narrow field imaging at 1~zodi for the other targets. For 14~Her~b, the joint fit also includes JWST relative astrometry of planet~c.}
    \label{fig:shortlist_18months}
\end{sidewaysfigure*}
We compute the exozodiacal background using the EXOSIMS
prescription \citep{2016JATIS...2a1006S}. The dust level
$N_{\rm zodi}$ scales the reference surface brightness linearly.
For a solar twin, the 1 zodi normalization corresponds to a
$V$ band surface brightness of $22~\mathrm{mag\,arcsec^{-2}}$ at
1~au \citep[Appendix~C]{2014ApJ...795..122S}. For each orbital draw
and epoch, the exozodiacal photon surface brightness supplied to
\texttt{corgietc} is
\begin{equation}
    J_{\rm EZ} = N_{\rm zodi}\,J_{{\rm EZ},0}\,f_\beta(i)
    \left(\frac{1~\mathrm{au}}{r}\right)^2,
    \label{eq:exozodi_brightness}
\end{equation}
where $J_{{\rm EZ},0}$ is the 1 zodi reference photon surface
brightness at 1~au for the host star and observing band,
$f_\beta(i)$ is the EXOSIMS inclination correction evaluated at
the planet's orbital inclination, and $r$ is the instantaneous
star--planet distance. For $\epsilon$~Eri, we adopt $N_{\rm zodi}=300$ based on the exozodiacal dust level of $297\pm56$~zodi inferred from mid-infrared nulling interferometry with the Large
Binocular Telescope Interferometer (LBTI) as part of the
HOSTS survey \citep{2020AJ....159..177E}. This measurement
constrains the dust content in the stellar habitable zone and
the dust surface density at the orbital separation
of $\epsilon$~Eri~b remains uncertain. We explore the
sensitivity of our forecasts to this assumption in
Section~\ref{sec:discussion_sensitivity}. For the remaining
targets, we adopt a fiducial $N_{\rm zodi}=1$.
\par
The 18-month comparison in Figure~\ref{fig:shortlist_18months} uses a 10~hr exposure for every target. For the individual selected system forecasts, we use PICASO with a 10~hr
exposure for $\epsilon$~Eri~b, a 20~hr exposure for $\upsilon$~And~d, and  a 30.75~hr exposure for 14~Her~b.

We evaluate the forecasts at daily epochs from
2026 December~1 through 2028 May~31, with the first
six months corresponding to the initial observing
semester. We restrict observations to dates when the solar elongation of the host star lies between $54^\circ$ and $126^\circ$, consistent with Roman's field of regard.%
\footnote{\url{https://roman-docs.stsci.edu/roman-instruments/the-wide-field-instrument/observing-with-the-wfi/wfi-quick-reference}}
We further assume that the Roman Coronagraph is unavailable
during the seasons of the Wide Field
Instrument's Galactic Bulge Time Domain Survey
\citep{GBTDS-RomanWFI_2025arXiv250510574O}. For the
18-month forecasts, we adopt three exclusion intervals: 
2027 February~12 through April~24, 2027 August~15 through
October~27, and 2028 February~11 through April~23,
inclusive. These intervals approximate the provisional
mission schedule and are subject to change.%
\footnote{\url{https://roman-docs.stsci.edu/roman-community-defined-surveys/roman-observations-in-the-first-two-years-of-science-operations}}

\section{Results}
\label{sec:results}
\label{sec:system_context}

\subsection{Selected targets and observing windows}
\label{sec:target_selection}

\label{sec:selected_targets}

\begingroup
\setlength{\tabcolsep}{2pt}
\renewcommand{\arraystretch}{1.3}
\begin{deluxetable*}{lccccccccc}[!t]
\tabletypesize{\footnotesize}
\tablewidth{\textwidth}
\tablecaption{Joint orbital constraints for the 14 Roman Coronagraph
imaging targets.\label{tab:joint_orbital_elements}}
\tablehead{
    \colhead{Planet} & \colhead{$P$} &
    \colhead{$a_{\rm rel}$} & \colhead{$e$} &
    \colhead{$i$} & \colhead{$\Omega$} &
    \colhead{$\omega_p$} & \colhead{$\tau$} &
    \colhead{$K$} & \colhead{$M_p$} \\
    \colhead{} & \colhead{(days)} & \colhead{(au)} &
    \colhead{} & \colhead{(deg)} & \colhead{(deg)} &
    \colhead{(deg)} & \colhead{} &
    \colhead{(m\,s$^{-1}$)} & \colhead{($M_{\rm Jup}$)}
}
\startdata
$\epsilon$~Eri~b &
    $2688\pm18$ &
    $3.543\pm0.033$ &
    $0.088\pm0.042$ &
    $31.2^{+3.2}_{-2.8}$ &
    $189.0^{+5.4}_{-5.5}$ &
    $287^{+29}_{-35}$ &
    $0.501^{+0.081}_{-0.097}$ &
    $10.74^{+0.53}_{-0.54}$ &
    $1.237^{+0.092}_{-0.090}$ \\
$\upsilon$~And~d &
    $1280.99\pm0.73$ &
    $2.520^{+0.026}_{-0.027}$ &
    $0.3144^{+0.0091}_{-0.0089}$ &
    $102.0^{+7.1}_{-7.7}$ &
    $350.5^{+11.6}_{-10.9}$ &
    $71.6\pm1.9$ &
    $0.1370^{+0.0049}_{-0.0047}$ &
    $66.07^{+0.64}_{-0.66}$ &
    $4.10^{+0.16}_{-0.13}$ \\
14~Her~b &
    $1766.86\pm0.55$ &
    $2.850\pm0.036$ &
    $0.3666^{+0.0031}_{-0.0032}$ &
    $137.70\pm0.36$ &
    $210.39^{+0.66}_{-0.64}$ &
    $202.36\pm0.51$ &
    $0.7680\pm0.0013$ &
    $89.67^{+0.38}_{-0.39}$ &
    $7.32\pm0.19$ \\
47~UMa~c &
    $2290\pm14$ &
    $3.409\pm0.055$ &
    $0.246^{+0.056}_{-0.069}$ &
    $85^{+32}_{-31}$ &
    $334^{+82}_{-92}$ &
    $265^{+16}_{-15}$ &
    $0.581^{+0.041}_{-0.039}$ &
    $7.66^{+0.38}_{-0.39}$ &
    $0.53^{+0.12}_{-0.05}$ \\
55~Cnc~d &
    $5045^{+12}_{-11}$ &
    $5.580^{+0.029}_{-0.027}$ &
    $0.0897^{+0.0082}_{-0.0078}$ &
    $61.9^{+60.0}_{-8.4}$ &
    $25.6^{+17.3}_{-7.7}$ &
    $100.1\pm3.7$ &
    $0.0146^{+0.0114}_{-0.0109}$ &
    $43.27^{+0.45}_{-0.43}$ &
    $4.07^{+0.25}_{-0.35}$ \\
$\pi$~Men~b &
    $2088.93^{+0.33}_{-0.34}$ &
    $3.31^{+0.13}_{-0.15}$ &
    $0.64270^{+0.00093}_{-0.00092}$ &
    $62.50^{+0.65}_{-0.66}$ &
    $275.76^{+0.87}_{-0.86}$ &
    $150.78^{+0.22}_{-0.21}$ &
    $0.77980^{+0.00017}_{-0.00016}$ &
    $193.49\pm0.39$ &
    $11.28^{+0.93}_{-0.98}$ \\
HD~87883~b &
    $3280^{+25}_{-24}$ &
    $4.04^{+0.15}_{-0.16}$ &
    $0.7060^{+0.0080}_{-0.0078}$ &
    $154.0^{+1.4}_{-1.5}$ &
    $315.6^{+2.8}_{-2.9}$ &
    $110.9\pm1.3$ &
    $0.4262^{+0.0046}_{-0.0045}$ &
    $50.19^{+0.74}_{-0.72}$ &
    $5.16\pm0.46$ \\
HD~114783~c &
    $4420^{+103}_{-91}$ &
    $5.09^{+0.11}_{-0.10}$ &
    $0.083\pm0.041$ &
    $90^{+51}_{-50}$ &
    $194\pm19$ &
    $3^{+26}_{-30}$ &
    $0.342^{+0.070}_{-0.084}$ &
    $9.49\pm0.42$ &
    $1.01^{+0.23}_{-0.21}$ \\
HD~134987~c &
    $6375^{+118}_{-114}$ &
    $6.93\pm0.13$ &
    $0.095^{+0.030}_{-0.031}$ &
    $91\pm15$ &
    $257^{+98}_{-99}$ &
    $108\pm17$ &
    $0.930^{+0.051}_{-0.050}$ &
    $11.02^{+0.27}_{-0.26}$ &
    $1.091^{+0.068}_{-0.051}$ \\
HD~154345~b &
    $3177\pm31$ &
    $4.06^{+0.13}_{-0.14}$ &
    $0.052\pm0.026$ &
    $96.4\pm4.0$ &
    $199^{+17}_{-14}$ &
    $126^{+25}_{-30}$ &
    $0.791^{+0.067}_{-0.085}$ &
    $16.19\pm0.40$ &
    $1.084^{+0.078}_{-0.079}$ \\
HD~160691~c &
    $4040^{+19}_{-18}$ &
    $5.177^{+0.034}_{-0.035}$ &
    $0.029^{+0.010}_{-0.011}$ &
    $84^{+26}_{-24}$ &
    $156^{+31}_{-29}$ &
    $267^{+20}_{-19}$ &
    $0.611^{+0.057}_{-0.055}$ &
    $21.79^{+0.21}_{-0.22}$ &
    $1.96^{+0.30}_{-0.09}$ \\
HD~190360~b &
    $2887.8\pm4.5$ &
    $3.97^{+0.13}_{-0.14}$ &
    $0.3279\pm0.0083$ &
    $100.1^{+14.3}_{-26.1}$ &
    $260.2^{+6.6}_{-7.1}$ &
    $191.5\pm1.5$ &
    $0.1510^{+0.0043}_{-0.0042}$ &
    $22.74\pm0.27$ &
    $1.59^{+0.14}_{-0.12}$ \\
HD~192310~c &
    $551.5^{+3.4}_{-3.3}$ &
    $1.244\pm0.015$ &
    $0.113^{+0.065}_{-0.063}$ &
    $97^{+40}_{-43}$ &
    $139^{+78}_{-71}$ &
    $300^{+58}_{-50}$ &
    $0.59^{+0.17}_{-0.15}$ &
    $1.81\pm0.12$ &
    $0.076^{+0.037}_{-0.011}$ \\
HD~217107~c &
    $5135\pm13$ &
    $5.951^{+0.083}_{-0.086}$ &
    $0.3943^{+0.0065}_{-0.0064}$ &
    $71.5^{+32.6}_{-10.6}$ &
    $341.5^{+6.5}_{-5.5}$ &
    $24.8\pm1.2$ &
    $0.4287^{+0.0042}_{-0.0043}$ &
    $52.98\pm0.66$ &
    $4.65^{+0.36}_{-0.28}$
\enddata
\tablecomments{
We report marginal posterior medians and central
68\% credible intervals (16th--84th percentiles). All fits combine RVs with Gaia DR4 along-scan astrometry. The 14~Her fit also includes JWST relative astrometry of planet~c. We derive the relative semi-major axis $a_{\rm rel}$ and planet mass $M_p$ for each draw. Here $\Omega$ is the longitude of the ascending node, $\omega_p$ is the planet's argument of periastron, and $K$ is the stellar RV semi-amplitude. We define $\tau=[(T_{\rm peri}-58849)/P]\bmod 1$,
with $T_{\rm peri}$ in MJD and $P$ in days. We unwrap
$\Omega$, $\omega_p$, and $\tau$ about their circular means
before computing percentiles.
}
\end{deluxetable*}
\endgroup

Table~\ref{tab:joint_orbital_elements} summarizes the
joint orbital constraints for all 14 shortlisted planets.
Figure~\ref{fig:shortlist_18months} compares their
RV-only and joint detectability forecasts over the
18-month planning interval. All 14 host stars in our sample also appear in the Habitable Worlds Observatory (HWO) Target Stars and
Systems 2025 (TSS25) catalog \citep{2025PASP..137j4402T}.
Eight are classified as Tier~1 targets, five as Tier~2,
and one as Tier~3. Among the three first semester Roman
Coronagraph targets, $\epsilon$~Eri and $\upsilon$~And
are Tier~1 stars, while 14~Her is a Tier~2 star.
The orbital constraints presented here can therefore
also inform future HWO observing strategies for systems
hosting known giant planets. Our initial detectability forecasts helped inform the Roman Coronagraph Community Participation Program's selection of $\epsilon$~Eri~b, $\upsilon$~And~d, and
14~Her~b as first semester reflected light targets
\citep[their Table~2]{2026SPIE14145E..0UW}. We examine
these three planets in detail below.
\par
The timing of observations is particularly important for
14~Her~b. In the joint forecast, its median projected
separation falls inside the narrow field inner working
angle in early February 2027. By July~1, none of the
posterior draws lies between the working angles. For
47~UMa~c, the fraction of draws between the working
angles rises from $47\%$ on 2027 June~1 to $94\%$ on
2028 January~1. These differences favor an early
observation of 14~Her~b and a later visit to 47~UMa~c
(Figure~\ref{fig:shortlist_18months}).

The RV + Gaia DR4 forecasts favor an early observation of
$\epsilon$~Eri~b. As the planet moves farther beyond the
$0.994$~arcsec wide field outer working angle, the fraction of
draws between the working angles falls from $36\%$ on 2027
January~1 to $16\%$ when the star becomes observable again on
June~29, and to $1\%$ on 2028 January~1.

For $\upsilon$~And~d, the joint forecast favors a second observing opportunity in January 2028. The optimistic 10~hr detection probability peaks at $36\%$ in January 2027. By early July, the median projected separation has fallen to 48~mas, well inside the 156~mas narrow field inner working angle. By late January 2028, the median separation increases to 169~mas and the optimistic detection probability reaches $100\%$. Under conservative performance, the probability remains below $1\%$ throughout the entire window. 

\subsection{\texorpdfstring{$\epsilon$}{Epsilon}~Eridani~b}
\label{sec:target_eps_eri_b}
\begin{figure*}[!t]
    \centering
    \includegraphics[width=0.95\textwidth]{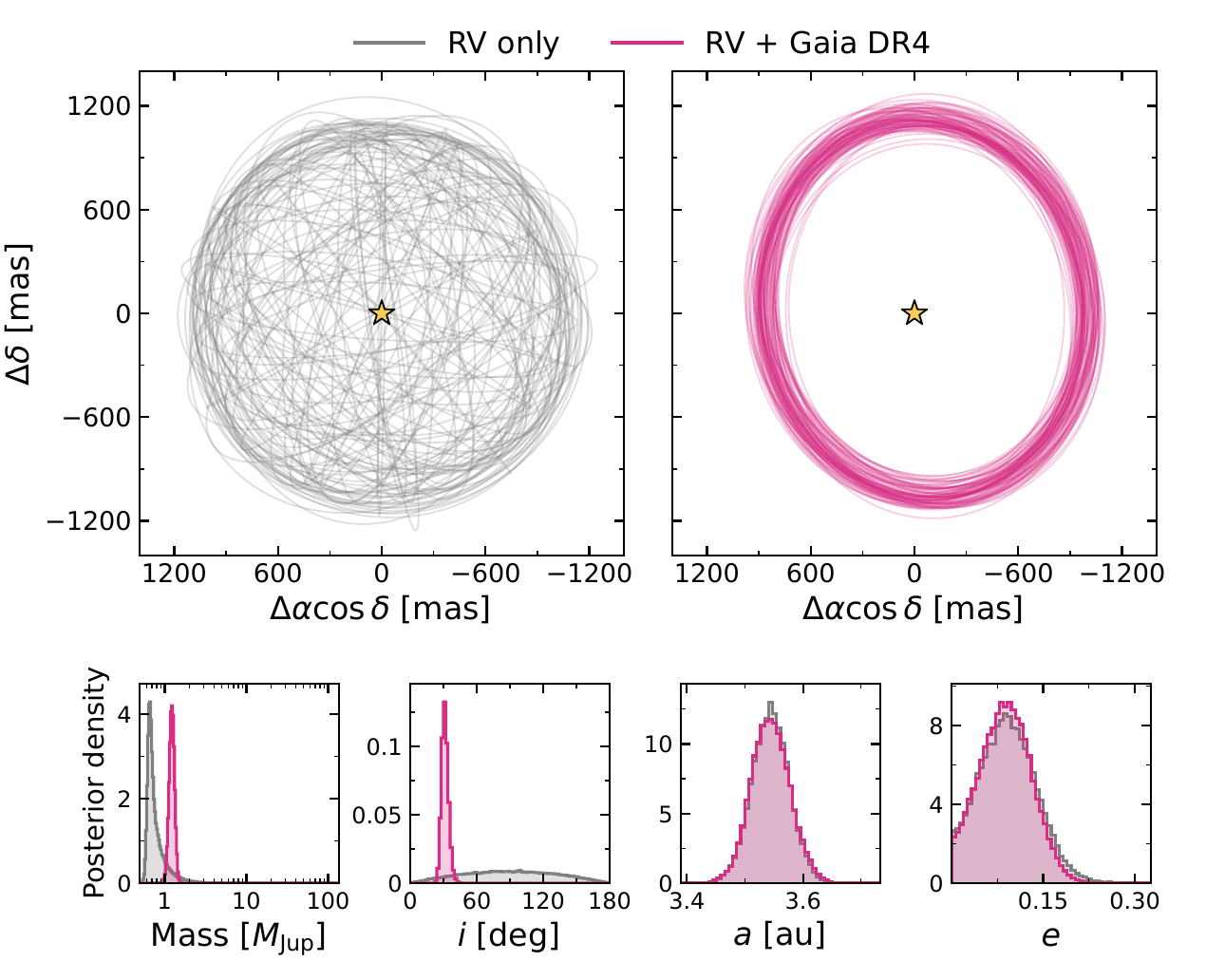}
    \caption{Orbital constraints for $\epsilon$~Eridani~b from RVs alone (gray) and from RVs combined with Gaia DR4 astrometry
    (pink). The upper panels show 90 posterior draws from each fit. In the joint fit panel, blue points mark the predicted planet position on 2027 January~1 for each plotted orbit. Dotted circles in both panels mark the inner and outer working angles of the adopted Roman Band~1 mode.  The lower panels
    show the posterior distributions of planet mass, inclination,
    semi-major axis, and eccentricity. For the RV-only case, the mass distribution reflects the adopted isotropic inclination prior. The astrometry constrains the orbital orientation and
    narrows the range of planet masses consistent with the RVs.}
    \label{fig:eps_eri_orbits}
\end{figure*}
\begin{figure*}[!t]
    \centering
    \includegraphics[width=\textwidth]{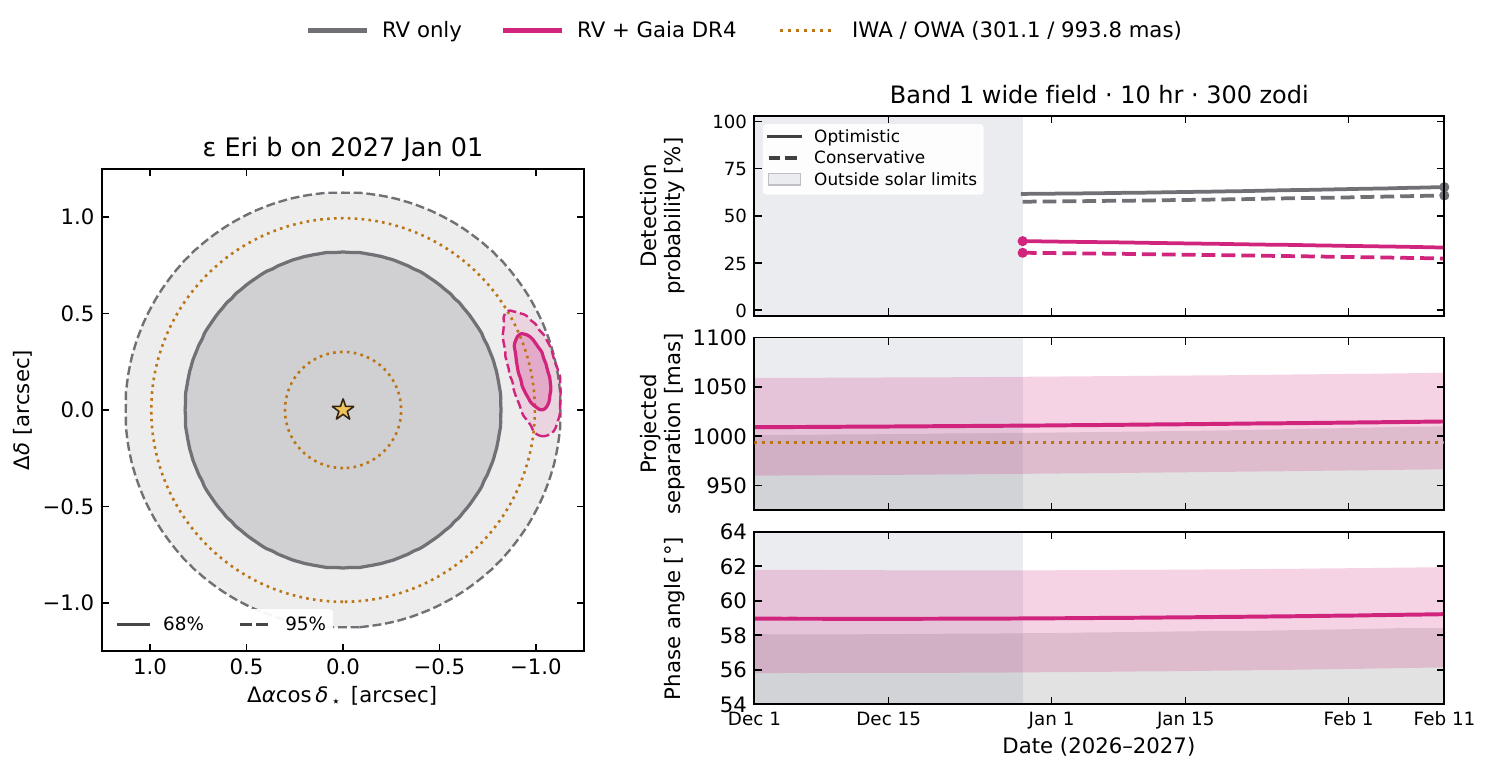}
    \caption{Predicted sky position and Band~1 detectability of
    $\epsilon$~Eri~b from RVs alone (gray) and RVs combined with
    Gaia DR4 astrometry (pink). The left panel shows the
    68\% (solid) and 95\% (dashed) sky position contours on 2027
    January~1, with north up and east to the left. The star marks
    the host, and the dotted circles mark the 0.301 and 0.994~arcsec
    working angles of the wide field mode. The top right panel shows
    the probability of reaching $\mathrm{SNR}=5$ in 10~hr at 300~zodi
    under optimistic (solid) and conservative (dashed) performance.
    Dots mark each curve's maximum on eligible dates. Gray shading
    marks the solar exclusion before 2026 December~29. The curves
    end on 2027 February~11, the last day before the adopted Galactic
    Bulge survey exclusion. The middle right panel shows the planet's separation with time during those dates relative to the outer working angle. The bottom right panel shows the planet's phase angle with time.}
    \label{fig:eps_eri_sky_detectability}
\end{figure*}

$\epsilon$~Eridani~b was first reported by
\citet{2000ApJ...544L.145H}, who identified a roughly
seven year periodic signal in nearly two decades of RV
measurements. The proximity of the host star
($d \simeq 3.2$~pc) and the planet's characteristic angular
separation of approximately $1\arcsec$ made the system an
early target for direct imaging. The planetary interpretation was later questioned by \citet{2012ApJS..200...15A}, who found that the inclusion of HARPS measurements shifted the planet's orbital period and suggested that stellar activity cycles could account for the observed RV variability.
\citet{2016PASP..128k4401H} recovered the RV signal and found no correlation between the Keck RVs and the Ca~II H and K activity indicators, strengthening the planetary interpretation. \citet{2019AJ....157...33M} subsequently combined an extended RV time series with Keck/NIRC2 imaging upper limits to constrain the planet's mass and nearly circular orbit at approximately 3.5~AU.
\par
The planet's mass and orbital orientation have also been
investigated using HST/FGS and Hipparcos astrometry
\citep{2006AJ....132.2206B,2011A&A...527A.140R,2022RNAAS...6...45B}. \citet{2021AJ....162..181L} incorporated Hipparcos and Gaia
astrometry and additional imaging limits, improving
constraints on the orbital orientation and predicted
position of the planet. \citet{2023MNRAS.525..607F}
subsequently combined RVs with Hipparcos and multiple Gaia
data releases to refine the orbital solution.
\citet{2025AJ....170..301T} performed a joint reanalysis
and cross-validation of RV measurements, Hipparcos and
HST/FGS astrometry, and Gaia DR2 and DR3 measurements,
finding a planet of approximately 1 $M_{J}$ on a
nearly circular orbit.

More recently, JWST/NIRCam searches have placed increasingly
stringent limits on the planet's infrared emission
\citep{2025AJ....170..229L,2026AJ....171..225S}.
Using an updated stellar age and existing dynamical mass
constraints, \citet{2026AJ....171..225S} showed that the
NIRCam non-detection can be explained by enhanced atmospheric
metallicity and/or water ice clouds. The system also hosts
an extended debris disk. JWST/MIRI observations resolve its
warm dust component and confirm dust interior to the
planet's orbit \citep{2025AJ....170..244W}.

These observations motivate reflected light imaging with
Roman, which can further constrain the planet's atmosphere.
\citet{2026AJ....172..292L} jointly modeled RVs, absolute
astrometry, and JWST imaging to update the planet's orbital
and atmospheric constraints. They identified a low-SNR feature ($\mathrm{SNR}\sim 2$--3) in the second JWST/NIRCam F444W epoch at the predicted position of $\epsilon$~Eri~b. Models assuming chemical
equilibrium favor a planetary origin for this feature.
However, disequilibrium models could explain the non-detection case for the planet. Additional imaging epochs are needed
to confirm its planetary origin. The cloudy
atmospheres allowed by their analysis produce reflected
light fluxes within the expected sensitivity of the Roman
Coronagraph, making $\epsilon$~Eri~b a particularly
compelling target for the instrument.

\label{sec:results_eps_eri_b}
For our RV-only fit, we supplement the 693 previously
compiled RV measurements with 56 binned velocities from
74 NEID exposures, extending the observational baseline
to 37.0~yr, from 1987 September to 2024 September.
The resulting fit yields an orbital period of
$P=2688^{+18}_{-17}$~days, an eccentricity of
$e=0.091^{+0.048}_{-0.047}$, and an RV semi-amplitude
of $K=10.63\pm0.55$~m~s$^{-1}$, consistent with
\citet[][Table~6]{2025AJ....170..343H}. We infer a
minimum planet mass of
$M_b\sin i=0.634^{+0.035}_{-0.034}\,M_{\rm Jup}$.
Adopting an isotropic inclination prior yields a planet
mass of $M_b=0.74^{+0.46}_{-0.10}\,M_{\rm Jup}$
(Figure~\ref{fig:eps_eri_orbits}).

The first observing window for $\epsilon$~Eri opens on
2026 December~29 and extends through 2027 February~11,
before the Galactic Bulge Time Domain Survey. We evaluate Band~1 wide-field imaging with an integration time of 10~hr and an exozodiacal dust level of 300~zodi.

On 2027 January~1, the RV-only forecast gives a projected
separation of $0.613^{+0.391}_{-0.368}$~arcsec, a phase
angle of ${31.3^{+26.8}_{-19.3}}^\circ$, and a
planet-to-star flux ratio of
$(7.1^{+1.7}_{-2.0})\times10^{-9}$. The unconstrained
longitude of the ascending node permits all position
angles. Approximately $62\%$ of the posterior draws
lie between the working angles, yielding detection
probabilities of $62\%$ and $58\%$ under optimistic
and conservative performance, respectively
(Figure~\ref{fig:eps_eri_sky_detectability}). Both
probabilities increase throughout the observing window,
reaching $65\%$ and $61\%$ on February~11.

We then combine the 749 RV measurements with 67 Gaia
DR4 along-scan transits. We adopt this joint solution
for our primary detectability forecast. The joint fit
yields $P=2688\pm18$~days, $e=0.088\pm0.042$, and
$a=3.543\pm0.033$~AU. Gaia astrometry constrains the
orbital inclination to $i={31.2^{+3.2}_{-2.8}}^\circ$
and the longitude of the ascending node to
$\Omega={189.0^{+5.4}_{-5.5}}^\circ$, yielding a
dynamical mass of $M_b=1.24\pm0.09\,M_{\rm Jup}$
(Figure~\ref{fig:eps_eri_orbits}).

The addition of Gaia astrometry substantially changes
the predicted observing geometry. On 2027 January~1,
the joint fit localizes the planet northwest of the
star, with median offsets of
$(\Delta\alpha\cos\delta_\star,\Delta\delta)=
(-0.983,+0.197)$~arcsec. The projected separation increases to
$1.011^{+0.050}_{-0.049}$~arcsec at a position
angle (PA) of ${281.3^{+7.9}_{-7.7}}^\circ$
east of north. The phase angle increases to
${59.0^{+2.8}_{-3.1}}^\circ$, near the minimum
allowed by the inferred orbital inclination. The corresponding Band~1 planet-to-star flux ratio is $(5.57\pm0.94)\times10^{-9}$.

Despite the improved localization, $64\%$ of the
joint posterior draws lie beyond the $0.994$~arcsec
outer working angle. Under optimistic performance,
every draw between the working angles reaches
$\mathrm{SNR}=5$ in 10~hr, making the outer working
angle the primary limitation on detectability.
The resulting detection probabilities are $36\%$
and $30\%$ under optimistic and conservative
performance, respectively (Figure~\ref{fig:eps_eri_sky_detectability}).

In contrast to the RV-only forecast, the joint
forecast favors the beginning of the observing window.
The detection probabilities peak on 2026 December~29
at $37\%$ and $30\%$ under optimistic and conservative
performance, respectively. By 2027 February~11, the
median projected separation reaches
$1.015\pm0.049$~arcsec, with median offsets of
$(-0.964,+0.293)$~arcsec, and the detection
probabilities decrease to $33\%$ and $27\%$.

Given the long RV baseline, we also assess the effect
of the changing light travel time to $\epsilon$~Eri.
\citet{2025AJ....170..301T} estimate that the light
travel time to the system increased by 19~hr between
1980 and 2020. Assuming a linear increase at this
rate, we re-weight our joint posterior using the
corrected RV epochs. The median orbital period
decreases by only 0.15~days, compared with our
uncertainty of 18~days.

Appendix~\ref{app:diagnostics_eps_eri} presents the
joint fit diagnostics. Given the proximity of
$\epsilon$~Eri~b to the Band~1 outer working angle,
its predicted detectability is particularly sensitive
to the adopted RV data set. On 2027 January~1,
repeating the joint fit using the Gaia team's
compilation of 627 RVs
(Appendix~\ref{app:eps_eri_gaia_rvs}) or excluding
all 97 HARPS measurements from our sample
(Appendix~\ref{app:eps_eri_harps}) yields median
projected separations of 0.935 and 0.982~arcsec,
respectively. Both lie within the outer working
angle, increasing the fraction of posterior draws
between the working angles from $36\%$ to $90\%$
and $58\%$, respectively. These alternative orbital
solutions suggest that $\epsilon$~Eri~b may be
substantially more detectable in Band~1 than our
adopted forecast implies.

\subsubsection{Band~4 imaging of \texorpdfstring{$\epsilon$}{Epsilon}~Eridani~b}
\label{sec:eps_eri_band4}
The proximity of $\epsilon$~Eri~b to the Band~1 outer
working angle motivates consideration of Band~4
wide-field imaging. All draws from the joint fit fall
between the Band~4 working angles of 0.432 and
1.426~arcsec at every daily epoch from 2026 December~1
through 2028 May~31. On 2027 January~1, switching
from Band~1 to Band~4 increases the predicted detection
probability in 10~hr at 300~zodi from $36\%$ to $66\%$
under optimistic performance and from $30\%$ to $36\%$
under conservative performance.

\begin{figure*}[!t]
    \centering
    \includegraphics[width=\textwidth]{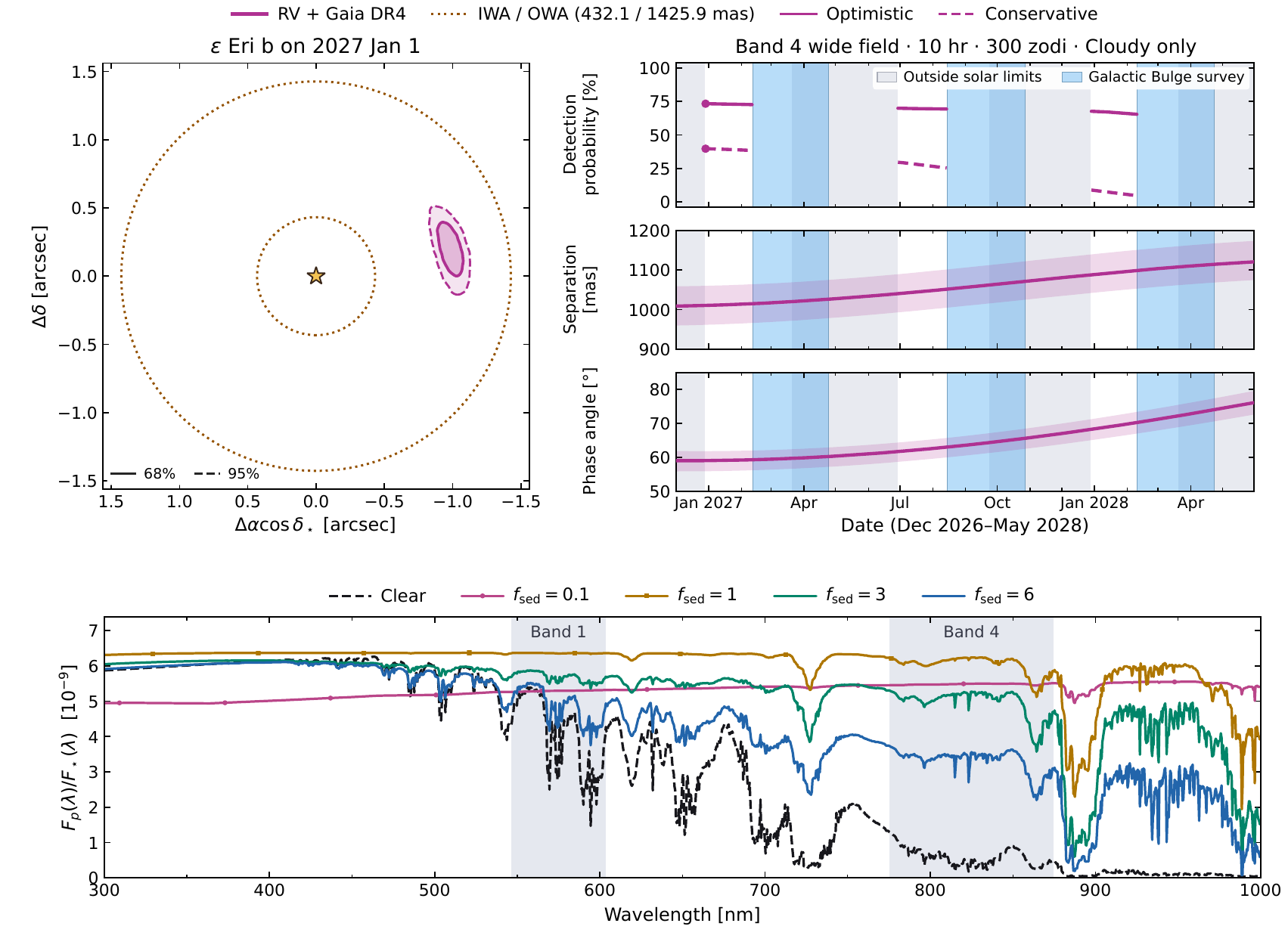}
 \caption{Roman Coronagraph Band~4 wide-field forecasts
for $\epsilon$~Eridani~b from the joint RV + Gaia DR4
fit. The sky position, projected separation, and phase
angle panels follow the conventions of
Figure~\ref{fig:eps_eri_sky_detectability}.
The upper right panel shows detection probabilities
for cloudy atmospheres only, assuming 10~hr at
300~zodi under optimistic (solid) and conservative
(dashed) performance. Gray and blue shading indicate
solar elongation and Galactic Bulge Time Domain Survey
exclusions, respectively. The bottom panel compares
PICASO spectra for a clear atmosphere and four
$f_{\rm sed}$ values at the median orbital geometry
on 2027 January~1 ($\alpha_{\rm ph}=59.0^\circ$,
$r=3.81$~AU, $R_p=1\,R_{\rm Jup}$). Gray shading
marks the Band~1 and Band~4 averaging intervals.}
    \label{fig:eps_eri_band4}
\end{figure*}

At the median orbital geometry on 2027 January~1, the
cloudy PICASO models predict Band~4 planet-to-star
flux ratios of $3.4\times10^{-9}$ to $6.1\times10^{-9}$,
roughly 6 to 10 times the clear model prediction of
$6.0\times10^{-10}$ (Figure~\ref{fig:eps_eri_band4}).
The JWST/NIRCam limits allow both cloudy atmospheres
and clear atmospheres with enhanced metallicity
\citep{2026AJ....171..225S,2026AJ....172..292L}.
None of the draws assigned a clear atmosphere reaches
$\mathrm{SNR}=5$ in 10~hr on that date. Restricting
the calculation to cloudy draws raises the optimistic
and conservative detection probabilities to $73\%$
and $40\%$, respectively.

The first observing window is the most favorable in
both bands, although Band~4 remains an observing
option in January 2028. Between 2027 January~1 and
2028 January~1, the median phase angle increases from
$59.0^\circ$ to $68.3^\circ$, reducing the illuminated
fraction of the visible disk. On the latter date,
only $1\%$ of the joint draws remain within the
Band~1 working angles, whereas the baseline Band~4
detection probability is $61\%$ under optimistic
performance and $8\%$ under conservative performance.

\subsection{\texorpdfstring{$\upsilon$}{Upsilon}~Andromedae~d}
\label{sec:target_ups_and_d}
\begin{figure*}[!t]
    \centering
    \includegraphics[width=0.95\textwidth]{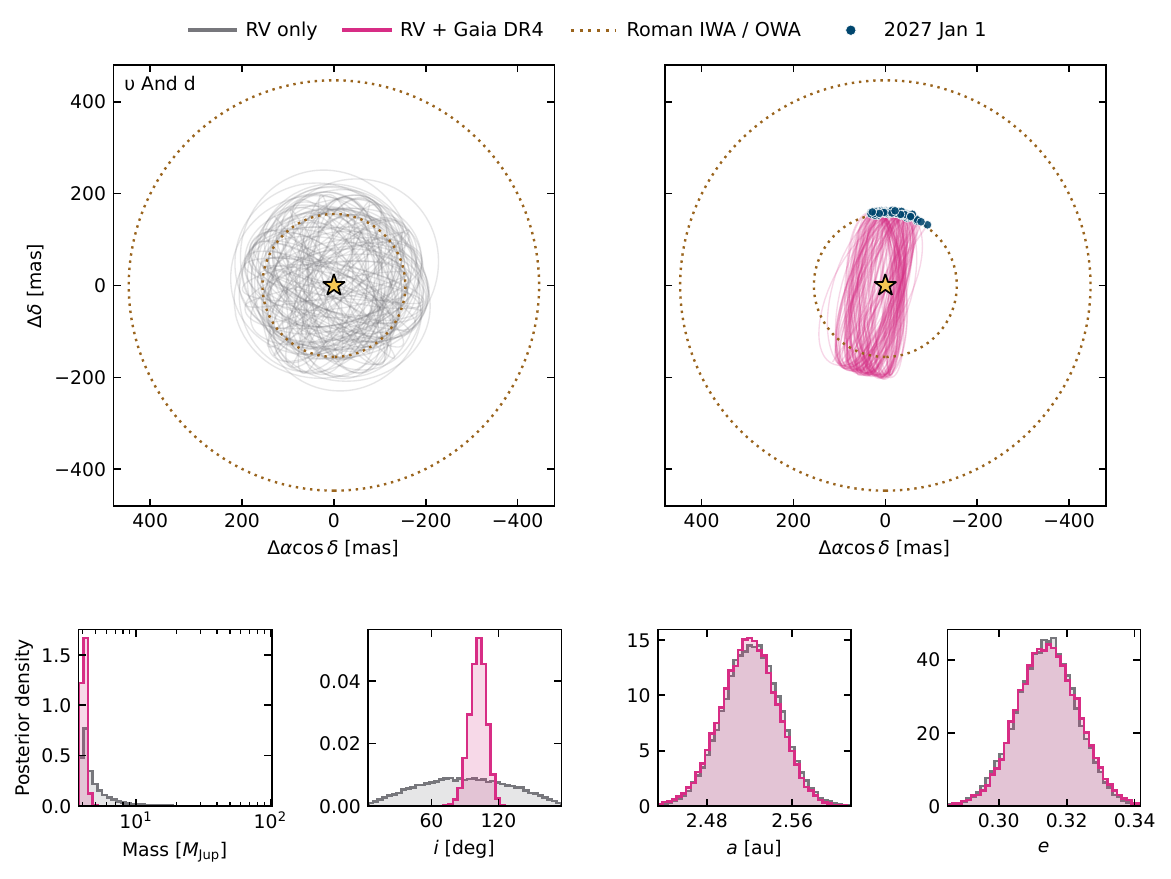}
\caption{Same as Figure~\ref{fig:eps_eri_orbits}, but for
$\upsilon$~Andromedae~d using the Roman Band~1 narrow-field
working angles. The mass and semi-major axis panels include
at least 99.5\% of the draws from each fit. The Gaia
measurements favor a nearly edge-on orbit and narrow the
range of planet masses.}
    \label{fig:ups_and_d_orbits}
\end{figure*}
\begin{figure*}[!t]
    \centering
    \includegraphics[width=\textwidth]{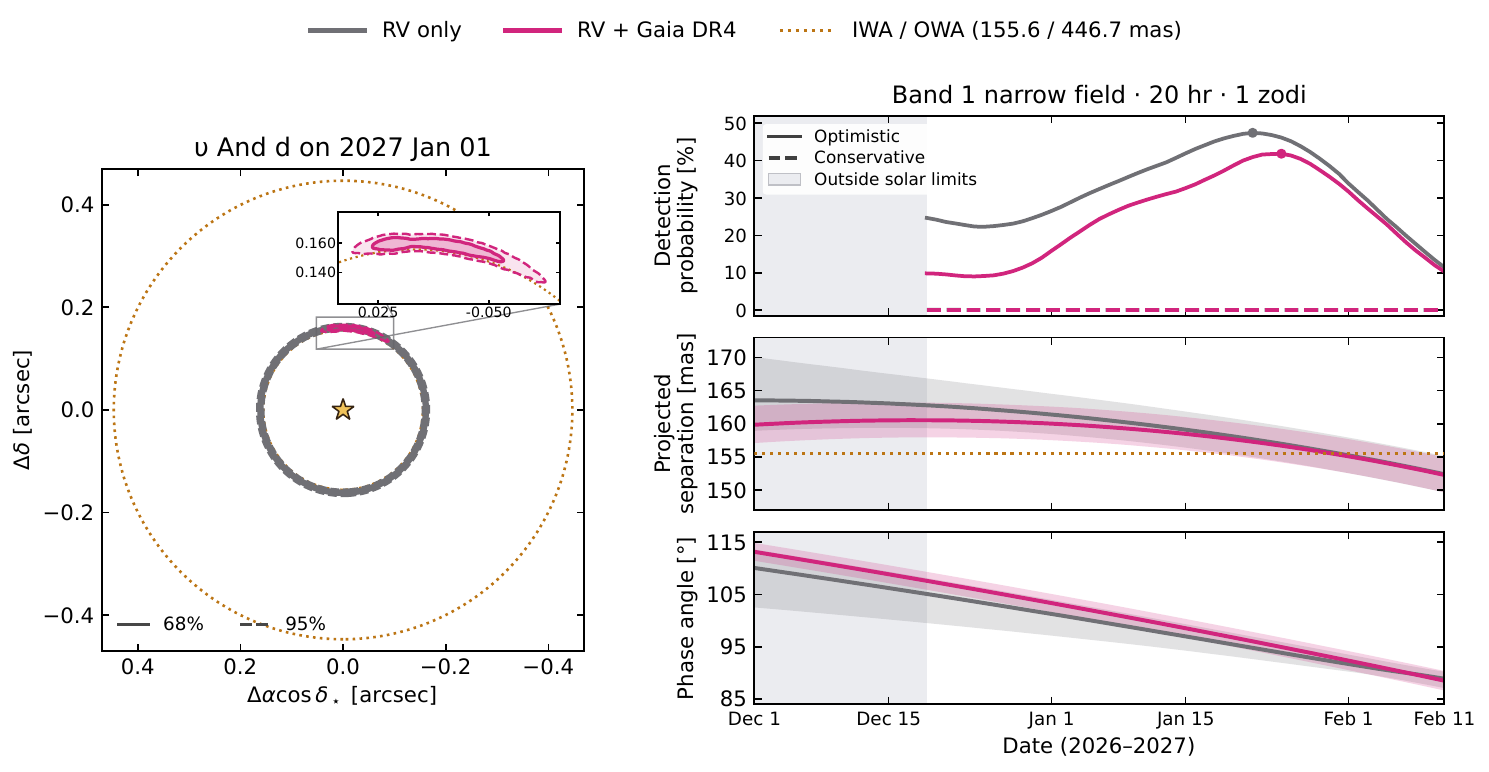}
\caption{Same as Figure~\ref{fig:eps_eri_sky_detectability},
but for $\upsilon$~Andromedae~d using Band~1 narrow-field
imaging, a 20~hr exposure, and 1~zodi. The dotted circles
mark the 0.156 and 0.447~arcsec working angles. The inset
enlarges the joint sky position prediction. The middle
right panel shows the projected separation relative to
the inner working angle. Dots mark the optimistic
detection probability peaks.}
    \label{fig:ups_and_d_sky_detectability}
\end{figure*}
$\upsilon$ Andromedae (HD 9826) is an F-type star lying at a distance of 13.5~pc. A Hot Jupiter exoplanet with a 4.6~day orbital period ($\upsilon$ And b) was discovered by \citet{1997ApJ...474L.115B} using Lick/Hamilton RV observations. Further RV observations revealed two additional planets ($\upsilon$ And c, d) with exterior orbits, making this the first multi-planetary system discovered around a non-degenerate star other than the Sun \citep{1999ApJ...526..916B}. The outermost planet, $\upsilon$ And d, has an orbital period of 3.5 years ($a$ = 2.5~AU), and has previously been identified as a particularly favorable target for the Roman coronagraph \citep{2021A&A...651A...7C, 2021AJ....162...30S}.

The astrometric orbits of $\upsilon$ And c and d were characterized by \citet{2010ApJ...715.1203M} using HST/FGS astrometry. For $\upsilon$ And d, the authors reported an orbital inclination $i$ = 23.758 $\pm$ 1.316$^\circ$ and a longitude of node $\Omega$ = 4.073 $\pm$ 3.301$^\circ$. They further identify a significant mutual inclination between the orbits of $\upsilon$ And c and d ($\Phi$ = 29.9 $\pm$ 1$^\circ$). These results have not previously been independently verified since the astrometric signals of the two planets were not positively detected from the Hipparcos epoch astrometry \citep{2011A&A...527A.140R} and only weakly detected in Hipparcos-Gaia astrometry \citep[SNR = 2.0,][]{2025AJ....170..147P}. However, \citet{2020MNRAS.499.5059X} identify an apparent reference frame mismatch in a previous orbit fit to HST/FGS astrometry, such that the direction of orbital motion should be reversed. If this is the case for the results reported in \citet{2010ApJ...715.1203M}, the equivalent angles for $\upsilon$ And d would be $i$ = 156.24 $\pm$ 1.32$^\circ$ and $\Omega$ = 184.07 $\pm$ 3.30$^\circ$.

We simultaneously fit the orbits of $\upsilon$~And~b,
c, and~d using 850 RV measurements spanning 32.4~yr.
For planet~d, the RV-only fit yields an orbital period
of $P_d=1280.97^{+0.75}_{-0.74}$~days, an eccentricity
of $e_d=0.314\pm0.009$, and an RV semi-amplitude of
$K_d=66.10^{+0.65}_{-0.66}$~m~s$^{-1}$. Our estimates
of the orbital period and eccentricity agree closely
with those of \citet[][Table~6]{2025AJ....170..343H},
although we recover a slightly lower RV semi-amplitude
($66.10$ versus $68.27$~m~s$^{-1}$). We infer a
minimum planet mass of
$M_d\sin i_d=4.00\pm0.09\,M_{\rm Jup}$.
Adopting an isotropic inclination prior yields a
planet mass of $M_d=4.62^{+2.74}_{-0.56}\,M_{\rm Jup}$
(Figure~\ref{fig:ups_and_d_orbits}).

The solar elongation constraints permit observations
of $\upsilon$~And from 2026 December~19 through
2027 March~11. The adopted Galactic Bulge Time Domain
Survey exclusion limits the first observing window
to February~11. We evaluate Band~1 narrow-field
imaging with an integration time of 20~hr and an
exozodiacal dust level of 1~zodi.

On 2027 January~1, the RV-only forecast gives a
projected separation of $161.4^{+3.1}_{-2.9}$~mas,
a phase angle of ${101.3^{+2.7}_{-4.1}}^\circ$, and
a planet-to-star flux ratio of
$(3.34^{+0.96}_{-0.61})\times10^{-9}$. The projected
separation is already well constrained by the RVs,
although the unconstrained longitude of the ascending
node permits all position angles, producing a narrow
annulus on the sky
(Figure~\ref{fig:ups_and_d_sky_detectability}).
While $98\%$ of the posterior draws lie between the
working angles, only $27\%$ reach $\mathrm{SNR}=5$
under optimistic performance. The detection probability
peaks at $47\%$ in January 2027 and remains below
$0.1\%$ under conservative performance throughout
the observing window.

We then combine the 850 RV measurements with 59 Gaia
DR4 along-scan transits, adopting the resulting joint
solution for our primary detectability forecast.
For planet~d, we recover an orbital period of
$P_d=1280.99\pm0.73$~days, an eccentricity of
$e_d=0.314\pm0.009$, and a semi-major axis of
$a_d=2.520^{+0.026}_{-0.027}$~AU. Gaia astrometry
constrains the orbital inclination to
$i_d={102.0^{+7.1}_{-7.7}}^\circ$ and the longitude
of the ascending node to
$\Omega_d={350.5^{+11.6}_{-10.9}}^\circ$.
The nearly edge-on orbit yields a dynamical mass of
$M_d=4.10^{+0.16}_{-0.13}\,M_{\rm Jup}$, close to
the RV minimum mass (Figure~\ref{fig:ups_and_d_orbits}).
The inferred inclination is inconsistent with both
HST/FGS orientations discussed above and agrees
with the Gaia DR4 \texttt{RVCombined} solution
\citep{GaiaCollaboration2026ExoplanetCatalogue}.

The addition of Gaia astrometry localizes the planet
north of the star on 2027 January~1, with offsets of
$\Delta\alpha\cos\delta_\star=-18.2^{+34.1}_{-32.3}$~mas
and $\Delta\delta=+157.4^{+3.5}_{-6.3}$~mas.
The projected separation remains nearly unchanged at
$160.0^{+2.6}_{-2.5}$~mas, with a PA of
${353.5^{+12.2}_{-11.8}}^\circ$. The median separation
lies just 4.4~mas beyond the $155.6$~mas inner
working angle. The joint forecast gives a phase angle of
${103.4\pm1.7}^\circ$ and a planet-to-star flux
ratio of $(3.09^{+0.85}_{-0.50})\times10^{-9}$.

Although $96\%$ of the joint posterior draws lie
between the working angles on January~1, most are
fainter than the optimistic 20~hr contrast limit,
yielding a detection probability of $16\%$
(Figure~\ref{fig:ups_and_d_sky_detectability}).
The optimistic detection probability peaks at
approximately $42\%$ in late January. The median projected separation falls inside the inner working angle in late January
and reaches $152.3^{+2.7}_{-2.6}$~mas by February~11,
when the detection probability falls to $10\%$.
Under conservative performance, none of the joint
draws reaches the detection threshold during the
first observing window.

A second observing opportunity arises in January
2028, when the planet moves back outside the inner
working angle (Section~\ref{sec:target_selection}).
Appendix~\ref{app:diagnostics_ups_and} presents the
joint fit diagnostics and investigates the sensitivity
of the predicted detectability to the adopted RV
compilation.
\subsection{14 Herculis b}
\label{sec:target_14_her_b}

\begin{figure*}[!t]
    \centering
    \includegraphics[width=0.95\textwidth]{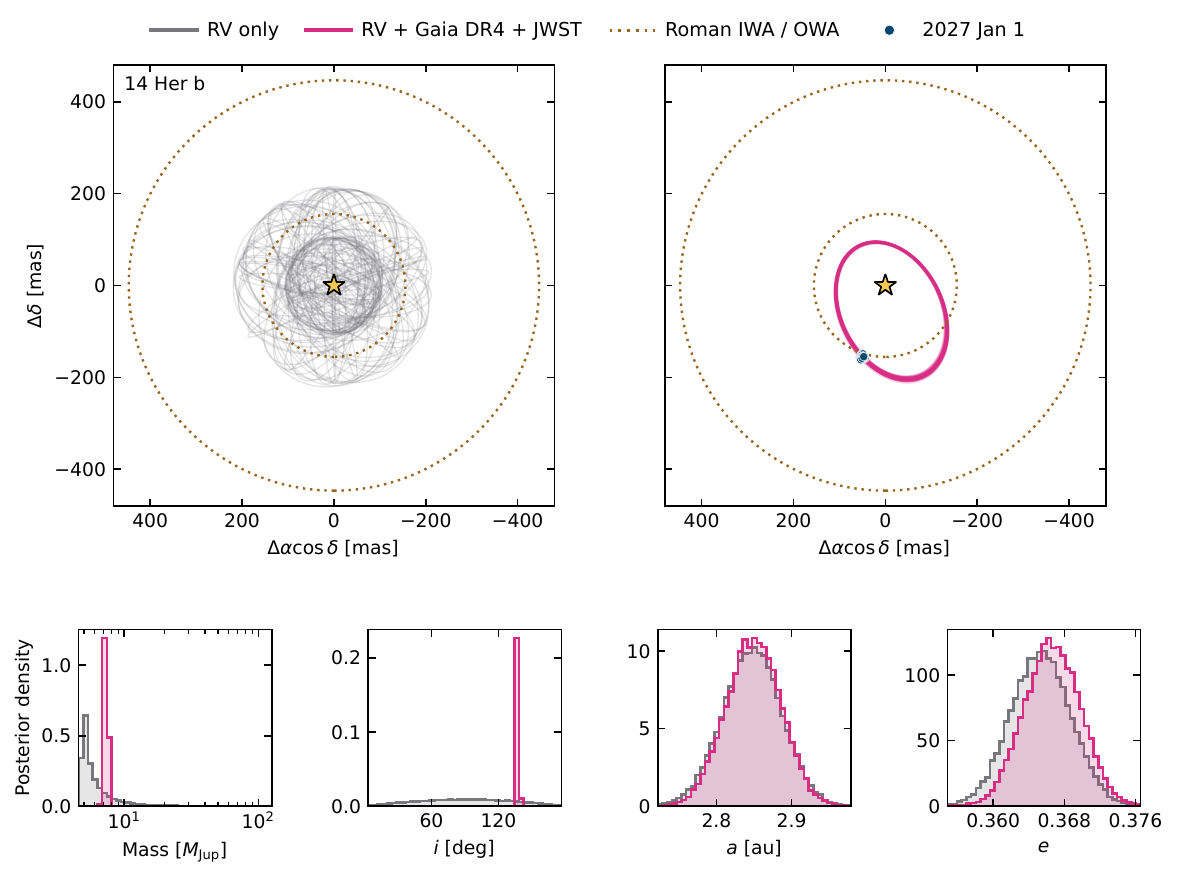}
\caption{Same as Figure~\ref{fig:eps_eri_orbits}, but for
14~Herculis~b using the Roman Band~1 narrow-field working
angles. The joint fit additionally includes JWST relative
astrometry of planet~c. The mass and semi-major axis panels
include at least 99.5\% of the draws from each fit.}
    \label{fig:14_her_b_orbits}
\end{figure*}

\begin{figure*}[!t]
    \centering
    \includegraphics[width=\textwidth]{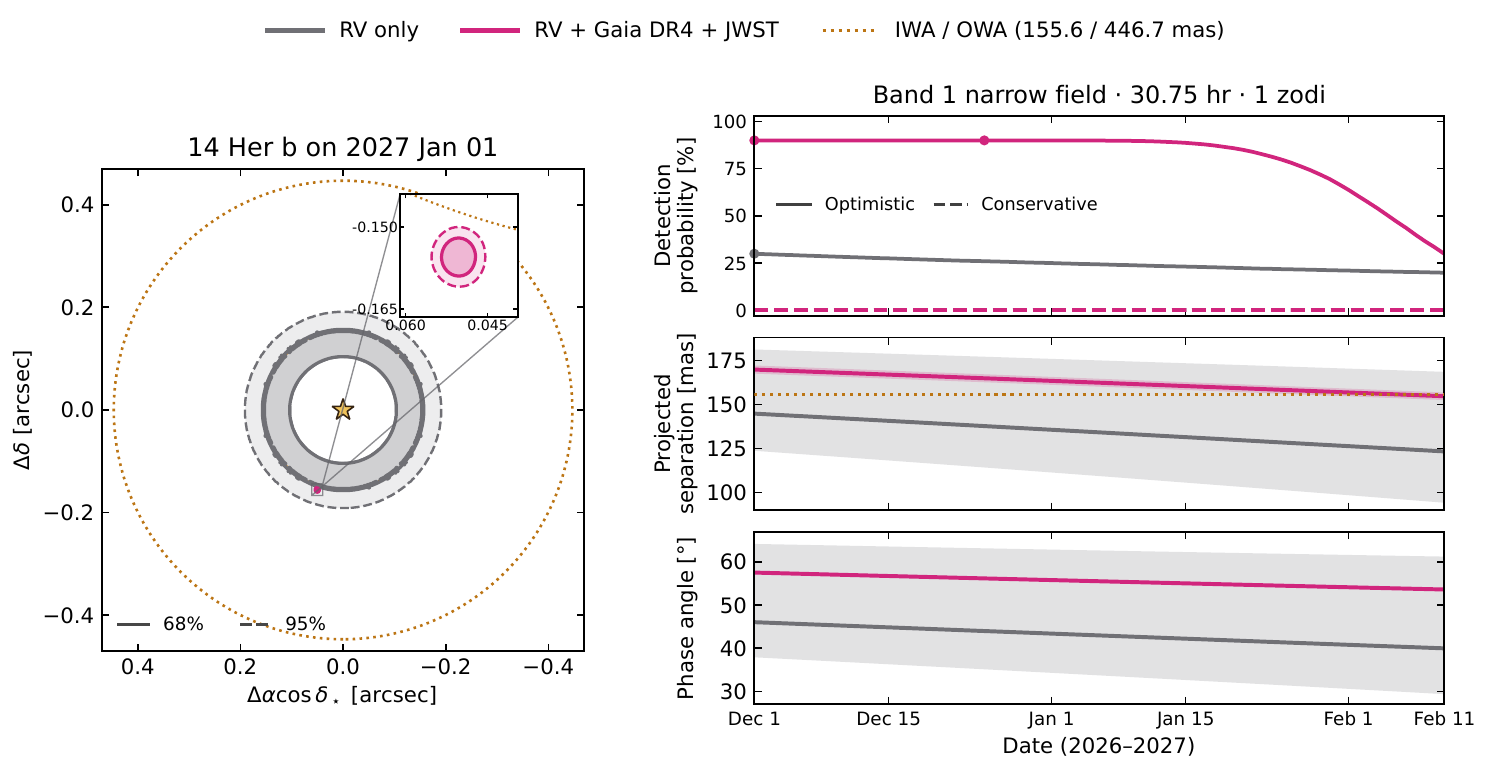}
\caption{Same as Figure~\ref{fig:ups_and_d_sky_detectability},
but for 14~Herculis~b using a 30.75~hr exposure at 1~zodi.
The joint fit additionally includes JWST relative
astrometry of planet~c. Dots mark the RV-only optimistic
peak and the first and last dates of the joint optimistic
peak.}
    \label{fig:14_her_b_sky_detectability}
\end{figure*}

14~Herculis (HD~145675) is a nearby K0V star at a
distance of approximately 18~pc. Its inner giant planet,
14~Her~b, was identified through RV monitoring with
Keck/HIRES and ELODIE
\citep{2003ApJ...582..455B,2004A&A...414..351N}.
The planet follows an eccentric orbit with a period of
approximately 4.8~years \citep{2023AJ....166...27B}.
In addition to the signal from b,
\citet{2004A&A...414..351N} identified a long-term RV
trend suggesting an outer companion. Subsequent RV
monitoring strengthened the evidence for 14~Her~c,
although its long orbital period limited the available
phase coverage \citep{2007ApJ...654..625W}.

Astrometric observations have since provided constraints
on the masses and architecture of the system. \citet{2021ApJ...922L..43B} combined Keck/HIRES
RVs with Hipparcos--Gaia proper motion measurements to
constrain the masses and orbital inclinations of both
planets, finding that coplanar orbits were strongly
disfavored. \citet{2023AJ....166...27B} subsequently
combined RVs with HST/FGS, Hipparcos, and Gaia astrometry.
Their analysis yielded a mass of approximately
$8.5\,M_{\rm Jup}$ for 14~Her~b and independently
supported a significant mutual inclination between the
planetary orbits.

The outer companion has also been the subject of
direct imaging searches. \citet{2011ApJ...732...10R}
obtained deep $L^\prime$-band observations with
MMT/Clio-2 and combined their non-detection limits with
RVs and dynamical constraints to restrict the allowed mass and orbit of 14~Her~c. More recently, \citet{2025ApJ...988L..18B} directly
imaged c with JWST/NIRCam in the F444W filter at a
projected separation of approximately $1.1\arcsec$.
Combining this relative astrometry with RVs and
Hipparcos--Gaia measurements substantially improved
constraints on the outer planet's orbit.

However, uncertainty in the orbital orientation of 14~Her~b
left two possible families of mutual inclinations in the JWST analysis \citep{2025ApJ...988L..18B}. By incorporating additional Gaia DR2 astrometry, \citet{2025RNAAS...9..187X} favored a mutual inclination
of approximately $35^\circ$. A two-planet fit combining RVs with astrometry from the calibrated Gaia DR2, Gaia DR3, and Hipparcos catalog (G23H) also favors a retrograde orbit for 14~Her~b
without incorporating the JWST relative astrometry of
planet~c \citep{2026AJ....172...53T,2026AJ....172..246T}.
The misaligned orbits have motivated
investigations of a possible history of planet--planet
scattering. \citet{2026ApJ..1006..159L} showed that
scattering involving an additional massive planet that
was subsequently ejected can reproduce the observed
architecture.

A reflected light detection of 14~Her~b with Roman
would provide relative astrometry of the inner planet,
complementing the JWST measurements of c. Direct
measurements of both planets would help constrain their
orbital orientations and mutual inclination, providing
an additional test of the system's dynamical history.

\label{sec:results_14_her_b}
We simultaneously fit the orbits of 14~Her~b and~c
using 458 RV measurements spanning 25.85~yr.
For planet~b, the RV-only fit yields an orbital period
of $P_b=1766.74\pm0.58$~days, an eccentricity of
$e_b=0.3654\pm0.0034$, and an RV semi-amplitude of
$K_b=89.53\pm0.40$~m~s$^{-1}$. We infer a minimum
planet mass of $M_b\sin i_b=4.91^{+0.13}_{-0.14}\,M_{\rm Jup}$.
Adopting an isotropic inclination prior yields a
planet mass of $M_b=5.67^{+3.38}_{-0.69}\,M_{\rm Jup}$
(Figure~\ref{fig:14_her_b_orbits}). The dynamical mass
of $8.9^{+1.3}_{-1.7}\,M_{\rm Jup}$ reported by
\citet{2025ApJ...988L..18B} gives a consistent
projected mass at either of their inferred inclinations,
$i_b\simeq33^\circ$ or $147^\circ$.

14~Her is observable from the beginning of our
forecasting interval on 2026 December~1 through
2027 February~11, before the Galactic Bulge
Time Domain Survey. We evaluate Band~1
narrow-field imaging with an integration time of
30.75~hr and an exozodiacal dust level of 1~zodi.

On 2027 January~1, the RV-only forecast gives a
projected separation of $135.6^{+40.3}_{-24.3}$~mas
and permits all position angles. The predicted phase
angle is ${43.4^{+19.5}_{-9.1}}^\circ$, with a
corresponding planet-to-star flux ratio of
$(8.77^{+1.89}_{-3.39})\times10^{-9}$.
Despite the favorable illumination phase, the median
projected separation falls inside the $155.6$~mas
inner working angle. Only $32\%$ of the posterior
draws lie between the working angles, yielding an
optimistic detection probability of $25\%$
(Figure~\ref{fig:14_her_b_sky_detectability}).
The optimistic detection probability peaks at $30\%$
in December 2026, while the conservative probability
remains below $0.1\%$ throughout the observing window.

We then combine the 458 RV measurements with 77 Gaia
DR4 along-scan transits and the JWST/NIRCam relative
astrometry of planet~c \citep{2025ApJ...988L..18B}.
We adopt the resulting joint solution for our primary
detectability forecast. For planet~b, we recover an
orbital period of $P_b=1766.86\pm0.55$~days, an
eccentricity of $e_b=0.3666\pm0.0032$, and a
semi-major axis of $a_b=2.850^{+0.036}_{-0.037}$~AU.
The joint fit favors a retrograde orbit with an
inclination of $i_b={137.70\pm0.36}^\circ$ and a
longitude of the ascending node of
$\Omega_b={210.39^{+0.66}_{-0.64}}^\circ$.
We infer a dynamical mass of
$M_b=7.32\pm0.19\,M_{\rm Jup}$
(Figure~\ref{fig:14_her_b_orbits}).

The joint fit localizes 14~Her~b south-southeast
of the star on 2027 January~1, with offsets of
$\Delta\alpha\cos\delta_\star=+50.3^{+1.9}_{-2.0}$~mas
and $\Delta\delta=-155.4\pm2.3$~mas. The projected separation increases to
$163.4^{+2.3}_{-2.2}$~mas, with a PA of
${162.1\pm0.7}^\circ$. The median separation
lies 7.8~mas beyond the inner working angle. The inferred phase angle increases to ${55.8\pm0.3}^\circ$, reducing the median planet-to-star flux ratio to $(7.58^{+0.48}_{-0.94})\times10^{-9}$.

Despite the lower predicted flux ratio, the addition
of astrometry substantially improves the prospects
for detecting 14~Her~b. More than $99.9\%$ of the
joint posterior draws lie between the working angles
on January~1, increasing the optimistic detection
probability from $25\%$ to $90\%$
(Figure~\ref{fig:14_her_b_sky_detectability}).
Under conservative performance, none of the joint
draws reaches the detection threshold during the
first observing window.

The joint forecast strongly favors an early
observation. The optimistic detection probability
reaches $90\%$ in December 2026 and decreases as the
planet approaches the inner working angle. The median
projected separation falls inside this limit around
2027 February~7. By February~11, the projected
separation reaches $154.6\pm2.2$~mas, with only
$33\%$ of the posterior draws remaining between the
working angles and an optimistic detection probability
of $30\%$.

Appendix~\ref{app:diagnostics_14_her} presents the
joint fit diagnostics and investigates the sensitivity
of the predicted separation and detectability to the
adopted RV compilation.
\section{Discussion}
\label{sec:discussion}

\subsection{Implications for Roman observing plans}
\label{sec:discussion_planning}

Improved orbital constraints do not necessarily increase
the predicted detection probability. For $\epsilon$~Eri~b,
the joint fit localizes the planet more precisely but
places most posterior draws beyond the wide-field outer
working angle. Conversely, for 14~Her~b, the joint fit
concentrates the predicted position within the working
angles, substantially increasing its detectability.

The three first semester targets offer two distinct opportunities. For 14~Her~b and $\epsilon$~Eri~b, the first window offers the best chance of imaging them within the 18 months considered here. The median projected separation of 14~Her~b falls inside the narrow field inner working angle near the end of the first observing window. $\epsilon$~Eri~b moves farther beyond the wide field outer working angle, with its optimistic 10~hr peak falling from $37\%$ in the first window to $16\%$ in  mid-2027 and about $2\%$ the following year. For $\upsilon$~And~d, an early observation offers the prospect of a revisit. The joint median projected separation falls inside the narrow field inner working angle in late January 2027 and moves back outside it in early January 2028. By the end of that month, the optimistic 10~hr detection probability reaches $100\%$
(Figure~\ref{fig:shortlist_18months}).

Among the remaining shortlisted planets, 47~UMa~c is the only one with a comparably strong later opportunity in the optimistic forecasts. Its joint detection probability peaks at $31\%$ in early 2027, $87\%$ in early January 2028, and $94\%$ when its observing window opens on 2028 April~24. At the start of this observing window, solar elongation precludes observations of $\epsilon$~Eri and $\upsilon$~And. 14~Her is observable then but none of the joint posterior draws for planet~b reaches $\mathrm{SNR}=5$ in 10~hr even under optimistic performance. The forecasts therefore favor using the early windows for 14~Her~b and $\epsilon$~Eri~b, retaining a second visit to $\upsilon$~And~d, and scheduling 47~UMa~c later as its detectability improves.

\subsection{Sensitivity to reflected light and instrument assumptions}
\label{sec:discussion_sensitivity}

\begin{figure*}[!t]
    \centering
    \includegraphics[width=\textwidth]{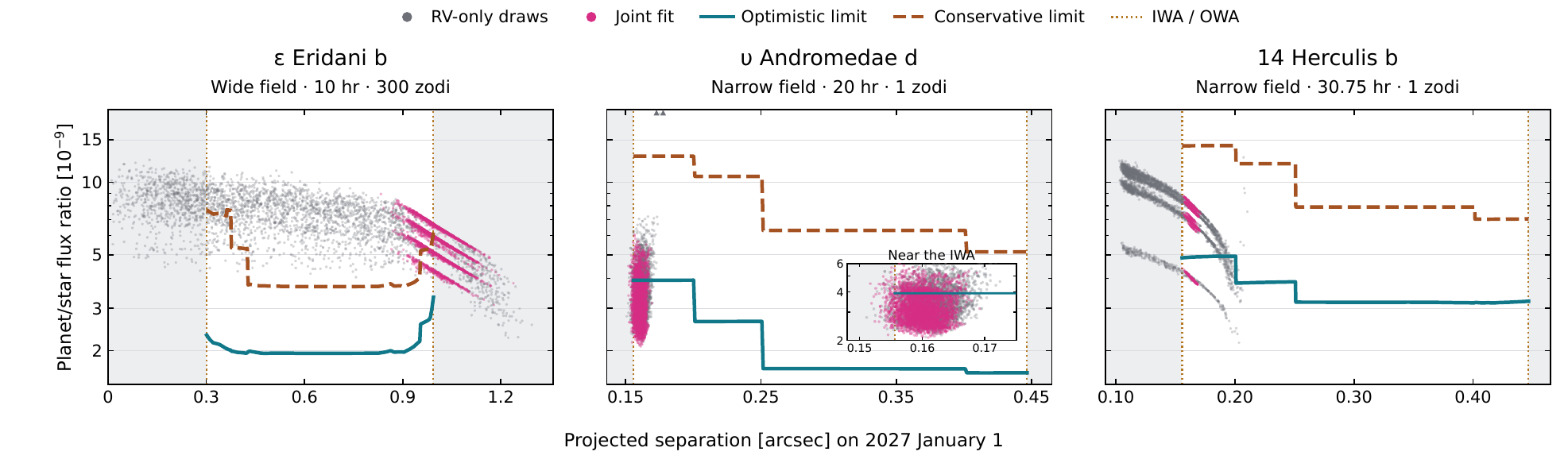}
    \caption{Predicted Roman Band~1 planet-to-star flux ratio versus projected separation on 2027 January~1. Gray points show
    RV-only draws and pink points show draws from the joint fits
    to RVs+Gaia DR4 astrometry. The 14~Her fit also includes
    JWST relative astrometry of planet~c. The solid teal and dashed
    brown curves give the faintest flux ratio that reaches
    $\mathrm{SNR}=5$ under optimistic and conservative performance,
    respectively, at the exposure shown in each panel. We use
    wide field imaging at 300~zodi for $\epsilon$~Eri~b and
    narrow field imaging at 1~zodi for $\upsilon$~And~d and
    14~Her~b. Each curve uses the joint posterior median
    exozodiacal surface brightness. Dotted vertical lines mark
    the working angles with gray shading marking the separations outside them. The distinct bands of predicted flux ratios arise from the discrete cloud prescriptions sampled from the PICASO grid.}
    \label{fig:roman_band1_selected_contrast}
\end{figure*}

Figure~\ref{fig:roman_band1_selected_contrast} illustrates
the different limitations on detectability for the three
selected targets. For $\epsilon$~Eri~b, detectability is
primarily limited by the outer working angle. For
$\upsilon$~And~d, most joint posterior draws lie within
the working angles but below the optimistic contrast
threshold. For 14~Her~b, most draws are brighter than
the optimistic limit but fainter than the conservative
limit.

The sensitivity of the forecasts to the assumed
atmospheric model varies among targets. Under optimistic
performance, all three reflected light models favor
observations of $\upsilon$~And~d in early 2028.
For 14~Her~b, however, only PICASO predicts detections
in 10~hr using the joint posterior
(Appendix~\ref{app:peak_pdet}).

A brighter exozodiacal background increases the exposure required
to reach a given SNR. For the contrast curves,
we evaluate Equation~\ref{eq:exozodi_brightness} for the joint
draws on 2027 January~1 and use the median value for each target as the background level. For the detection probabilities, we use
the exozodiacal surface brightness, projected separation, and
planet-to-star flux ratio of each draw at each epoch. The exozodiacal dust surface brightness at the orbital
separation of $\epsilon$~Eri~b is uncertain, particularly
if the planet has dynamically cleared dust from its
vicinity. To assess the sensitivity of our forecasts to
this assumption, we repeat the 10~hr Band~1 calculation
with the exozodiacal background set to zero, retaining
the local zodiacal background. For the joint fit, the
optimistic detection probability remains unchanged
throughout the early observing window. Under conservative
performance, removing the exozodiacal background increases
the detection probability by approximately 2\%, from $30.2\%$ to $32.2\%$ on 2027 January~1.
The dominant limitation for this target under optimistic
performance is therefore its projected separation relative
to the outer working angle.

\subsection{Comparison with existing orbital constraints}
\label{sec:discussion_astrometry}

\begingroup
\setlength{\tabcolsep}{2pt}
\begin{deluxetable*}{lcccccccc}[!t]
\tabletypesize{\footnotesize}
\tablewidth{\textwidth}
\tablecaption{Orbital constraints for the three selected Roman targets.
\label{tab:three_target_orbital_comparison}}
\tablehead{
    \colhead{Solution} & \colhead{$P$} & \colhead{$a_{\rm rel}$} &
    \colhead{$e$} & \colhead{$i$} & \colhead{$\Omega$} &
    \colhead{$\omega_p$} & \colhead{$M_p$} & \colhead{Ref.} \\
    \colhead{} & \colhead{(days)} & \colhead{(au)} & \colhead{} &
    \colhead{(deg)} & \colhead{(deg)} & \colhead{(deg)} &
    \colhead{($M_{\rm Jup}$)} & \colhead{}
}
\startdata
\multicolumn{9}{l}{\textbf{$\epsilon$ Eridani b}} \\
RV + DR4 &
    $2688\pm18$ & $3.543\pm0.033$ & $0.088\pm0.042$ &
    $31.2^{+3.2}_{-2.8}$ & $189.0^{+5.4}_{-5.5}$ &
    $287^{+29}_{-35}$ & $1.237^{+0.092}_{-0.090}$ & 1 \\
Gaia \texttt{RVCombined} &
    $2645\pm17$ & \nodata & $0.039^{+0.042}_{-0.027}$ &
    $32.4^{+3.3}_{-2.9}$ & $188.6^{+5.4}_{-5.7}$ &
    $284^{+196}_{-74}$ & $\sim1.3$ & 2 \\
Gaia \texttt{RVConstrained} &
    $2671^{+20}_{-19}$ & \nodata & $0.071^{+0.052}_{-0.043}$ &
    $54.2^{+2.2}_{-2.6}$ & $173.8^{+2.8}_{-2.3}$ &
    \nodata & $1.28$ & 2 \\
\shortstack[l]{RV + Hipparcos + HST/FGS\\
+ Gaia DR2/DR3} &
    $2677^{+29}_{-26}$ & $3.53\pm0.04$ & $0.06^{+0.06}_{-0.04}$ &
    $40^{+6}_{-5}$ & $186^{+8}_{-9}$ & $268^{+62}_{-105}$ &
    $1.00\pm0.10$ & 3 \\
Free NIRCam flux &
    $2662^{+21}_{-19}$ & $3.518\pm0.033$ & $0.040^{+0.037}_{-0.028}$ &
    $42.7\pm4.0$ & $195.2^{+4.5}_{-4.6}$ & $302^{+42}_{-249}$ &
    $0.905^{+0.041}_{-0.040}$ & 4 \\
\multicolumn{9}{l}{\textbf{$\upsilon$ Andromedae d}} \\
RV + DR4 &
    $1280.99\pm0.73$ & $2.520^{+0.026}_{-0.027}$ &
    $0.3144^{+0.0091}_{-0.0089}$ & $102.0^{+7.1}_{-7.7}$ &
    $350.5^{+11.6}_{-10.9}$ & $71.6\pm1.9$ &
    $4.10^{+0.16}_{-0.13}$ & 1 \\
Gaia \texttt{RVCombined} &
    $1283^{+6}_{-104}$ & \nodata & $0.377^{+0.108}_{-0.077}$ &
    $104.9^{+9.0}_{-10.6}$ & $3.6^{+10.4}_{-2.7}$ &
    $91^{+12}_{-96}$ & $\sim3.9$ & 2 \\
Gaia \texttt{RVConstrained} &
    $1276.46\pm0.56$ & \nodata & $0.2986\pm0.0071$ &
    $101.375\pm0.034$ & $21.045\pm0.027$ &
    \nodata & $3.76$ & 2 \\
RV + HST/FGS &
    $1281.51\pm1.06$ & $2.530\pm0.014$ & $0.316\pm0.006$ &
    $23.76\pm1.32$ & $4.07\pm3.30$ & $72.99\pm1.31$ &
    $10.25^{+0.70}_{-3.30}$ & 5 \\
\multicolumn{9}{l}{\textbf{14 Herculis b}} \\
RV + DR4 + JWST &
    $1766.86\pm0.55$ & $2.850^{+0.036}_{-0.037}$ &
    $0.3666\pm0.0032$ &
    $137.70\pm0.36$ & $210.39^{+0.66}_{-0.64}$ &
    $202.36\pm0.51$ & $7.32\pm0.19$ & 1 \\
\shortstack[l]{Gaia \texttt{RVConstrained}\\(b + c orbits)} &
    $1765.05\pm1.76$ & \nodata & $0.3719^{+0.0069}_{-0.0068}$ &
    $138.05\pm0.65$ & $325.80^{+0.94}_{-0.97}$ &
    \nodata & $7.32$ & 2 \\
\shortstack[l]{Gaia \texttt{RVConstrained}\\(b orbit + sky acceleration)} &
    $1765.06\pm1.75$ & \nodata & $0.3714^{+0.0067}_{-0.0066}$ &
    $91.95\pm0.25$ & $13.66^{+1.07}_{-1.12}$ &
    \nodata & $7.05$ & 2 \\
Retrograde branch &
    $1766.48\pm0.59$ & $2.839^{+0.039}_{-0.041}$ & $0.3683\pm0.0029$ &
    $146.7^{+4.6}_{-9.7}$ & $197.8^{+4.2}_{-5.6}$ &
    $202.68^{+0.45}_{-0.46}$ & $8.9^{+1.3}_{-1.7}$ & 6 \\
Prograde branch &
    \nodata & \nodata & \nodata & $32.7^{+7.4}_{-4.0}$ &
    $44.7^{+3.4}_{-4.0}$ & \nodata & \nodata & 6 \\
Fit including Gaia DR2 &
    $1767.32^{+0.64}_{-0.65}$ & $2.84\pm0.04$ & $0.371\pm0.003$ &
    $147.3^{+2.2}_{-2.7}$ & $200.6^{+2.1}_{-2.0}$ &
    $202.32^{+0.45}_{-0.46}$ & $9.13^{+0.65}_{-0.68}$ & 7 \\
\enddata
\tablecomments{
Our entries give the median and 16th--84th percentiles of the
posteriors. For stellar RV angles we report the planet's argument
of periastron, $\omega_p=(\omega_\star+180^\circ)\bmod 360^\circ$.
This conversion applies to the two Gaia \texttt{RVCombined}
solutions and to Refs.~5 and~7. We give $\Omega$ modulo $360^\circ$
in each source's node convention. Gaia reports the photocentric
semimajor axis in mas, so its $a_{\rm rel}$ entries are blank.
The Gaia \texttt{RVCombined} solutions jointly fit the ground-based
RV measurements and Gaia epoch astrometry, while the
\texttt{RVConstrained} solutions use published RV orbital
parameters as priors when fitting the Gaia astrometry.
The approximate \texttt{RVCombined} masses for $\epsilon$~Eri~b
and $\upsilon$~And~d are from Section~7.3 of Ref.~2.
For the \texttt{RVConstrained} solutions, we report the catalog
companion masses assuming negligible companion flux and the
formal orbital uncertainties from the machine-readable tables.
The $\epsilon$~Eri solution adopts orbital constraints from
\citet{2021AJ....162..181L}, and both 14~Her solutions adopt
orbital constraints from \citet{2022ApJS..262...21F}.
}
\tablerefs{
(1) This work.
(2) \citet{GaiaCollaboration2026ExoplanetCatalogue}.
(3) \citet[][Table~3, final column]{2025AJ....170..301T}.
(4) \citet[][Table~A2]{2026AJ....172..292L}, free NIRCam flux with
a planet--disk inclination prior.
(5) \citet[][Table~13]{2010ApJ...715.1203M}.
(6) \citet[][Table~1]{2025ApJ...988L..18B}. We calculate $P$ and
$\omega_p$ from the retrograde draws. The prograde row gives
the two angles tabulated separately for that branch.
(7) \citet{2025RNAAS...9..187X} and their archived posterior.
}
\end{deluxetable*}
\endgroup
 
Table~\ref{tab:three_target_orbital_comparison} compares our joint
orbital posteriors with the Gaia team's catalogue solutions and
published fits using Hipparcos--Gaia, HST/FGS, and relative astrometry.

For $\epsilon$~Eri~b, our joint RV + DR4 fit gives
$i=31.2^{+3.2}_{-2.8}$~deg and
$\Omega=189.0^{+5.4}_{-5.5}$~deg, close to the Gaia team's
\texttt{RVCombined} values of $i=32.4^{+3.3}_{-2.9}$~deg and
$\Omega=188.6^{+5.4}_{-5.7}$~deg
\citep{GaiaCollaboration2026ExoplanetCatalogue}.
Both fits favor a low eccentricity orbit. Our joint fit
yields a median orbital period of $2688$~days, $43$~days
longer than the $2645$~days reported for the Gaia team's
\texttt{RVCombined} solution. The Hipparcos, HST/FGS, and Gaia
DR2/DR3 analysis of \citet{2025AJ....170..301T} gives a larger
inclination of $i=40^{+6}_{-5}$~deg and a smaller mass of
$1.00\pm0.10\,M_{\rm Jup}$ compared with our
$1.237^{+0.092}_{-0.090}\,M_{\rm Jup}$.
\citet{2026AJ....172..292L} obtain $i=42.7\pm4.0$~deg and a mass of
$0.905^{+0.041}_{-0.040}\,M_{\rm Jup}$ for their free NIRCam flux
model, which includes a prior on the planet--disk mutual inclination.
These differences matter for Roman because the forecast position lies
close to the wide field outer working angle. Our comparison using
the Gaia team's RV compilation illustrates the resulting sensitivity
of the observing forecast to the adopted data set
(Appendix~\ref{app:diagnostics_eps_eri}).

Although we impose no prior on the mutual inclination
between $\epsilon$~Eri~b and its debris disk, our joint
fit yields an orbital orientation consistent with that
of the warm dust component resolved with JWST/MIRI.
\citet{2025AJ....170..244W} measured a disk inclination
of ${34.5^{+9.3}_{-7.7}}^\circ$ and a position angle of
${-8.6^{+22.7}_{-26.5}}^\circ$ at $25.5\,\mu$m. Our
inferred longitude of the ascending node corresponds to
a projected position angle of ${9.0^{+5.4}_{-5.5}}^\circ$ modulo $180^\circ$. The difference of $17.6^\circ$ between the median
projected orientations lies within the uncertainties
of the disk measurement. The current constraints are
therefore consistent with coplanarity.

For $\upsilon$~And~d, our joint fit gives
$i=102.0^{+7.1}_{-7.7}$~deg and
$M_d=4.10^{+0.16}_{-0.13}\,M_{\rm Jup}$, close to the Gaia team's
\texttt{RVCombined} values of approximately $105^\circ$ and
$3.9\,M_{\rm Jup}$. The node estimates also overlap when the
intervals around $350.5^\circ$ and $3.6^\circ$ are compared across
the $0^\circ$ boundary. The RV + HST/FGS solution of
\citet{2010ApJ...715.1203M} gives a similar period and eccentricity, but a substantially smaller inclination of $23.76\pm1.32$~deg and a larger mass of $10.25^{+0.70}_{-3.30}\,M_{\rm Jup}$. The discrepancy in inclination also affects the predicted phase angle and hence the planet's brightness in reflected light at a given observing epoch.

For 14~Her~b, our posterior favors a retrograde orbit with
$i=137.70\pm0.36$~deg and $M_b=7.32\pm0.19\,M_{\rm Jup}$.
The inclination lies within the broader retrograde family reported by
\citet{2025ApJ...988L..18B}, whose analysis combines RVs,
Hipparcos--Gaia astrometry, and the JWST detection of planet~c.
Their fit also retains a prograde family for planet~b.
\citet{2025RNAAS...9..187X} include Gaia DR2 astrometry and recover a
single retrograde family, with
$i_b=147.3^{+2.2}_{-2.7}$~deg. Our fit gives a larger $\sin i_b$
and a correspondingly smaller planet mass. Our median node differs
by approximately $13^\circ$ from the retrograde solution of
\citet{2025ApJ...988L..18B} and $10^\circ$ from that of
\citet{2025RNAAS...9..187X}. The corrected G23H solution yields
$i_b={143.4^{+6.0}_{-5.1}}^\circ$ and $\Omega_b={214.0^{+8.5}_{-7.4}}^\circ$ \citep{2026AJ....172..246T} with a median longitude of the ascending node differing from ours by only
$3.6^\circ$.

\section{Conclusion}
\label{sec:conclusion}

In this work, we forecast Roman Coronagraph Band~1 observing
opportunities for 14 shortlisted systems from 2026 December~1
through 2028 May~31. We combine orbital posteriors with PICASO
reflected light models, \texttt{corgietc} exposure calculations,
and solar elongation and survey scheduling constraints. We
examine $\epsilon$~Eri~b, $\upsilon$~And~d, and 14~Her~b in
detail as the first semester reflected light targets identified
by the Roman Coronagraph Community Participation Program.

\begin{enumerate}
    \item We compiled RV measurements and derived orbital
    solutions for 16 planets in 14 systems
    (Section~\ref{sec:rv_fitting}). Of these, we retained
    14 planets for our Roman Coronagraph imaging forecasts, excluding 47~UMa~b and~d based on their projected separations.
    \item Adding Gaia DR4 astrometry constrains the orbital
    orientations and predicted sky positions of the three
    selected planets (Section~\ref{sec:selected_targets}).
    The joint fits give inclinations of
    $31.2^{+3.2}_{-2.8}$~deg,
    $102.0^{+7.1}_{-7.7}$~deg, and
    $137.70\pm0.36$~deg for $\epsilon$~Eri~b,
    $\upsilon$~And~d, and 14~Her~b, respectively.
    On 2027 January~1, their 95\% credible sky areas are
    smaller than the RV-only regions by factors of
    approximately 31, 8.5, and 960. The 14~Her joint fit
    also includes JWST relative astrometry of planet~c.

    \item The improved localization has different consequences
    for detectability. Under optimistic instrument performance,
    the early joint forecasts reach peak detection probabilities
    of approximately 37\%, 42\%, and 90\% for
    $\epsilon$~Eri~b, $\upsilon$~And~d, and 14~Her~b,
    respectively. These calculations adopt exposures of
    10, 20, and 30.75~hr, with 300~zodi for
    $\epsilon$~Eri and 1~zodi for the other two systems.
    For $\epsilon$~Eri~b, the joint fit places most draws
    beyond the wide field outer working angle and lowers
    the detection probability. For 14~Her~b, the joint fit
    concentrates the predicted position between the
    narrow field working angles and increases the
    detection probability.

    \item The joint forecasts favor observing $\epsilon$~Eri~b and
14~Her~b in the first window. For $\upsilon$~And~d, a second
opportunity opens in January 2028. Among the remaining shortlisted
planets, 47~UMa~c reaches its highest optimistic 10~hr detection
probability in April 2028 (Section~\ref{sec:discussion_planning}).

    \item The detection probabilities depend on the adopted
    atmospheric models, exozodiacal background, and instrument
    performance (Section~\ref{sec:discussion_sensitivity}
    and Appendix~\ref{app:peak_pdet}).
    Under conservative performance, the early joint
    probabilities for $\upsilon$~And~d and 14~Her~b remain
    below 1\%. Comparisons using alternative RV compilations
    also show that changes in the inferred separation and
    illumination phase can substantially alter the forecast,
    particularly for planets close to a working angle.
\end{enumerate}

Roman relative astrometry from detections and revisits,
combined with continued RV monitoring, would test the predicted
planet locations and refine subsequent observing windows. For
14~Her, a measurement of planet~b would complement the existing
relative astrometry of planet~c. For $\epsilon$~Eri~b and
$\upsilon$~And~d, measurements at multiple epochs would constrain
their projected motion and improve the placement and timing
of future reflected light observations.

By demonstrating how orbital constraints can guide
reflected light observations of mature giant planets,
Roman will help inform observing strategies for future
searches for potentially habitable rocky planets with HWO.

\begin{acknowledgments}
C.R.D.O.\ acknowledges support from the B. Thomas Soifer
Fellowship at the California Institute of Technology.
J.J.\ Wang was supported by NASA under award 80NSSC24K0087
and by the Sloan Foundation. D.~Savransky and I.~Huckabee were supported by NASA under award No.~80NSSC24K0216.
This work has made use of data from the European Space Agency (ESA) mission {\it Gaia} (\url{https://www.cosmos.esa.int/gaia}), processed by the {\it Gaia} Data Processing and Analysis Consortium (DPAC, \url{https://www.cosmos.esa.int/web/gaia/dpac/consortium}). Funding for the DPAC has been provided by national institutions, in particular the institutions participating in the {\it Gaia} Multilateral Agreement.
\end{acknowledgments}

\clearpage

\appendix

\section{Sensitivity to the reflected light model}
\label{app:peak_pdet}
\begin{sidewaysfigure*}[p]
    \centering
    \includegraphics[width=\linewidth]{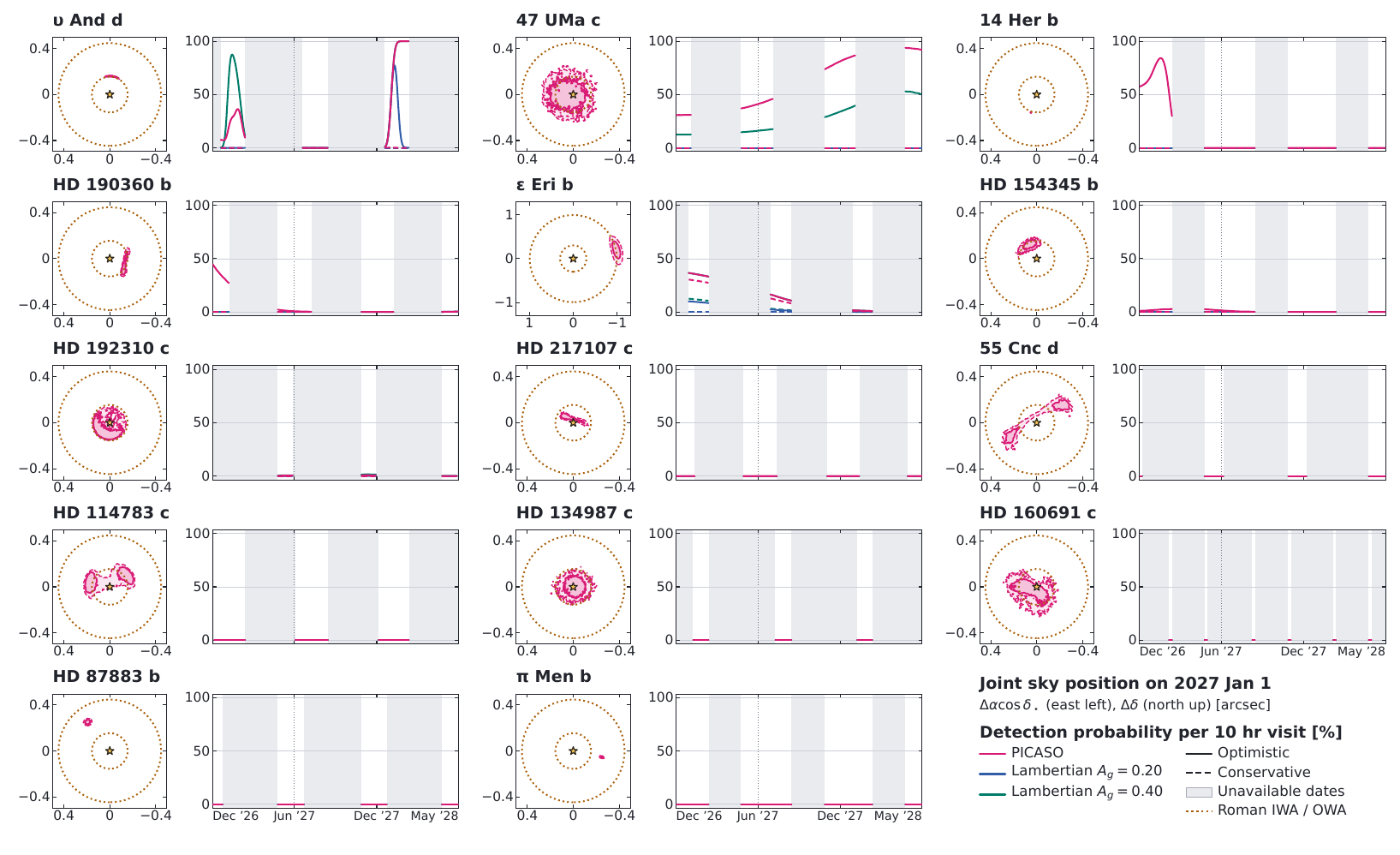}
    \caption{Roman Band~1 forecasts for the 14 shortlisted planets
    from 2026 December~1 through 2028 May~31. The left panels show
    the 68\% and 95\% sky position contours on 2027 January~1 from
    the joint fits. Dotted gold circles mark the inner and outer working angles. The right panels
    show the fraction of posterior draws reaching $\mathrm{SNR}=5$
    in 10~hr for PICASO and the two Lambertian albedos. Solid and
    dashed curves show optimistic and conservative instrument
    performance, respectively. Gray shading marks dates excluded by
    solar elongation or the adopted Galactic Bulge survey schedule.
    We use wide field imaging at 300~zodi for $\epsilon$~Eri~b and
    narrow field imaging at 1~zodi for the remaining targets.
    The 14~Her fit also includes JWST relative astrometry of planet~c.}
    \label{fig:shortlist_reflected_light}
\end{sidewaysfigure*}
\begin{sidewaysfigure*}[p]
    \centering
    \includegraphics[width=\linewidth]{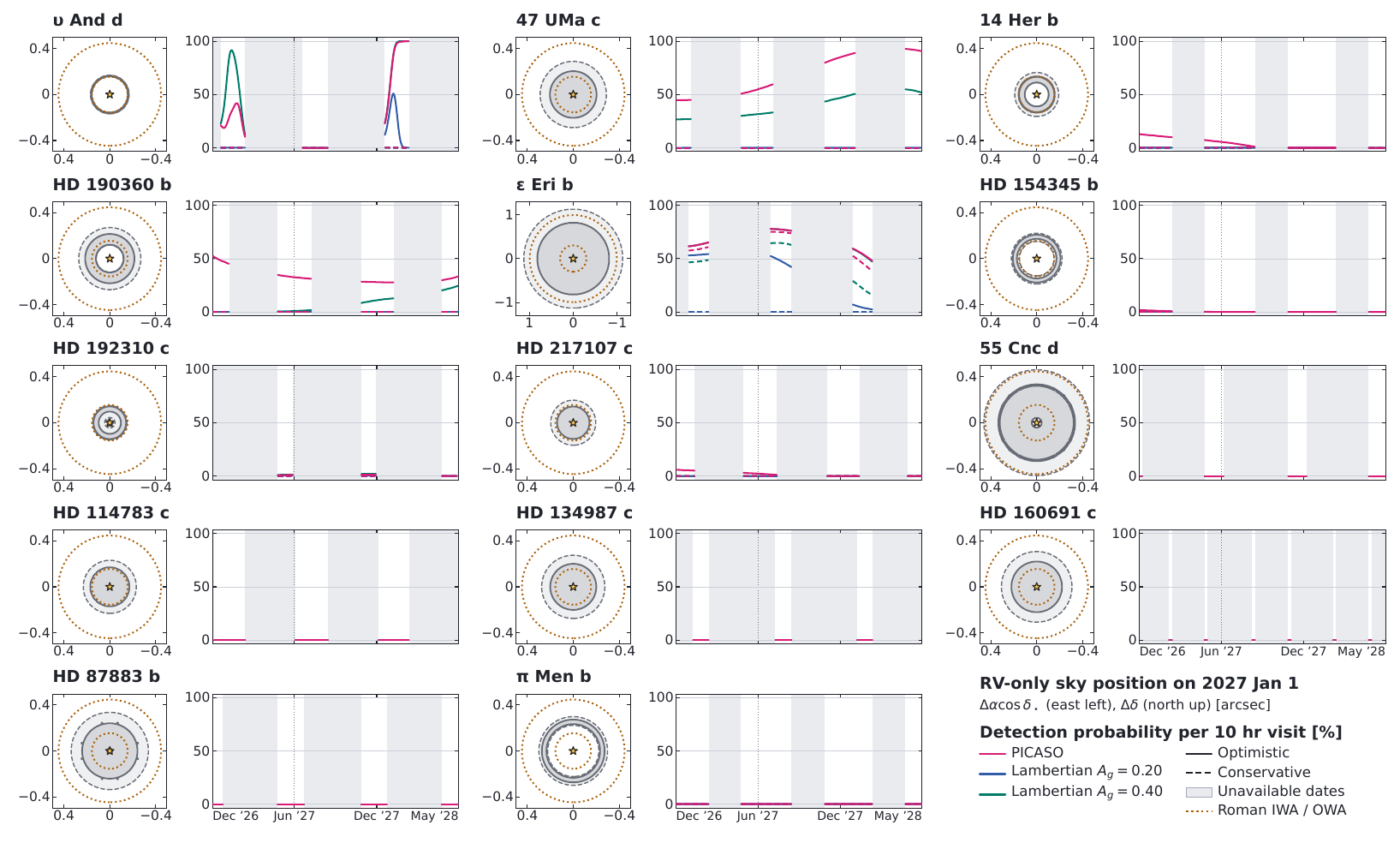}
    \caption{Roman Band~1 forecasts using RV-only posteriors for
    all 14 planets. The observing window, exposure, dust levels,
    instrument settings, and plotting conventions follow
    Figure~\ref{fig:shortlist_reflected_light}.}
    \label{fig:shortlist_reflected_light_rv_only}
\end{sidewaysfigure*}
Figures~\ref{fig:shortlist_reflected_light} and
\ref{fig:shortlist_reflected_light_rv_only} compare Roman Band~1
forecasts from the joint and RV-only posteriors, respectively.
For each planet and posterior, we compare PICASO with a Lambertian
phase function at fixed geometric albedos of $A_g=0.20$ and $0.40$.
We use the same orbital draws, planet radii, exozodiacal dust level,
and instrument settings across all three prescriptions to isolate
the effect of the reflected light model. For 14~Her~b, the
optimistic PICASO peak increases from $13\%$ in the RV-only
forecast to $84\%$ in the joint forecast. Neither Lambertian
model yields a detection among the joint posterior draws on any
eligible date. For $\upsilon$~And~d, all three reflected light prescriptions
favor early 2028 under optimistic performance. In the
joint forecast, PICASO and the $A_g=0.40$ Lambertian model both
reach $100\%$ from 2028 January~31 through February~10, and the
$A_g=0.20$ model peaks at $77\%$ on January~9. Under conservative
performance, the joint peak is at most $0.3\%$ across the three
models. For $\epsilon$~Eri~b, PICASO and the $A_g=0.40$ model
give the same optimistic joint peak of $37\%$ on 2026 December~29.
Under conservative performance, their probabilities on that date
are $30\%$ and $12\%$, respectively.

\subsection{Band~1 contrast limits for the shortlist}

\begin{sidewaysfigure*}[p]
    \centering
    \includegraphics[width=\linewidth]{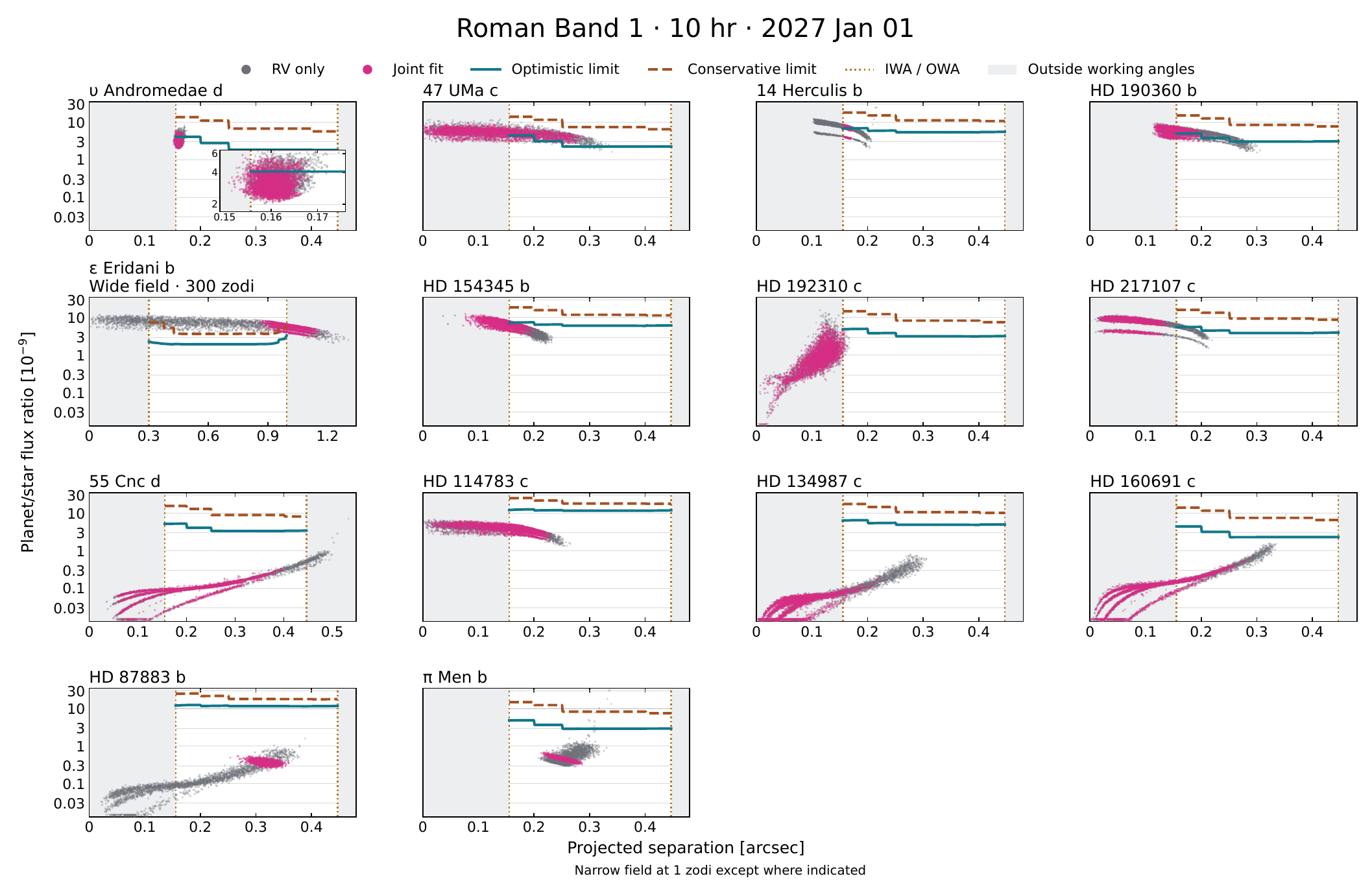}
    \caption{Predicted Roman Band~1 planet-to-star flux ratios
    versus projected separation on 2027 January~1 for the 14
    shortlisted planets. Gray points show RV-only draws and
    pink points show joint fit draws. Solid teal and dashed brown
    curves show the optimistic and conservative limits for
    $\mathrm{SNR}=5$ in 10~hr, respectively. For each target, the
    curves fix the exozodiacal surface brightness at its
    joint posterior median on that date. Dotted vertical lines
    mark the inner and outer working angles with gray shading
    marking separations outside them. We use wide field imaging
    at 300~zodi for $\epsilon$~Eri~b and narrow field imaging
    at 1~zodi for the remaining targets. The distinct bands of predicted flux ratios arise from the discrete cloud prescriptions sampled from the PICASO grid.}
    \label{fig:roman_band1_shortlist_contrast}
\end{sidewaysfigure*}

Figure~\ref{fig:roman_band1_shortlist_contrast} compares the
predicted flux ratios and Roman sensitivity limits for all 14
shortlisted planets at a common exposure of 10~hr.

%\section{Radial Velocity Orbital Parameters for Extended Roman Target List}
%\label{app:rv_orbital_parameters}

%\draftplaceholder{Fill this table with the \texttt{radvel} posterior summaries for every fitted companion in the extended target sample, including companions beyond the listed planets of interest when they are included in a system model. Define parameter units, the stellar argument-of-periastron convention, and the reported uncertainty intervals. Include per-instrument offsets and jitters in an additional table or machine-readable supplement.}

%\begin{table*}[t]
    % \centering
    % \begin{tabular}{lccccc}
    % \hline
    % Name & $P$ & $T_c$ & $e$ & $\omega$ & $K$ \\
    % \hline
    % \ldots & $\ldots$ & $\ldots$ & $\ldots$ & $\ldots$ & $\ldots$ \\
    % \hline
    % \end{tabular}
    % \caption{RV orbital parameters for the extended Roman target sample. Posterior medians, uncertainty intervals, and parameter units remain to be added.}
    % \label{tab:rv_orbital_parameters}
    % \label{tab:placeholder}
% \end{table*}

\section{Additional orbital fits and sampling diagnostics}
\label{app:diagnostics}

For the three joint fits used in the main text, we adopt the
parallax priors in Table~\ref{tab:stellar_inputs} and the sampling
procedure described in Section~\ref{sec:joint_fitting}. For posterior summaries and forecasts, we use only the draws saved during the final 5,000 steps of the ensemble that samples the posterior directly. The higher temperature ensembles facilitate exploration of the parameter space. In each comparison with the data, we show the saved draw with the highest posterior density as the maximum a posteriori (MAP) model. For each system, we also compare the forecast with a refit using the Gaia team's RV compilation.

\subsection{\texorpdfstring{$\epsilon$}{Epsilon} Eridani}
\label{app:diagnostics_eps_eri}

\begin{figure*}[t]
    \centering
    \includegraphics[width=\textwidth]{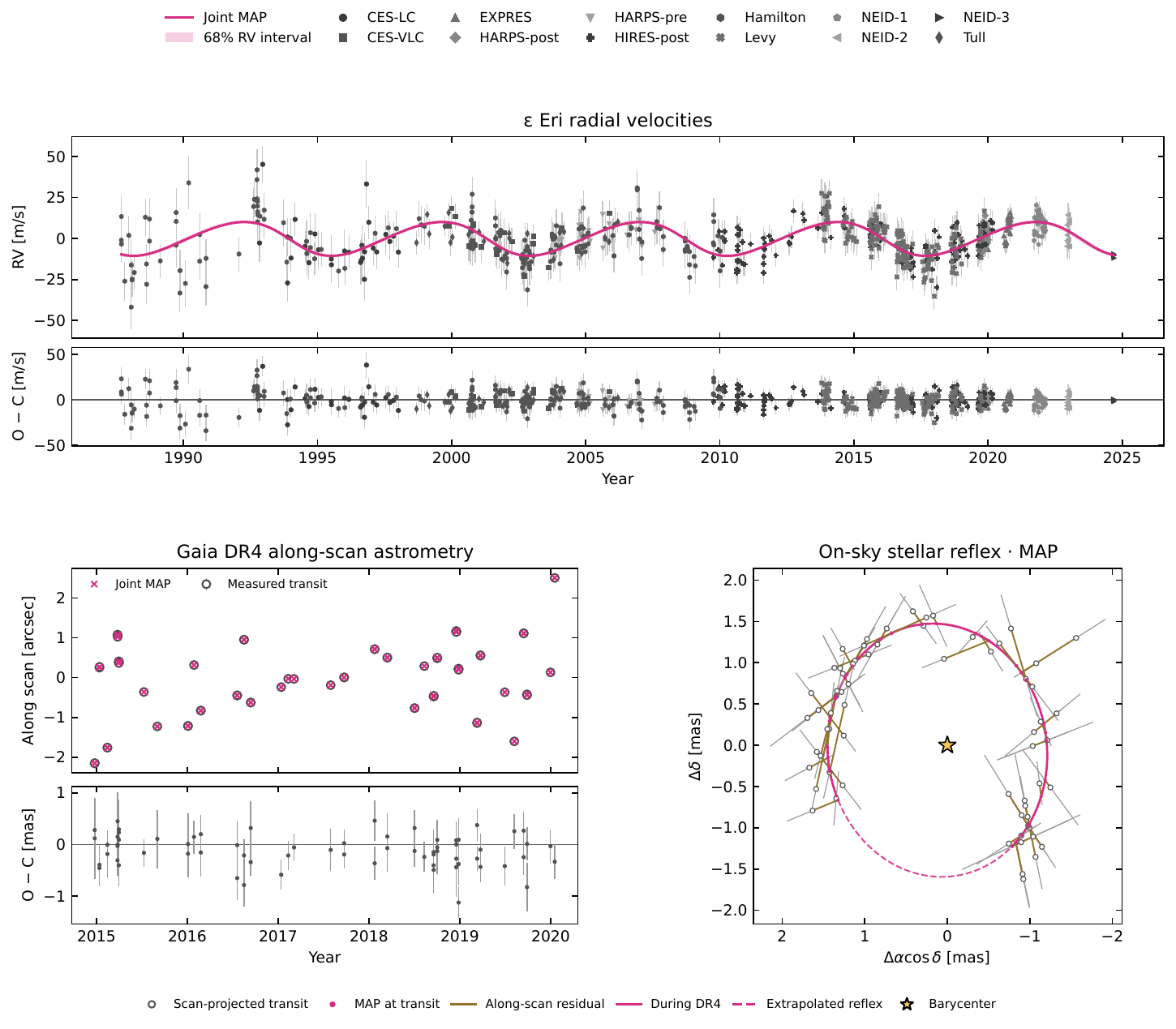}
    \caption{Measurements and MAP model for $\epsilon$~Eridani.
    Upper panels: RVs after subtraction of the fitted
    instrument offsets, with residuals below. The pink curve is the MAP stellar RV and the shading spans the 16th to 84th percentiles of the modeled RV at each epoch. Lower left panel: measured Gaia along-scan positions
    (open circles), MAP predictions at the transit epochs (pink
    crosses), and residuals in mas. Error bars include the measurement
    uncertainty and the fitted jitter added in quadrature.
    Lower right panel: MAP stellar reflex orbit during
    the observed span (solid) and its continuation (dashed). Each open
    circle is the MAP position at a transit epoch shifted by its residual along the scan direction. The model supplies the across-scan coordinate. The gray bars show the $\pm1\sigma$ along-scan uncertainty. The star marks the
    system barycenter.}
    \label{fig:eps_eri_data_model}
\end{figure*}

\begin{figure*}[t]
    \centering
    \includegraphics[width=\textwidth]{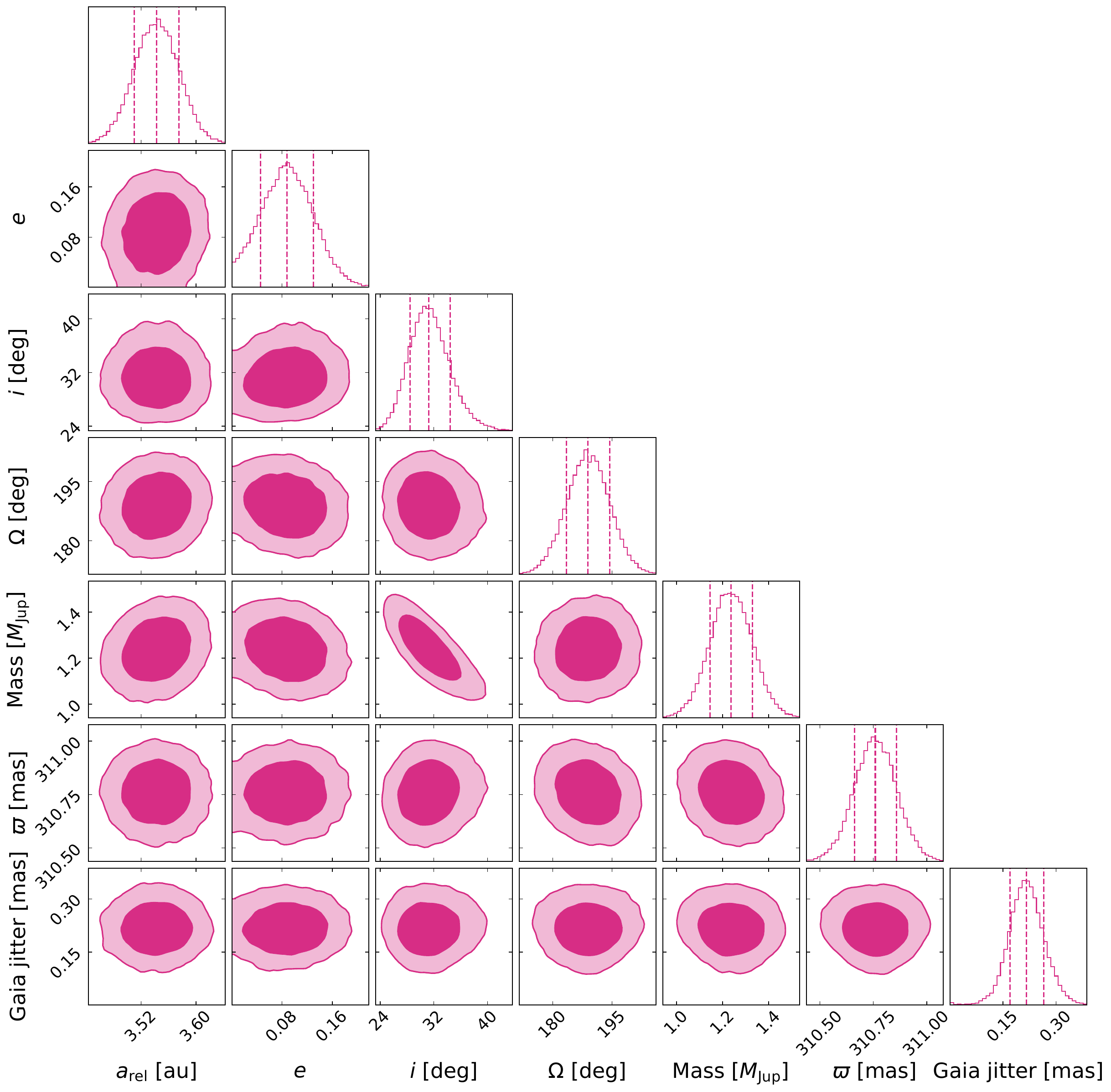}
    \caption{Joint posterior for $\epsilon$~Eridani~b from the RVs
    and measured Gaia DR4 astrometry. The panels show relative
    semi-major axis $a_{\rm rel}$, eccentricity $e$, inclination $i$,
    longitude of the ascending node $\Omega$, planet mass $M_b$,
    parallax $\varpi$, and Gaia along-scan jitter.}
    \label{fig:eps_eri_joint_corner}
\end{figure*}

The joint fit combines 749 RV measurements with 67 Gaia DR4
along-scan transits. Figure~\ref{fig:eps_eri_data_model} compares
the measurements with the MAP model. For $\epsilon$~Eri~b, we
infer $P=7.36\pm0.05$~yr and $e=0.088\pm0.042$, with uncertainties
spanning the 16th to 84th percentiles.
Figure~\ref{fig:eps_eri_joint_corner} shows the joint posterior.

\subsubsection{Comparison with the Gaia team's RV sample}
\label{app:eps_eri_gaia_rvs}

\begin{figure*}[t]
    \centering
    \includegraphics[width=\textwidth]{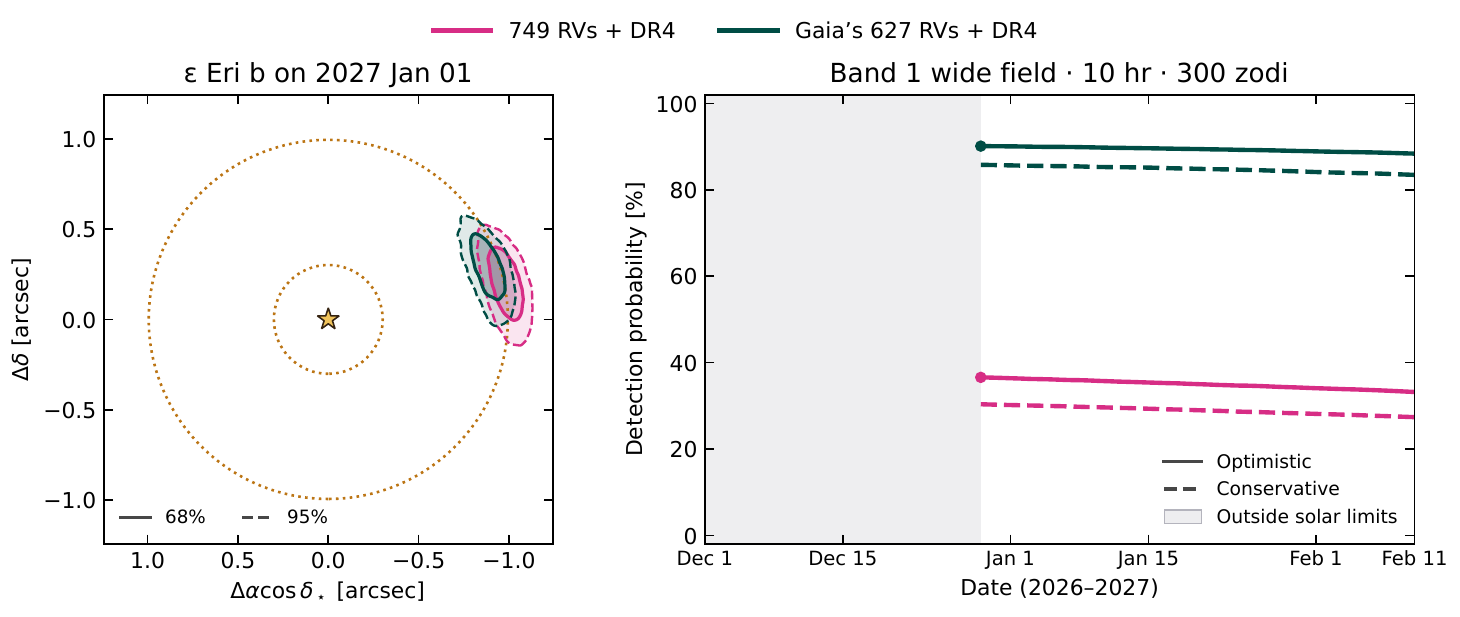}
    \caption{Roman forecasts for $\epsilon$~Eridani~b from our
    joint fits using 749 RVs (pink) and the Gaia team's compilation
    of 627 RVs (teal). Both fits use the same 67 Gaia DR4 along-scan
    transits. The left panel shows the predicted position on
    2027 January~1 relative to the host star, with north up and
    east to the left. Solid and dashed contours mark the 68\% and
    95\% credible regions, respectively. The right panel shows the probability of reaching
    $\mathrm{SNR}=5$ in 10~hr at 300~zodi using PICASO reflected light
    models. Solid and dashed curves show optimistic and conservative
    instrument performance. Gray shading marks dates
    excluded by solar elongation or the adopted Galactic Bulge
    survey schedule.}
    \label{fig:eps_eri_joint_rv_comparison}
\end{figure*}

To assess the sensitivity of the forecast to the RV data set, we
refit the orbit using the 627 RVs compiled by
\citet{GaiaCollaboration2026ExoplanetCatalogue} and the same 67 Gaia
DR4 along-scan transits. The median orbital period shifts from
$2688\pm18$~days in the 749-RV fit to $2645^{+16}_{-15}$~days
in the 627-RV fit. On 2027 January~1, the corresponding projected
separations are $1.011^{+0.050}_{-0.049}$ and
$0.935^{+0.044}_{-0.043}$~arcsec. The median separation from the
627-RV fit lies inside the $0.994$~arcsec outer working angle, and
the fraction of draws between the working angles rises from
$36\%$ to $90\%$. Under optimistic performance, these fractions
also give the 10~hr detection probabilities on that date. Under
conservative performance, the probabilities are $30\%$ for the
749-RV fit and $86\%$ for the 627-RV fit
(Figure~\ref{fig:eps_eri_joint_rv_comparison}).

\subsubsection{Sensitivity to the HARPS radial velocities}
\label{app:eps_eri_harps}

\citet{2025AJ....170..301T} found that two nights of
high cadence HARPS observations in October 2004 led to a
higher inferred eccentricity for $\epsilon$~Eri~b when
fitting the RVs without a Gaussian process (GP) model for
stellar activity. Excluding these observations yielded an
eccentricity distribution consistent with that obtained
when including a GP. Our joint orbital fits do not include
a GP. 

We investigated the sensitivity of our orbital
solution to the HARPS data by excluding all 97 HARPS RV
measurements and refitting the remaining 652 RVs with the
same 67 Gaia DR4 along-scan transits. We retained the
same priors on all shared parameters as in our adopted
joint fit. The resulting fit yields $P=2674\pm19$~days,
$e=0.064^{+0.045}_{-0.040}$, and
$i={31.6^{+3.2}_{-3.0}}^\circ$. The 68\% credible
intervals for all three parameters overlap those of
our adopted joint solution.

\begin{figure*}[t]
    \centering
    \includegraphics[width=\textwidth]
    {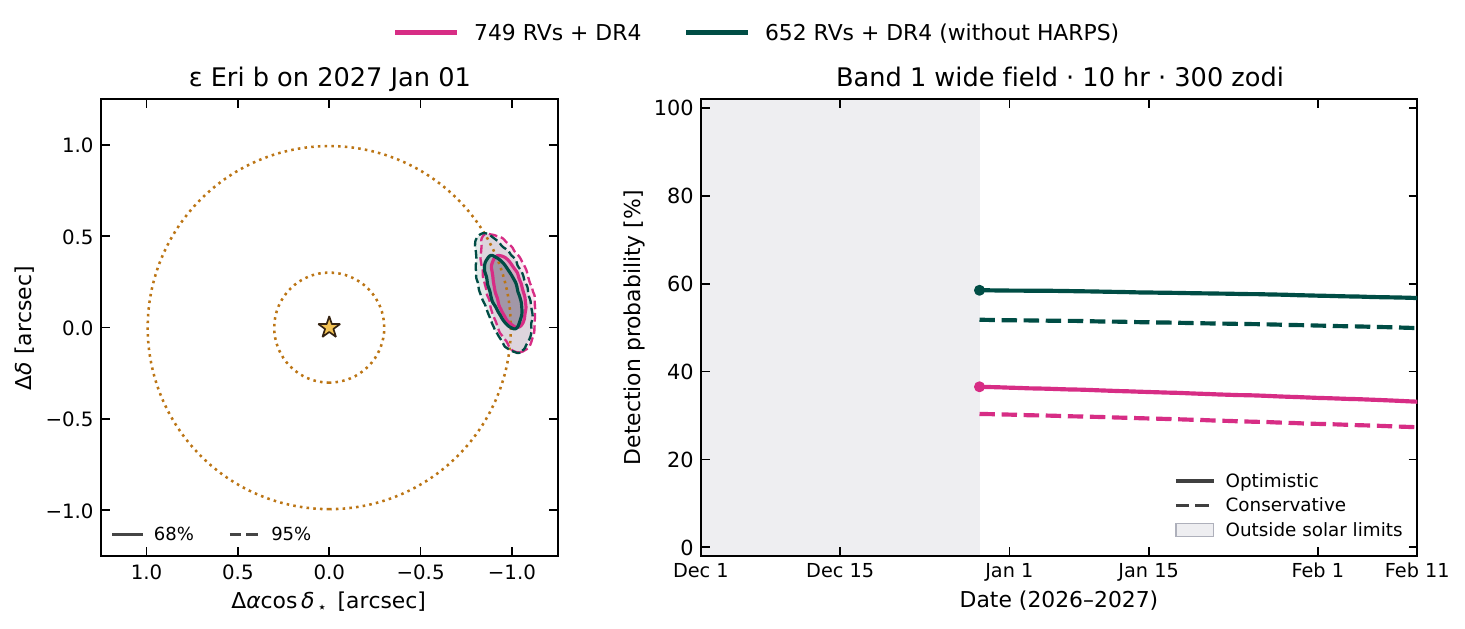}
    \caption{Roman Band~1 wide-field forecasts for
    $\epsilon$~Eridani~b from our adopted joint fit
    using 749 RVs (pink) and the fit excluding all
    HARPS measurements, using 652 RVs (teal).
    Both fits use the same 67 Gaia DR4 along-scan
    transits.}
    \label{fig:eps_eri_harps}
\end{figure*}

Despite the agreement in orbital parameters, excluding
the HARPS measurements shifts the predicted projected
separation on 2027 January~1 from
$1.011^{+0.050}_{-0.049}$ to
$0.982^{+0.053}_{-0.050}$~arcsec, placing the median
separation just inside the Band~1 wide-field outer
working angle of $0.994$~arcsec. The fraction of
posterior draws between the working angles consequently
increases from $36\%$ to $58\%$. Under conservative performance, the detection probability increases from $30\%$ to $52\%$
(Figure~\ref{fig:eps_eri_harps}).

\clearpage
\subsection{\texorpdfstring{$\upsilon$}{Upsilon} Andromedae}
\label{app:diagnostics_ups_and}

\begin{figure*}[!htp]
    \centering
    \includegraphics[width=\textwidth]{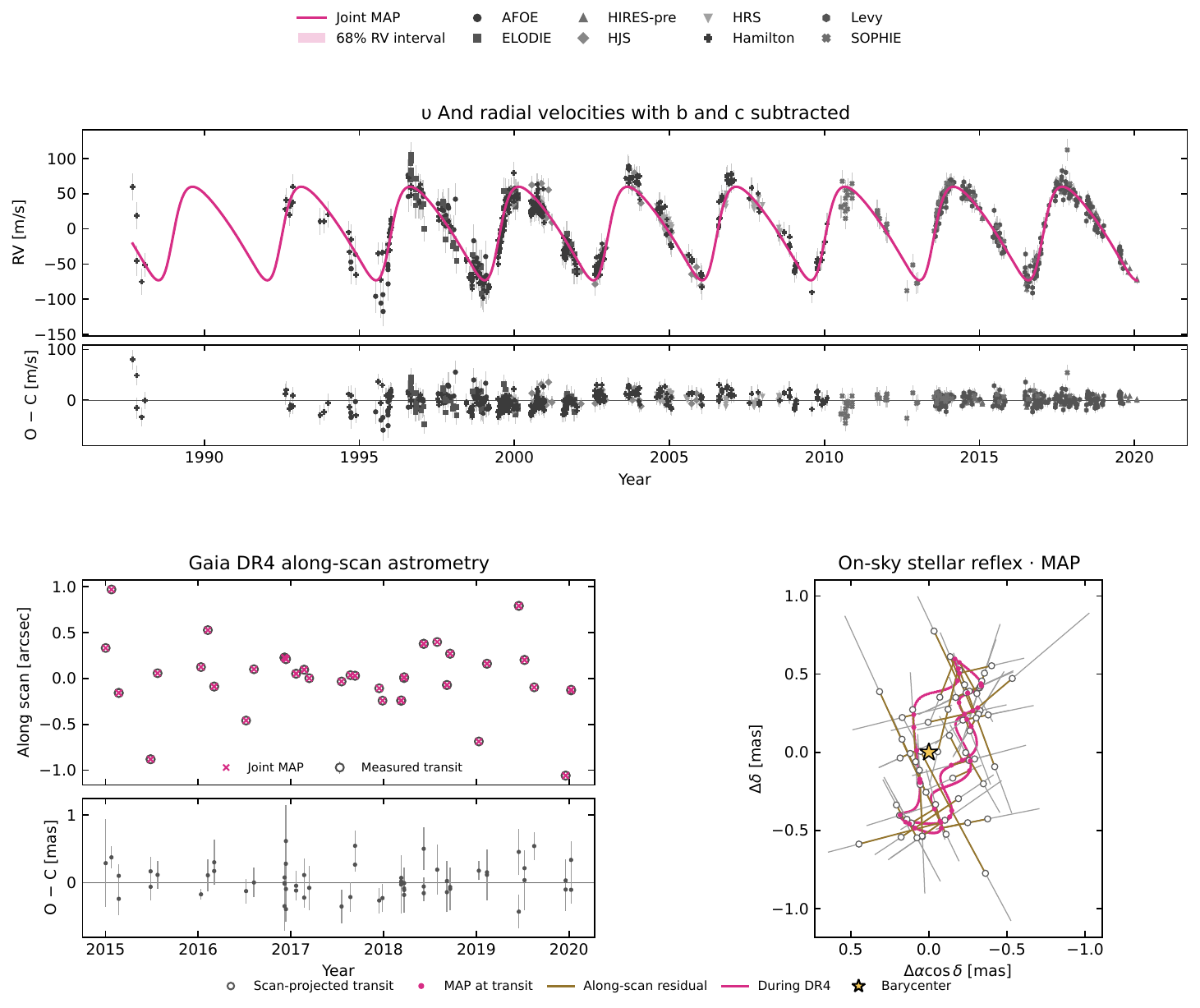}
\caption{Same as Figure~\ref{fig:eps_eri_data_model},
but for $\upsilon$~Andromedae and the joint three-planet
MAP model. The upper panels isolate the RV signal of
planet~d after subtracting the instrument offsets and
contributions of planets~b and~c, with residuals from
the full model below. The lower right panel shows the
total stellar reflex motion during the Gaia observing
span. Gold segments indicate the along-scan residuals.}
\label{fig:ups_and_d_data_model}
\end{figure*}

\begin{figure*}[!htp]
    \centering
    \includegraphics[width=\textwidth]{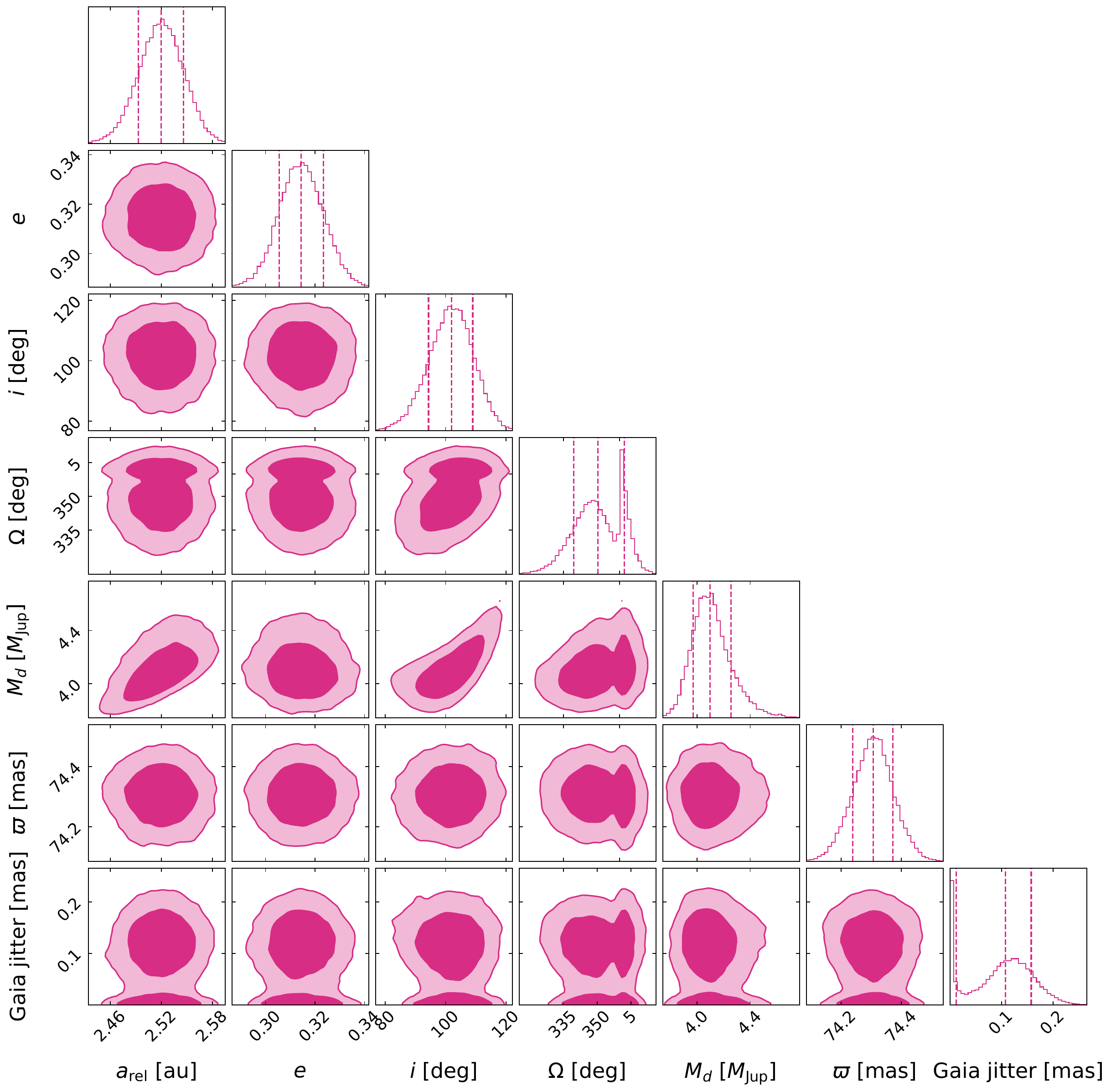}
\caption{Same as Figure~\ref{fig:eps_eri_joint_corner},
but for $\upsilon$~Andromedae~d. We display $\Omega$
continuously across $0^\circ$ and label the ticks
modulo $360^\circ$.}
\label{fig:ups_and_d_joint_corner}
\end{figure*}
\begin{figure*}[!htp]
    \centering
    \includegraphics[width=\textwidth]{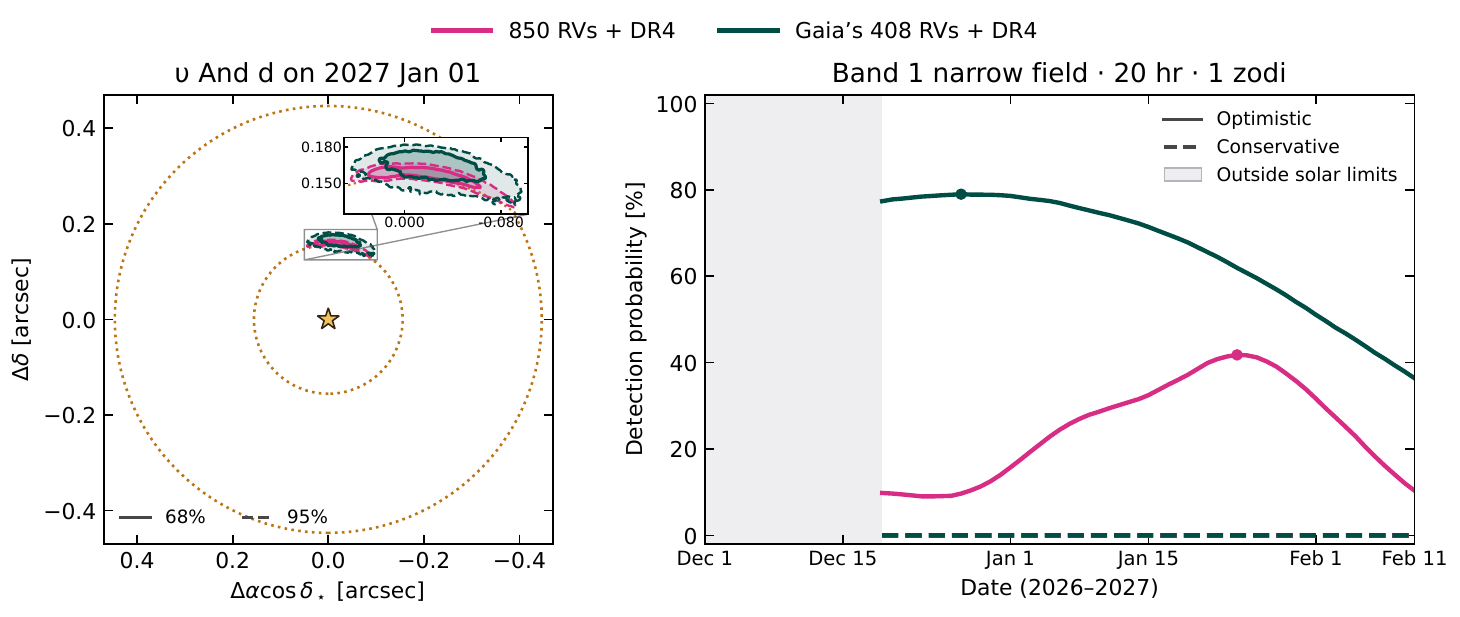}
\caption{Same as Figure~\ref{fig:eps_eri_joint_rv_comparison},
but for $\upsilon$~Andromedae~d, comparing our 850-RV
fit (pink) with our refit using the Gaia team's 408
usable RVs (teal). Both fits include the same 59 Gaia
DR4 transits. We adopt Band~1 narrow-field imaging
at 1~zodi and a 20~hr exposure. Dots mark the optimistic
maxima on eligible dates. Gray shading marks the
solar elongation exclusions.}
\label{fig:ups_and_d_gaia_rv_comparison}
\end{figure*}

We fit all three planets simultaneously to 850 RV measurements
from eight instruments and 59 Gaia DR4 along-scan transits.
Figure~\ref{fig:ups_and_d_data_model} compares the measurements
with the MAP model. For $\upsilon$~And~d, we infer
$P_d=1280.99\pm0.73$~days and $e_d=0.314\pm0.009$.
Figure~\ref{fig:ups_and_d_joint_corner} shows the joint posterior
for planet~d.

We repeated the three-planet fit with the same 59 Gaia transits
and the 408 usable RVs from the Gaia team's compilation.
The refit gives a similar inclination for planet~d and a lower
eccentricity of $e_d=0.260^{+0.016}_{-0.017}$.
On 2027 January~1, the median phase angle is $88.3^\circ$ in
the 408-RV forecast and $103.4^\circ$ in the 850-RV forecast.
The smaller phase angle exposes more of the illuminated hemisphere, making the median PICASO Band~1 flux ratio about $1.7\times$ higher. On that date, $91\%$ of the 408-RV draws and $96\%$ of the 850-RV
draws lie between the working angles. Over the eligible December--February interval, the
408-RV forecast peaks at $79\%$ on 2026 December~27, and the
850-RV forecast peaks at $42\%$ on 2027 January~24
(Figure~\ref{fig:ups_and_d_gaia_rv_comparison}).

\subsection{14 Herculis}
\label{app:diagnostics_14_her}

\begin{figure*}[!t]
    \centering
    \includegraphics[width=0.90\textwidth]{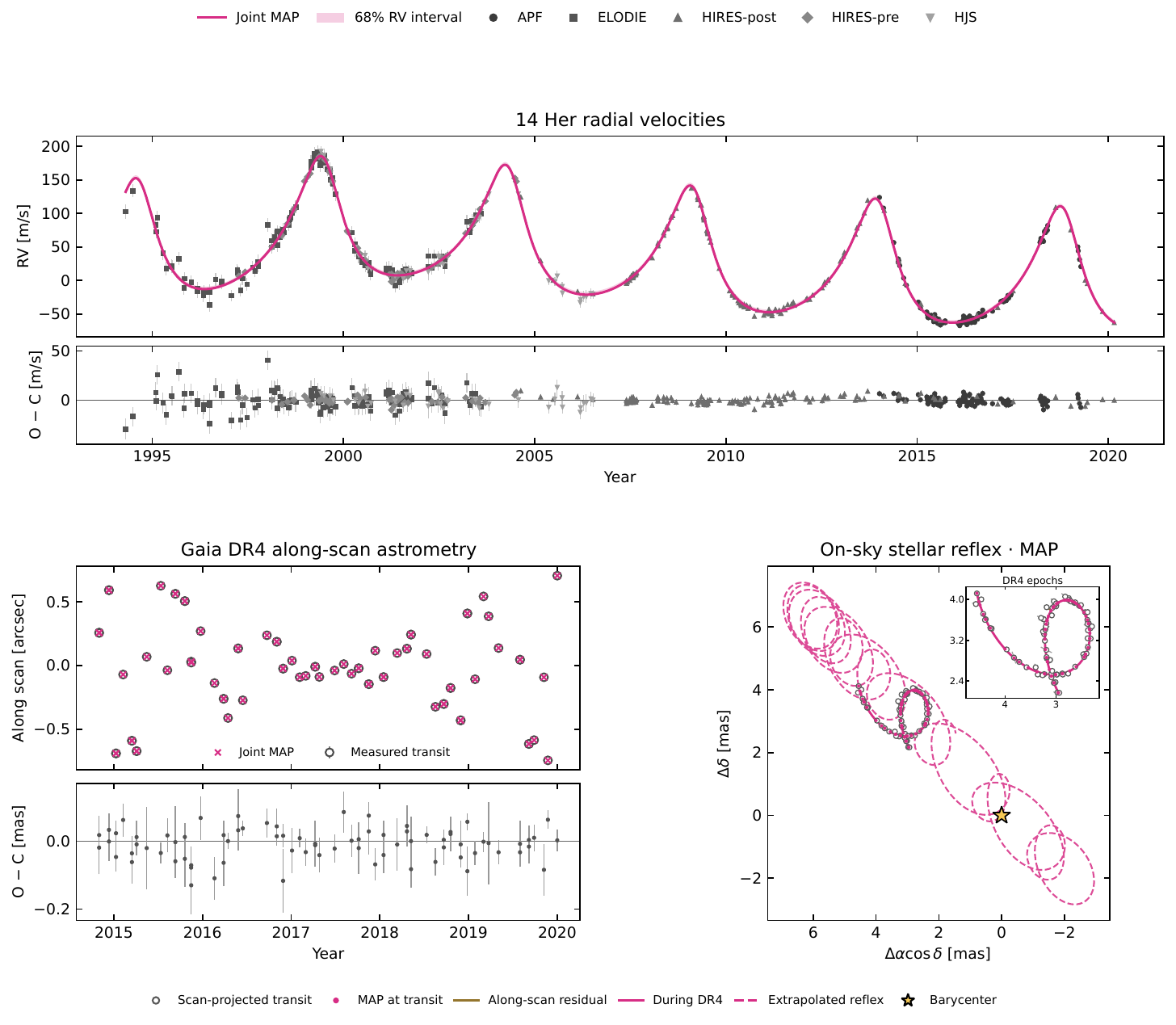}
\caption{Same as Figure~\ref{fig:eps_eri_data_model},
but for 14~Herculis and the joint two-planet MAP model,
including JWST relative astrometry of planet~c.
The lower right panel shows the total stellar reflex
motion, with a zoom on the portion covered by Gaia
observations. Gold segments indicate the along-scan
residuals.}
\label{fig:14_her_data_model}
\end{figure*}

\begin{figure*}[!t]
    \centering
    \includegraphics[width=0.94\textwidth]{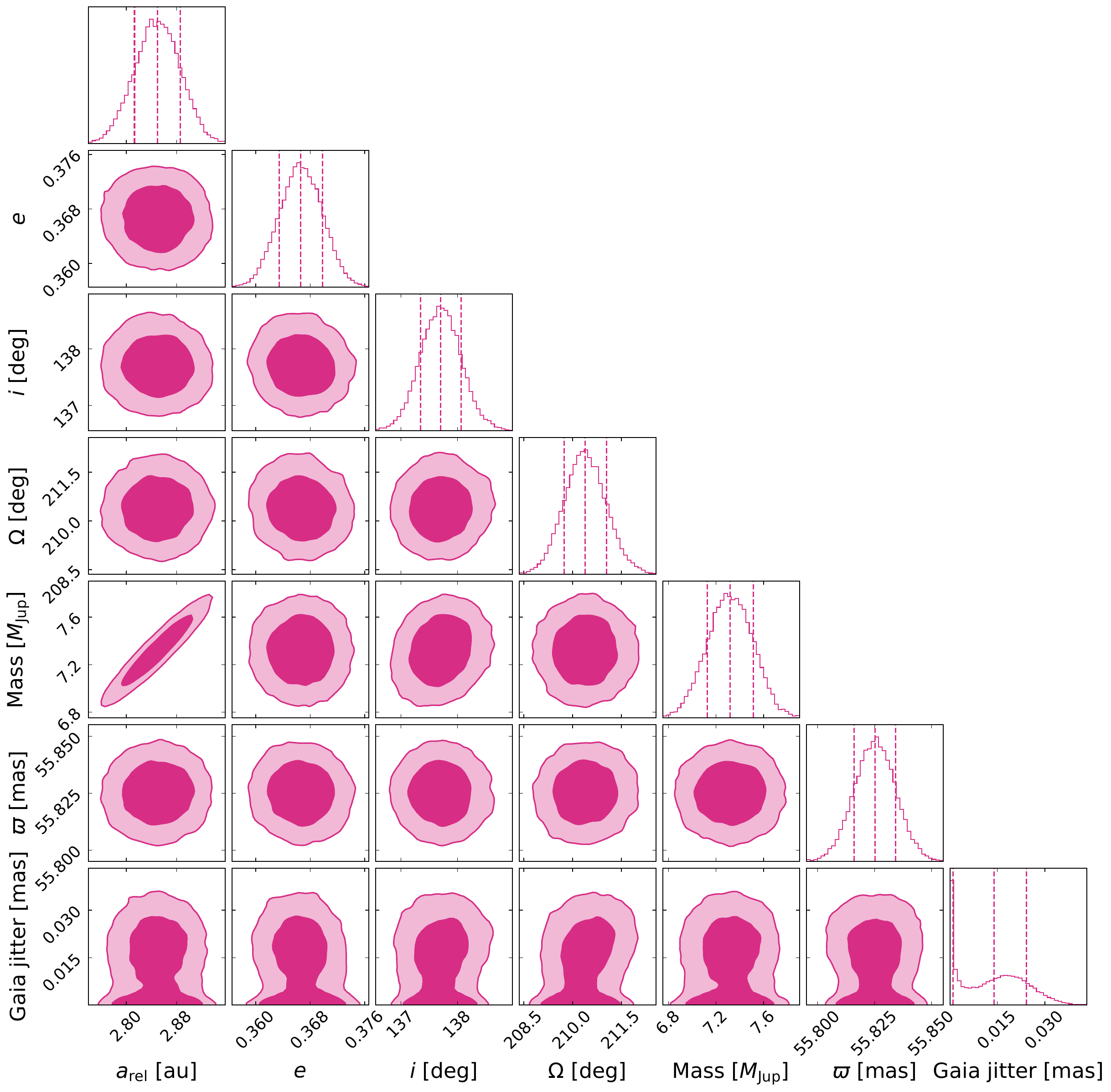}
\caption{Same as Figure~\ref{fig:eps_eri_joint_corner},
but for 14~Herculis~b, including JWST relative
astrometry of planet~c. Pink contours enclose 68\%
and 95\% of the two-dimensional marginal posteriors.}
\label{fig:14_her_b_joint_corner}
\end{figure*}

We fit both planets simultaneously to 458 RV measurements from
five instrument configurations, 77 Gaia DR4 along-scan transits,
and the JWST/NIRCam F444W position of planet~c relative to the
star on 2024 May~19. The JWST likelihood includes the covariance
between separation and position angle.
Figure~\ref{fig:14_her_data_model} compares the RV and Gaia
measurements with the MAP model. For 14~Her~b, we infer
$P_b=1766.86\pm0.55$~days and $e_b=0.3666\pm0.0032$.
Figure~\ref{fig:14_her_b_joint_corner} shows the joint posterior
for planet~b.

\begin{figure*}[!t]
    \centering
    \includegraphics[width=\textwidth]{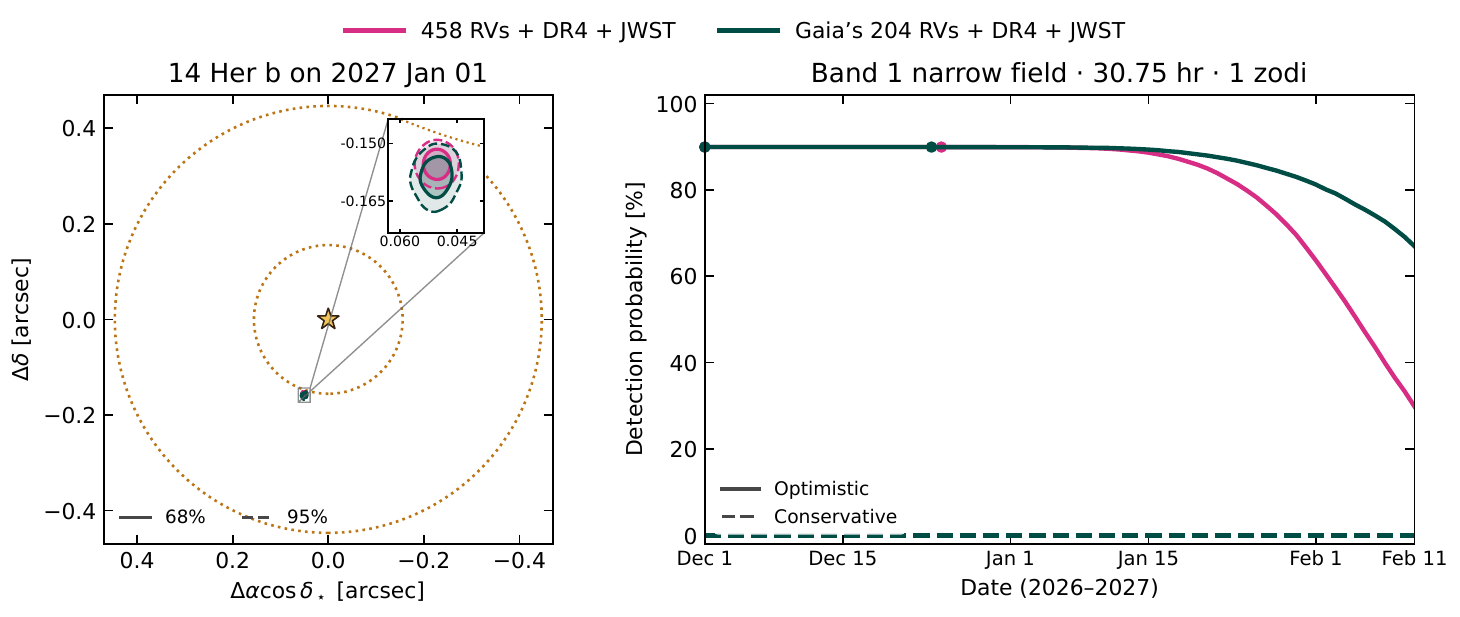}
\caption{Same as Figure~\ref{fig:eps_eri_joint_rv_comparison},
but for 14~Herculis~b, comparing our 458-RV fit (pink)
with our refit using the Gaia team's 204 RVs (teal).
Both fits include the same 77 Gaia DR4 transits and
JWST relative astrometry of planet~c. We adopt Band~1
narrow-field imaging at 1~zodi and a 30.75~hr exposure.
Dots mark the first and last eligible dates at the
optimistic maximum for each fit.}
\label{fig:14_her_b_gaia_rv_comparison}
\end{figure*}

We repeated the two-planet fit with the same 77 Gaia transits
and JWST measurement, using 204 RVs from the Gaia team's
compilation. The refit gives a similar inclination and
eccentricity for planet~b. On 2027 January~1, the predicted
projected separation is $163.4^{+2.3}_{-2.2}$~mas in the 458-RV
forecast and $166.5^{+3.3}_{-3.2}$~mas in the 204-RV forecast.
Both forecasts reach an optimistic detection probability of
$90\%$ in December. By 2027 February~11, the separation
distributions straddle the $155.6$~mas inner working angle.
The fraction of draws between the working angles is $33\%$
for the 458-RV forecast and $74\%$ for the 204-RV forecast,
with corresponding optimistic detection probabilities of $30\%$
and $67\%$ (Figure~\ref{fig:14_her_b_gaia_rv_comparison}).

\newpage
\section{The orbit of HD~29992~B and its predicted position for Roman}
\label{app:hd29992}

\begin{figure*}[!t]
    \centering
    \includegraphics[width=0.93\textwidth]{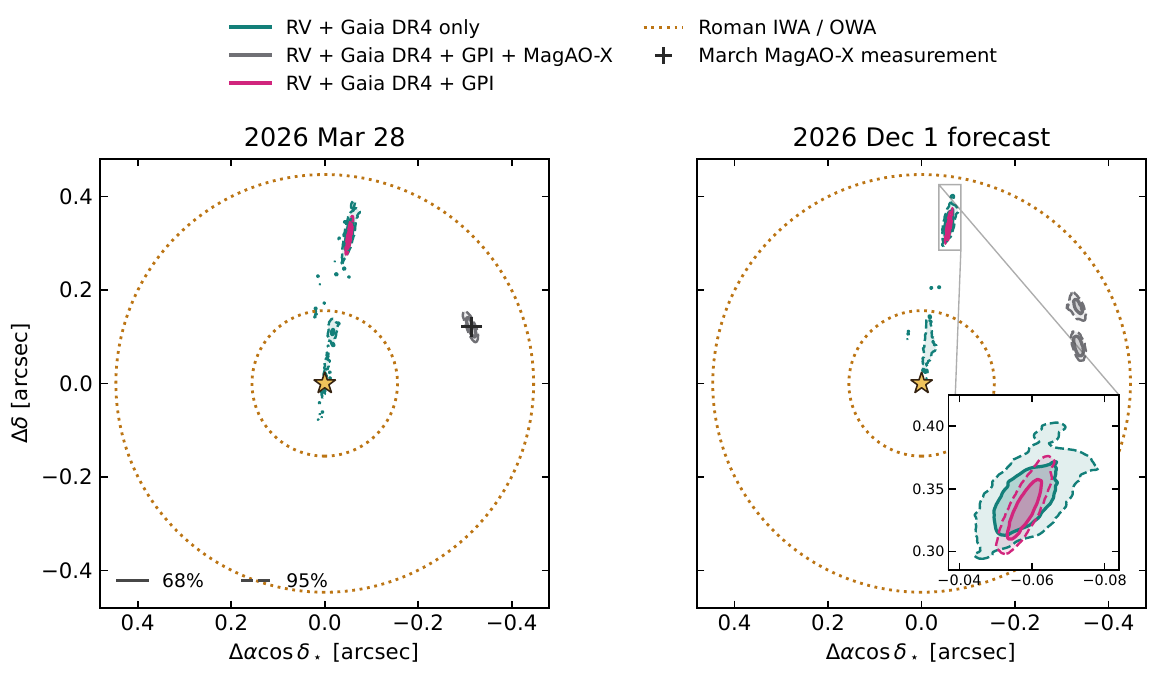}
    \caption{Predicted sky positions for HD~29992~B at the MagAO-X
    epoch on 2026 March~28 (left) and for the 2026 December~1 forecast
    (right). All three fits use RVs and Gaia DR4. Teal shows the RV
    and Gaia DR4 fit alone, pink adds GPI, and gray adds GPI and the
    March MagAO-X position. Solid and dashed contours enclose 68\%
    and 95\% of the posterior draws, respectively. The cross in the
    left panel marks the March MagAO-X measurement. The inset enlarges
    the teal and pink December forecasts. Stars mark the primary, and
    dotted circles mark the Roman Band~1 narrow field working angles.}
    \label{fig:hd29992_astrometry}
\end{figure*}
HD~29992~B is a low-mass stellar companion proposed as a pilot target
for the Roman Coronagraph \citep{2026arXiv260817348G}. It was first
imaged with the Gemini Planet Imager (GPI) at a separation of
$175\pm1$~mas and a position angle of $168.1^\circ\pm0.3^\circ$
\citep{2022MNRAS.515.4999G}. The RV and GPI solution discussed by
\citet{2026arXiv260817348G} had a period of about 7.7~yr and allowed
both prograde and retrograde orbits. Their subsequent fit added the
2026 March MagAO-X astrometry, yielding late-2026 predictions of
approximately 324~mas at $284^\circ$ or 345~mas at $300^\circ$.
We use Gaia DR4 epoch astrometry to test that prediction.

We fit a single Keplerian orbit with \texttt{orbitize!} to 35 HARPS
radial velocities and 79 combined Gaia DR4 along-scan transits,
approximating the Gaia photocenter as the position of the primary.
We fit the barycentric position offsets, proper motion and parallax,
a HARPS velocity zero point, and separate HARPS and Gaia jitters.
We adopt a positive Gaussian primary mass prior of
$1.47\pm0.24\,M_\odot$, log-uniform priors on relative semi-major
axis ($10^{-3}$--$10^4$~AU) and companion mass
($0.01$--$2\,M_\odot$), an isotropic inclination prior, and
uniform priors on eccentricity, orbital phase, $\omega_p$ and
$\Omega$. The parallax prior is uniform over 33.377--36.229~mas,
the DR4 catalog value $\pm10$ times its uncertainty. The HARPS
and Gaia jitter priors are log-uniform over 0.1--1000~m~s$^{-1}$
and $10^{-4}$--10~mas, respectively. We use the same priors in
all comparisons.
\clearpage

\begin{figure*}[!t]
    \centering
    \includegraphics[width=\textwidth]{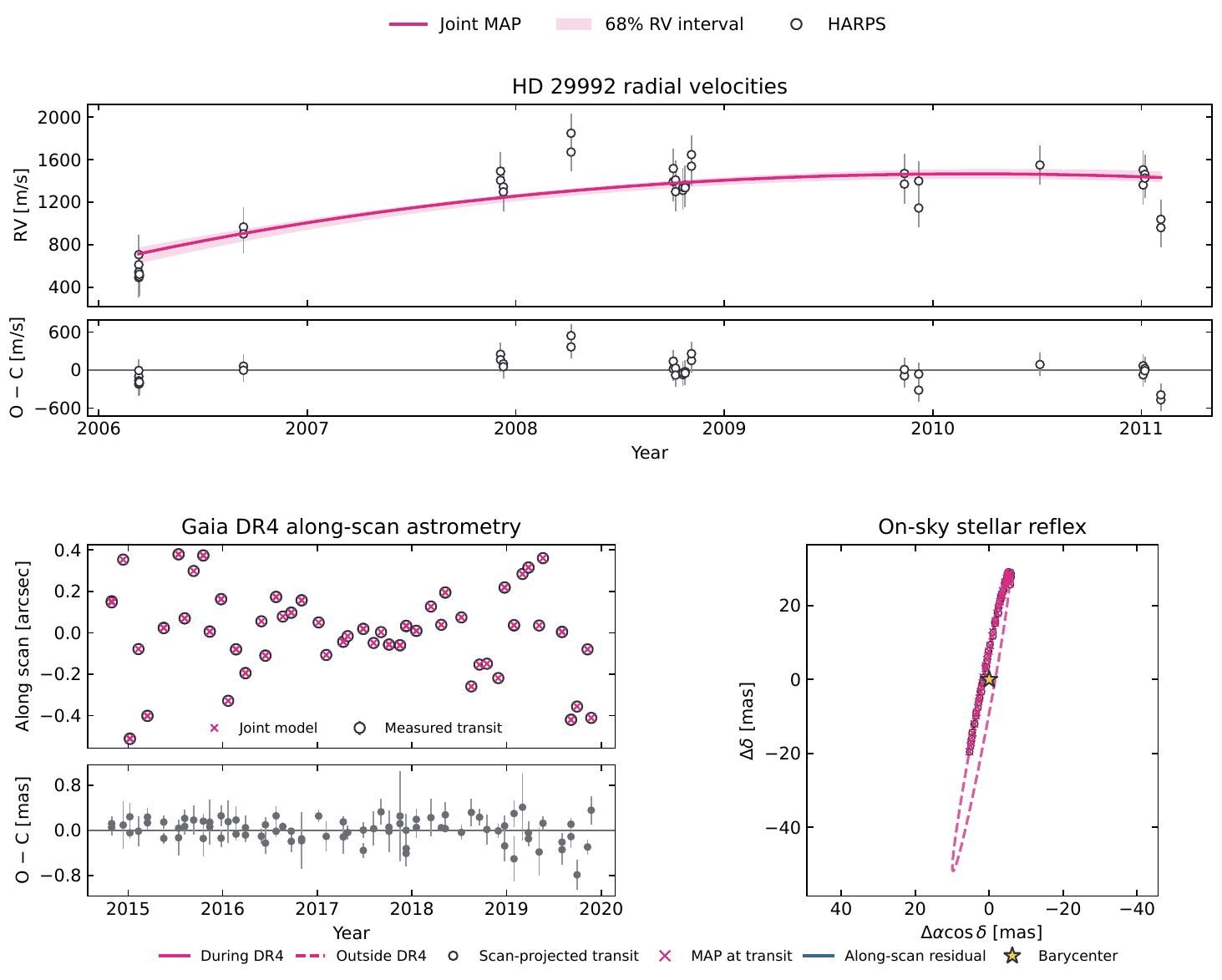}
    \caption{HARPS RV and Gaia DR4 diagnostics for the RV, Gaia DR4
    and GPI fit with March MagAO-X's measurement held out. The top panels show the RVs
    after subtracting the maximum a posteriori (MAP) velocity zero
    point and the observed-minus-computed residuals. The pink
    curve shows the MAP stellar RV.
    The lower left panels show the measured and modeled Gaia
    along-scan positions and their residuals. The lower right panel shows the MAP stellar reflex orbit. Pink crosses mark the model positions
    at the transit epochs. The star marks
    the barycenter.}
    \label{fig:hd29992_rv_gaia_diagnostics}
\end{figure*}

\begin{figure*}[!t]
    \centering
    \includegraphics[width=\textwidth]{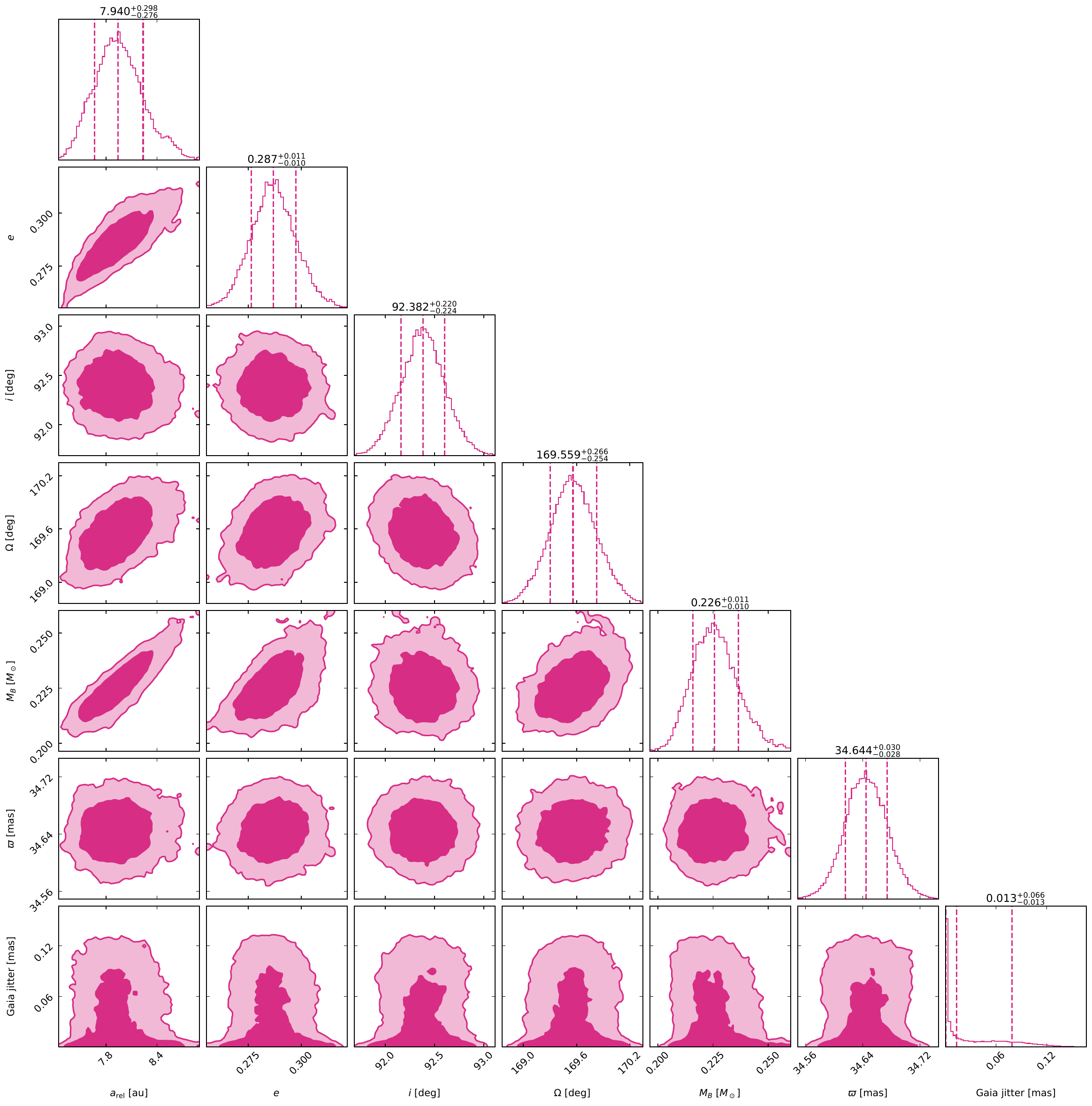}
    \caption{Joint posterior for the RV, Gaia DR4 and GPI
    fit with March MagAO-X's measurement held out. The panels show relative semi-major axis, eccentricity, inclination, longitude of the ascending node, companion mass,
    parallax and Gaia jitter.}
    \label{fig:hd29992_joint_corner}
\end{figure*}

We compare fits to RVs and Gaia DR4 alone, with the 2019
November~17 GPI position, and with both GPI and the 2026 March~28
MagAO-X position. The fit to RVs and Gaia
alone places the companion at $178^{+30}_{-76}$~mas and
${168.2^{+1.2}_{-4.2}}^\circ$ at the GPI epoch, consistent with
the GPI measurement. We initialize the RV, Gaia DR4 and GPI fit
using draws from the RV and Gaia DR4 posterior and from a
preliminary fit that also includes GPI. The resulting fit gives a
nearly edge-on orbit with $P=17.82^{+0.37}_{-0.35}$~yr,
$i=92.38^\circ\pm0.22^\circ$ and $M_B=0.226^{+0.011}_{-0.010}\,M_\odot$.
Figure~\ref{fig:hd29992_rv_gaia_diagnostics} shows the fit
diagnostics and Figure~\ref{fig:hd29992_joint_corner} shows the
joint posterior.

At the March epoch, the fit to RVs and Gaia DR4 alone predicts
$319^{+22}_{-123}$~mas at $350.8^\circ\pm0.7^\circ$. Adding GPI
narrows the prediction to $320^{+21}_{-20}$~mas at
${350.54^{+0.26}_{-0.24}}^\circ$. The adopted MagAO-X astrometry
is approximately $337\pm4$~mas at $291^\circ\pm2^\circ$. The
measured separation falls within both forecast intervals but the
position angle is about $60^\circ$ farther west. The median sky
offset from the reported position is $0.33$~arcsec for both fits
(Figure~\ref{fig:hd29992_astrometry}). Adding the March point to
the fit with GPI increases the median Gaia along-scan residual RMS from 0.22 to
2.04~mas and the median Gaia jitter from 0.013 to 2.07~mas.
The source of the March position angle discrepancy remains
unresolved. 

We forecast the position of HD~29992~B on 2026 December~1, a
representative date in the commissioning window discussed by
\citet{2026arXiv260817348G}. The fit to RVs and Gaia DR4 alone
predicts a separation of $343^{+18}_{-190}$~mas at a position angle
of ${350.35^{+0.70}_{-0.87}}^\circ$. Adding GPI narrows the
prediction to $340^{+19}_{-18}$~mas at
${350.16^{+0.26}_{-0.24}}^\circ$, with median offsets of
58.1~mas west and 335.0~mas north of the primary. Including the
March MagAO-X position gives a similar separation of
$349^{+24}_{-7}$~mas but shifts the predicted position angle to
${285.2^{+11.4}_{-3.2}}^\circ$. The median separation in each fit
lies between the working angles of Roman
Band~1 narrow field imaging (Figure~\ref{fig:hd29992_astrometry}).

\clearpage
\bibliographystyle{aasjournalv7}
\bibliography{sample701}

\end{document}